\documentclass[a4paper,11pt]{article}
\usepackage[margin=24mm,headheight=15pt,footskip=10mm]{geometry}
\usepackage{amsmath,amssymb,amsthm,mathtools,mathrsfs}
\usepackage{float,placeins}
\usepackage{tikz-cd}
\usepackage{booktabs,longtable,tabularx,array,enumitem,microtype,needspace}
\usepackage{xcolor,fancyhdr}
\definecolor{navy}{HTML}{233C55}
\definecolor{teal}{HTML}{176B70}
\usepackage[colorlinks=true,linkcolor=navy,citecolor=teal,urlcolor=teal,breaklinks=true,pagebackref=true,bookmarksdepth=2]{hyperref}
\renewcommand*{\backref}[1]{}
\renewcommand*{\backrefalt}[4]{%
  \ifcase #1\relax
  \or\space{\small (Cited on page #2)}%
  \else\space{\small (Cited on pages #2)}%
  \fi}

\hypersetup{pdftitle={From Chiral Fermionic CFTs to TMF Torsions}}
\setlist{leftmargin=1.7em,itemsep=.2em}
\makeatletter
\renewcommand\section{\@startsection{section}{1}{\z@}{-1em}{.5em}{\normalfont\Large\bfseries\color{navy}}}
\renewcommand\subsection{\@startsection{subsection}{2}{\z@}{-.7em}{.4em}{\normalfont\large\bfseries}}
\makeatother
\newcolumntype{Y}{>{\raggedright\arraybackslash}X}
\newcommand{\TMF}{\mathrm{TMF}}

\newcommand{\KO}{\mathrm{KO}}

\newcommand{\MF}{\mathrm{MF}}
\newcommand{\Z}{\mathbb Z}
\newcommand{\Q}{\mathbb Q}
\newcommand{\C}{\mathbb C}
\newcommand{\R}{\mathbb R}

\newcommand{\pair}[2]{\langle #1,#2\rangle}
\newtheorem{theorem}{Theorem}[section]

\theoremstyle{definition}
\newtheorem{assumption}[theorem]{Conjecture}

\numberwithin{equation}{section}
\title{\vspace{-1em}\LARGE\bfseries From Chiral Fermionic CFTs to TMF Torsions}
\author{%
  Hao Y. Zhang\\[0.4em]
  {\small Beijing Institute of Mathematical Sciences and Applications}\\
  {\small No. 544 Hefangkou Village, Huaibei Town, Huairou District, Beijing, 101408, China}
}
\date{}

\begin{document}

\maketitle\vspace{-1.7em}\enlargethispage{1.2\baselineskip}
\begin{abstract}
Assuming an equivariant generalization of the Segal--Stolz--Teichner (SST) conjecture, we determine the torsion classes in Topological Modular Forms (TMFs) represented by certain chiral fermionic CFTs. An embedding of $SU(2)_k$ in the current algebra gives an equivariant lift of the TMF class. Under suitable conditions, the long exact sequence of equivariant TMF allows us to take successive preimages of multiples of this lift until the flavor anomaly vanishes and the forgetful map becomes an isomorphism. Divisibility constraints on the flavored Ramond spectrum can then determine the order of the ordinary TMF class represented by the CFT.

To demonstrate the power of our approach, we consider the range $0\leq c_L\leq24$, using the classification of self-dual chiral fermionic CFTs and the known kernels $A_{-n}\subset\pi_{-n}\mathrm{TMF}$ of the primary invariant, where $n=2c_L$. Of the twelve degrees with nontrivial $A_{-n}$, we obtain complete results for $n=28,30,31,32,35,36,37,39,45$. In some degrees, we need to supplement this approach with obstructions to equivariant lifts, the ring structure of TMF, and the secondary invariant. We recover the torsion classes first identified in the context of heterotic strings~\cite{Kaidi:2023tqo,Kaidi:2024cbx,Tachikawa:2024ucm}. As an example of our new results, we find that the $c_L=18$ lattice theory $V_{A_9^2}$ represents the generator of $A_{-36}\cong\mathbb Z/2$, while $V_{D_6^3}$ represents the trivial class.
\end{abstract}
\begingroup
\linespread{1}\small
\setlength{\parskip}{0pt}
\renewcommand{\addvspace}[1]{\vskip .12em}
\tableofcontents
\endgroup
\clearpage

\section{Introduction}

\paragraph*{Historical remarks}
The Segal--Stolz--Teichner (SST) conjecture relates deformation classes of two-dimensional $(0,1)$ supersymmetric quantum field theories to topological modular forms (TMF), which can be viewed as a universal version of elliptic cohomology. On the physics side, Witten expressed the elliptic genus in terms of a supersymmetric sigma model and gave a physical explanation of its modularity~\cite{Witten:1986bf,Witten:1987cg}. On the mathematical side, Segal proposed describing elliptic cohomology through two-dimensional field theories and the sewing of surfaces~\cite{Segal88}. Stolz and Teichner subsequently conjectured that topological modular forms classify deformation classes of two-dimensional $(0,1)$ supersymmetric quantum field theories (SQFTs) subject to suitable locality conditions~\cite{ST04,Stolz:2011zj}. \footnote{The author benefited greatly from Yuji Tachikawa's lecture notes and accompanying video recordings, which provide an excellent introduction to TMF for high-energy theorists. These materials are available at \url{https://member.ipmu.jp/yuji.tachikawa/lectures/2026-tmf/}.}

Sigma models are a familiar class of two-dimensional $(0,1)$ theories. To cancel the target-space anomaly, the spin structure on the target manifold must be refined to a string structure, i.e., a trivialization of the fractional Pontryagin class $p_1/2$. At the level of differential forms, a three-form field $H$ satisfying $dH=p_1(R)/2$ describes this trivialization, where $R$ is the curvature of the target. Sigma models on string manifolds were an important motivation for the SST conjecture. Indeed, the string orientation~\cite{AHR} assigns to each closed string manifold a TMF class whose image in modular forms is its Witten genus. The map from TMF to the more familiar ring $\MF$ of weakly holomorphic integral modular forms is neither injective nor surjective. It kills torsion, and its integral image is subject to divisibility conditions. For example, along the direction of the weight-twelve form $\Delta$, the image of $\pi_{24}\TMF$ consists of integer multiples of $24\Delta$~\cite[App.~C, Eqs.~(C.4)--(C.5)]{Tachikawa:2023lwf}. Realizing and detecting torsion through field theory therefore requires computable data beyond the elliptic genus.

\paragraph*{SQFT representatives of TMF classes}
In the SST grading, a theory $\mathcal T$ gives a class $[\mathcal T]\in\TMF^n=\pi_{-n}\TMF$ with $n=2(c_L-c_R)$ at a conformal fixed point. In homotopy degree $d$, we are particularly interested in the subgroup
\[
 A_d=\ker\bigl(\Phi:\pi_d\TMF\longrightarrow\pi_d\KO((q))\bigr).
\]
The primary invariant $\Phi$ is the $\KO$-valued elliptic genus. It vanishes precisely on $A_d$. For a class in $A_d$, compactifying the corresponding SQFT on a spatial circle gives a supersymmetric quantum mechanics with trivial topological class.

Some torsion classes in $A_d$ of positive homotopy degree admit sigma-model representatives. In low dimensions the targets can often be Lie groups, with the Lie framing furnishing the string structure. The groups $SU(3)$, $Sp(2)$, and $G_2$ have dimensions $8,10,14$ and represent TMF classes of orders $2,3,2$, respectively~\cite[Table~2]{Gukov:2018iiq}. Representatives in negative homotopy degrees are more challenging to identify. Natural candidates include self-dual, purely left-moving chiral fermionic conformal field theories (CFTs). Their right-moving sector is trivial, so setting the right-moving supercharge to zero realizes the $(0,1)$ supersymmetry algebra. The classification of these theories~\cite{Rayhaun:2023pgc,Hohn:2023auw} allows us to search for representatives of nonzero TMF classes among lattice and affine models.

We start from a given chiral fermionic CFT and ask which TMF class it represents. In particular, a theory with vanishing primary invariant can represent a nonzero torsion class. Several such classes have been identified by pairing them with known positive-degree classes~\cite{Tachikawa:2023lwf,Tachikawa:2024ucm,Tachikawa:2025flw}. Here we use the symmetries of the candidate theory itself to determine its class.

\paragraph*{Anderson pairing and the tertiary invariant}
We first recall how earlier work used the Anderson pairing to detect torsion generators in negative homotopy degrees. Consider the subgroup $A_d$ on which the primary invariant vanishes. A secondary invariant in degree $4m-1$ was constructed in Ref.~\cite[\S4.3]{BN}. In the construction of Ref.~\cite{Tachikawa:2023lwf}, one lifts a class in $A_d$ to the homotopy cofiber of $\Phi$. Rationalizing the lift and passing to the quotient by weight-$2m$ rational modular forms and integral Laurent series gives a secondary invariant independent of the lift~\cite[Def.~3.24 and Eq.~(3.25)]{Tachikawa:2023lwf}. The secondary invariant can be nonzero only for $d\equiv3\pmod{24}$, where it distinguishes all elements of $A_d$. For $d\equiv-1\pmod{24}$, $A_d=0$~\cite[Cor.~3.39, Prop.~3.49 and App.~C]{Tachikawa:2023lwf}. In the remaining congruence classes, Anderson duality gives a perfect pairing
\[
 A_d\times A_{-d-22}\longrightarrow\Q/\Z,\qquad
 (x,y)\longmapsto\langle x,y\rangle .
\]
In TMF the tertiary invariant of $x$ consists of its pairings with all dual classes $y$. In particular, suppose a known positive-degree class $x$ generates a cyclic group $A_d$ of order $r$. To show that a negative-degree candidate $y$ generates $A_{-d-22}$, it suffices to show that $\exp(2\pi i\langle x,y\rangle)$ is a primitive $r$th root of unity.

Reference~\cite[Props.~3.55 and 4.59]{Tachikawa:2023lwf} expresses the pairing as a differential-geometric formula on relative spin--string bordism. For theories with vanishing primary and secondary invariants, Ref.~\cite[\S\S1.2 and 4.1]{Tachikawa:2025flw} constructs the corresponding field-theoretic pairing $\mathcal W$ from the Atiyah--Patodi--Singer (APS) index of an SQFT. On a suitable string background, $\mathcal W$ gives the phase above.

For example, the internal theory $(SU(16)/\Z_4)_1$ of the nonsupersymmetric heterotic 6-brane gives $-1$ on $SU(3)$ with a specified $H$-flux and hence generates $A_{-30}\cong\Z/2$~\cite{Kaidi:2023tqo,Kaidi:2024cbx}. The difference of the two supersymmetric heterotic internal theories gives a primitive cube root of unity on $Sp(2)$ and hence generates $A_{-32}\cong\Z/3$~\cite{Tachikawa:2024ucm}. Reference~\cite{Wada:2026dge} reduces the evaluation of both phases to Dirac index calculations by filling the $S^3$ fibers of these group manifolds with four-disks carrying instantons.

\paragraph*{Detecting representatives using $SU(2)$-equivariant TMF}
We propose a method for determining the TMF class of a candidate theory from its spectrum. Ramond states of opposite fermion parity can cancel in the supertrace at zero chemical potential even when they carry different representations. We choose an $SU(2)$ current subgroup and retain its action in the elliptic genus. Under the equivariant SST conjecture, the theory admits an integral equivariant TMF lift compatible with this action. If the ordinary class has order $E_0$, multiplying the lift by $E_0$ puts it in the kernel of the forgetful map. The long exact sequence of equivariant TMF then gives a preimage under multiplication by the Euler class. Applying the equivariant $\KO$-valued elliptic genus gives divisibility and parity conditions on the charged spectrum that can determine $E_0$~\cite{Lin:2024qqk,Tachikawa:2025awi}.

We test this strategy for $0\le c_L\le24$, asking how far the current algebra and the low-lying Ramond spectrum determine the torsion class of a given chiral theory. Under the equivariant SST conjecture, for example, the $c_L=18$ lattice theory $V_{A_9^2}$ represents the unique nonzero element of $A_{-36}\cong\Z/2$, while $V_{D_6^3}$ represents the trivial class. Both have vanishing primary invariant. Two further lattice theories, $V_{A_{17}A_1}$ and $V_{D_{10}E_7A_1}$, have the same nonzero primary invariant, and their difference represents the same nonzero element of $A_{-36}$. When divisibility conditions on the spectrum leave the ordinary class undetermined, we also use obstructions to equivariant lifts, multiplication by the Hopf element, and the secondary invariant.

\paragraph*{Layout}
Section~\ref{sec:background} reviews invariants and representatives of SQFTs and introduces the Ramond spectrum of left-moving chiral theories, the flavored elliptic genus, and equivariant TMF.
Section~\ref{sec:main} develops the method of taking successive preimages and derives criteria based on the elliptic genus and the mod-two elliptic genus.
Section~\ref{sec:old} recovers known examples using these criteria and derives a mod-two relation between the Ramond multiplicities of two theories at every energy level.
Section~\ref{sec:fresh} studies four lattice theories at $c_L=18$ and the difference of two of them.
Section~\ref{sec:remaining} uses obstructions to equivariant lifts, the ring structure of TMF, and the secondary invariant to determine the ordinary class in further degrees.
Section~\ref{sec:discussion} summarizes the results and discusses the scope of the criteria.
Appendix~\ref{app:conventions} fixes our conventions for the $\eta$ and $\theta$ functions.
Appendix~\ref{app:representatives} lists known SQFT representatives by homotopy degree.

\section{Background}\label{sec:background}

In positive homotopy degrees, sigma models with string manifolds as targets give SQFT representatives. In negative degrees, we look for representatives among left-moving chiral CFTs. We first review how circle reduction gives the primary invariant. We then explain how to compute the elliptic genus in the presence of a symmetry and how the equivariant long exact sequence constrains the ordinary class.

\subsection{Invariants and SQFT representatives}\label{sec:knownsqft}
Under the SST conjecture, a compact two-dimensional $(0,1)$ supersymmetric theory $\mathcal T$ determines a class $[\mathcal T]\in\pi_d\TMF$. At a conformal point, $d=2(c_R-c_L)$. We write $n=-d$ for the cohomological degree. Appendix~\ref{app:representatives} lists examples by homotopy degree~\cite[\S3.1 and Table~2]{Gukov:2018iiq}~\cite{Gaiotto:2019gef}.

\subsubsection{The primary invariant}
On the spatial circle, periodic boundary conditions for the fermions preserve the right-moving supercharge. Its square is proportional to $\bar L_0-c_R/24$, so states of positive right-moving energy cancel in the supertrace. When the Ramond space $\mathcal H_{\mathrm{Ramond}}$ carries fermion parity $(-1)^F$, the Ramond supertrace and the complex elliptic genus are
\begin{equation}\label{eq:genus}
 Z_{RR}(\mathcal T)=\operatorname{Tr}_{\mathcal H_{\mathrm{Ramond}}}(-1)^F q^{L_0-c_L/24}
 \bar q^{\bar L_0-c_R/24},\qquad
 \Phi_{\C}(\mathcal T)=\eta^{\,d}Z_{RR}(\mathcal T).
\end{equation}
Here $q=e^{2\pi i\tau}$, $\tau$ is the torus modulus, and $L_0,\bar L_0$ are the Virasoro zero modes. The power of the Dedekind function $\eta=q^{1/24}\prod_{j\ge1}(1-q^j)$ accounts for the gravitational anomaly.
Throughout this paper, the elliptic genus includes the factor $\eta^{\,d}=\eta^{-n}$ in both the complex and the $\KO$-valued cases. We use $Z_{RR}$ for the Ramond supertrace before multiplication by this factor. Both the supertrace and the individual sector characters include the vacuum energy shift.

Circle reduction gives supersymmetric quantum mechanics. At each spatial momentum, the right-moving supercharge has a $\KO$-valued index. Summing these indices with their momentum weights and multiplying by $\eta^{\,d}$ gives the $\KO$-valued elliptic genus. Under the SST conjecture this is the primary invariant~\cite{Tachikawa:2023lwf,Tachikawa:2023nne}
\begin{equation}\label{eq:primary}
 \Phi:\pi_d\TMF\longrightarrow\pi_d\KO((q)).
\end{equation}
We write $\Phi$ for the map and $\Phi(x)$ for its value on a class $x$. Complexifying each coefficient gives the $q$-expansion of the complex elliptic genus. For $x=[\mathcal T]$, this agrees with~\eqref{eq:genus} whenever the Ramond space is parity-graded. Explicitly,
\[
 \Phi_{\C}(x)=c\bigl(\Phi(x)\bigr),\qquad
 c:\pi_d\KO((q))\longrightarrow\pi_d\mathrm{KU}((q)).
\]
Whether complexification retains all the information in the primary invariant depends on the homotopy degree $d$.

For $d\equiv0,4\pmod8$, both coefficient groups are infinite cyclic.
With the standard generators, complexification acts by
\[
 \Phi_{\C}(x)=
 \begin{cases}
  \Phi(x),  & d\equiv0\pmod8,\\
  2\Phi(x), & d\equiv4\pmod8.
 \end{cases}
\]
The factor of two in the second line comes from the twofold degeneracy imposed by the quaternionic structure%
~\cite[Eq.~(1.10)]{Tachikawa:2023nne}. Thus the elliptic genus determines the primary invariant in both cases. For
$d\equiv3,5,6,7\pmod8$, the primary invariant vanishes identically
because $\pi_d\KO=0$.

For $d\equiv1,2\pmod8$ (respectively $n\equiv7,6\pmod8$), we have
$\pi_d\KO=\Z/2$, and the primary invariant is the mod-two
elliptic genus. At each spatial momentum, count the Ramond states
annihilated by the right-moving supercharge. For $d\equiv1$, count
these states in a single Ramond module, where fermion parity need
not be defined. For $d\equiv2$, an antiunitary
symmetry exchanges the two fermion parities, so count the states of
one parity. For example, if there are $N$ states of each parity with
zero right-moving energy at a given momentum, their contribution to the supertrace is
$N-N=0$, whereas the mod-two index at that momentum is $N\bmod 2$.

Under supersymmetry-preserving deformations, states counted
in this way enter or leave the right-moving zero-energy space in pairs.
Their number modulo two at each momentum is therefore invariant.
Weighting these counts by momentum and multiplying by $\eta^{\,d}$
gives $\Phi([\mathcal T])\in(\Z/2)((q))$%
~\cite[Eqs.~(1.7), (1.9) and (2.8)]{Tachikawa:2023nne}.
Complexification kills every mod-two coefficient, so reducing
$\Phi_{\C}(x)$ modulo two cannot recover $\Phi(x)$. Thus in these degrees
a class belongs to
\begin{equation}
 A_d=\ker\Phi
\end{equation}
precisely when every coefficient of its mod-two elliptic genus vanishes.

Rationally, the elliptic genus detects the entire free part of $\pi_d\TMF$. Consequently every element of $A_d$ has finite order \cite[Appendix C]{Tachikawa:2023lwf}.

\paragraph*{Terminology}
For an ordinary class $x$, we call $\Phi(x)$ the \emph{primary invariant} in every degree. We call its complexification the \emph{elliptic genus}. When $d\equiv0\pmod8$, we write $\Phi(x)$ for the common series. We retain the subscript in $\Phi_{\C}(x)$ whenever the distinction matters, in particular when complexification doubles the coefficients. For $d\equiv1,2\pmod8$, the \emph{mod-two elliptic genus} is $\Phi(x)$ itself. For either genus, we use \emph{flavored} when we keep track of the symmetry and \emph{ordinary} when we forget it.

\subsubsection{Representatives}
The chiral theory $(E_8)_1$ has $c_L=8$, $c_R=0$, and vacuum character $E_4/\eta^8$. Multiplying this character by $\eta^{-16}$ as in~\eqref{eq:genus} and writing $\Delta=\eta^{24}$ gives $\Phi([(E_8)_1])=E_4/\Delta$. This nonzero modular form determines the image of $[(E_8)_1]$ in the quotient of $\pi_{-16}\TMF$ by its torsion subgroup. Since the elliptic genus is multiplicative under tensor products, we can use this chiral theory to construct nontorsion classes in other degrees.

If $[\mathcal T]\in A_d$, its primary invariant vanishes, yet $[\mathcal T]$ may be a nonzero torsion class. For example, the self-dual spin extension of $D_8\times D_8$ has $c_L=16$ and vanishing primary invariant. Set $x=[\mathcal T_{\mathrm{Spin}(32)/\Z_2}]-[\mathcal T_{E_8\times E_8}]$. For $Sp(2)$ with its left-invariant framing, Ref.~\cite[Eqs.~(5.7)--(5.8)]{Tachikawa:2024ucm} computes the exponentiated pairing
\[
 \exp\bigl(2\pi i\langle x,[\Sigma(Sp(2))]\rangle\bigr)=e^{\pm2\pi i/3},
\]
where $\Sigma(Sp(2))$ denotes the sigma model with target $Sp(2)$. Thus $x$ generates $A_{-32}\cong\Z/3$. With the corresponding sign convention, $x$ is also the class represented by the $D_8\times D_8$ theory.

One geometric approach to such pairings uses the Ramond states to identify the fields that enter an index calculation~\cite{Tachikawa:2023lwf,Wada:2026dge,Li:2026lit}. Here we use the charges of these states directly. Even if the Ramond supertrace at zero chemical potential vanishes at every energy, a symmetry insertion can distinguish the representations carried by the two fermion parities.

\subsection{Left-moving chiral CFTs}\label{sec:rayhaun}

We consider unitary self-dual chiral fermionic CFTs described by vertex operator superalgebras (VOSAs). The right-moving sector contains only the vacuum, so setting the right-moving supercharge to zero satisfies the $(0,1)$ supersymmetry algebra, and $d=-2c_L$. All left-moving energy levels can contribute to the elliptic genus.

\Needspace{7\baselineskip}
\subsubsection{Chiral algebras and affine modules}\label{sec:chiralmodules}

\paragraph{Chiral states and local fields} A vertex operator algebra (VOA) encodes the operator products of local chiral fields on a state space $V$ graded by conformal weight. It specifies a vacuum $\mathbf1$, a conformal vector $\omega$, and a state--operator correspondence assigning a field $Y(a,z)$ to each $a\in V$. Its modes $a_{(n)}$ and the stress-tensor modes $L_n$ are defined by
\[
 Y(a,z)=\sum_{n\in\mathbb Z}a_{(n)}z^{-n-1},\qquad
 Y(\omega,z)=T(z)=\sum_{n\in\mathbb Z}L_n z^{-n-2}.
\]
The operators $L_n$ obey the Virasoro algebra with central charge $c$.
\[
 [L_m,L_n]=(m-n)L_{m+n}+\frac{c}{12}(m^3-m)\delta_{m+n,0}.
\]
The operator $L_0$ gives the conformal weight, and $L_{-1}$ generates translations. The central charge $c$ measures the conformal anomaly.

\paragraph{Current algebras} For conserved currents taking values in a simple Lie algebra $\mathfrak g$, the modes obey the affine Kac--Moody algebra
\[
 [J_m^a,J_n^b]=if^{ab}{}_cJ_{m+n}^c
       +km\kappa^{ab}\delta_{m+n,0}.
\]
Here $f^{ab}{}_c$ are the structure constants, $\kappa^{ab}$ is the invariant bilinear form, and $k$ is the affine level. The zero modes $J_0^a$ give the action of the finite-dimensional Lie algebra $\mathfrak g$ and preserve conformal weight.

\paragraph{Highest-weight modules at level $k$} To enumerate the integrable affine highest-weight modules at level $k$, first choose a system of positive roots of $\mathfrak g$. Write $\alpha_i^\vee$ for the simple coroots and $\omega_i$ for the dual fundamental weights, so that $\langle\omega_i,\alpha_j^\vee\rangle=\delta_{ij}$. For the highest root $\theta$, write $\theta^\vee=\sum_{i=1}^{\ell}a_i^\vee\alpha_i^\vee$, where $\ell$ is the rank. The irreducible integrable highest-weight modules at level $k$ are labeled by the finite-dimensional highest weights satisfying~\cite[Chs.~10 and~12]{Kac:1990gs}
\begin{equation}\label{eq:affineintegrability}
 \lambda=\sum_{i=1}^{\ell}m_i\omega_i,\qquad
 m_i\in\Z_{\ge0},\qquad
 \langle\lambda,\theta^\vee\rangle
   =\sum_{i=1}^{\ell}a_i^\vee m_i\le k .
\end{equation}
Integrability requires each vector to generate a finite-dimensional subrepresentation under the $\mathfrak{sl}_2$ associated with each simple root. The finite simple roots require nonnegative Dynkin labels $m_i$, and the affine simple root requires $m_0=k-\langle\lambda,\theta^\vee\rangle\ge0$, giving the upper bound in \eqref{eq:affineintegrability}.

\paragraph{Central charge and conformal weight} Let $\rho$ be half the sum of the positive roots and $h^\vee$ the dual Coxeter number. With long roots normalized to have squared length two, the Sugawara stress tensor constructed from the currents gives the affine central charge and the lowest conformal weight in the module of highest weight $\lambda$~\cite[Ch.~12]{Kac:1990gs}
\begin{equation}\label{eq:sugawarabackground}
 c(\mathfrak g_k)=\frac{k\dim\mathfrak g}{k+h^\vee},
 \qquad h_\lambda^{(k)}
 =\frac{(\lambda,\lambda+2\rho)}{2(k+h^\vee)}.
\end{equation}
The stress tensor is the normal-ordered quadratic expression $T_{\rm aff}=\kappa_{ab}{:}J^aJ^b{:}/[2(k+h^\vee)]$, with $\kappa_{ab}$ inverse to $\kappa^{ab}$. Requiring each current to have conformal weight one fixes the normalization. On an affine primary, all terms in $L_0$ containing positive modes vanish, leaving only the quadratic Casimir of the zero modes in the numerator, with eigenvalue $(\lambda,\lambda+2\rho)$. The grade-$r$ descendants in the module of highest weight $\lambda$ all have conformal weight $h_\lambda^{(k)}+r$ and form a finite-dimensional representation of the zero-mode algebra.

\subsubsection{Spin sectors and fermion parity}\label{sec:nsrbasics}

\paragraph{Fermion boundary conditions} Let $\sigma\sim\sigma+2\pi$ be the coordinate on the spatial circle. Antiperiodic (Neveu--Schwarz, NS) and periodic (Ramond, R) boundary conditions for the fermion field $\psi$ give two Hilbert spaces. When the Ramond space also carries a fermion-parity grading, the parity operator $P=(-1)^F$ splits both spaces into even and odd parts.
\begin{equation}\label{eq:nsrdefinition}
\begin{gathered}
\begin{array}{c|c|c}
\text{State space}&\text{Spatial boundary condition}&P\text{ eigenvalue}\\\hline
\mathcal H_{\mathrm{NS}}^+&\psi(\sigma+2\pi)=-\psi(\sigma)&+1\ \text{(even)}\\
\mathcal H_{\mathrm{NS}}^-&\psi(\sigma+2\pi)=-\psi(\sigma)&-1\ \text{(odd)}\\
\mathcal H_{\mathrm R}^+&\psi(\sigma+2\pi)=+\psi(\sigma)&+1\ \text{(even)}\\
\mathcal H_{\mathrm R}^-&\psi(\sigma+2\pi)=+\psi(\sigma)&-1\ \text{(odd)}
\end{array},\\[3pt]
\mathcal H_s^\pm=\frac{1\pm P}{2}\mathcal H_s.
\end{gathered}
\end{equation}
Here $s=\mathrm{NS},\mathrm R$. The two Ramond parities belong to the same chiral theory.

In a vertex operator superalgebra, the prefix \emph{super} refers to the $\Z_2$ grading $V=V^{\bar0}\oplus V^{\bar1}$ by fermion parity. Exchanging parity-homogeneous fields gives the sign $(-1)^{|a||b|}$, with $|a|,|b|\in\{0,1\}$. The even part $W=V^{\bar0}$ is a VOA, and the odd part is a $W$-module. In the theories considered here, NS-even fields have integral conformal weights and NS-odd fields have weights in $\Z+\tfrac12$. Self-duality means that $V$ itself is the unique irreducible untwisted module up to isomorphism. The local fields give $V^{\bar0}=\mathcal H_{\mathrm{NS}}^+$ and $V^{\bar1}=\mathcal H_{\mathrm{NS}}^-$, while the Ramond sector comes from $P$-twisted modules~\cite[App.~B.3]{Rayhaun:2023pgc}~\cite[\S\S2.1--2.3]{Hohn:2023auw}.

\paragraph{Even and odd extensions and their sectors} To construct a VOSA from a current algebra, one first determines its even subalgebra $W$. Write $\boxtimes$ for fusion. An irreducible module invertible under fusion is called a \emph{simple current}. Fusion with it permutes the irreducible modules. To build $W$ from a smaller bosonic algebra, one can choose a subgroup $H$ of simple currents closed under fusion. In the unitary cases considered here, we require every module in $H$ to have integral conformal weight. Then $h_B+h_C-h_{B\boxtimes C}\in\Z$ for all $B,C\in H$, so these sectors are mutually local and can be adjoined to the bosonic algebra to form an \emph{even extension} $W$.

Next choose an order-two simple current $J$ of $W$ with half-integral conformal weight.
\[
 J\boxtimes J\cong W,\qquad h_J\in\Z+\tfrac12.
\]
In this unitary setting, $V=W\oplus J$ gives a \emph{fermionic extension}, with $W$ and $J$ the NS-even and NS-odd parts, respectively. For a given VOSA, $J$ is the isomorphism class of its odd part as a $W$-module. Order and conformal weight narrow down the candidates, and monodromy with the chosen $J$ determines the sector of each $W$-module. For self-duality one must also check that the extended algebra has only one irreducible untwisted module~\cite[Prop.~2.5, \S\S2.4--2.5 and \S3.1]{Hohn:2023auw}.

Let $M$ be an irreducible $W$-module of lowest conformal weight $h_M$. Define the simple-current monodromy charge by
\begin{equation}\label{eq:monodromycriterion}
 Q_J(M)=h_J+h_M-h_{J\boxtimes M}\pmod\Z.
\end{equation}
The exponent in the operator product $J(z)M(0)$ is $-Q_J(M)$ modulo integers, so a circuit around the origin in the plane gives the phase $e^{-2\pi i Q_J(M)}$. Monodromy phases multiply under fusion of simple currents, and $J$ has order two, so this phase squares to one. Passing from the plane to the cylinder gives an additional minus sign from the half-integral spin of $J$. Thus $Q_J(M)=0$ corresponds to the antiperiodic NS sector and $Q_J(M)=1/2$ to the periodic Ramond sector.

\paragraph{Ramond parity and supertraces} When the Ramond module is parity-graded, replacing $P$ by $-P$ interchanges $\mathcal H_{\mathrm R}^+$ and $\mathcal H_{\mathrm R}^-$~\cite[Remark~B.71]{Rayhaun:2023pgc}. This reverses the sign of the flavored supertrace and may change the class represented by the theory. The vanishing of the ordinary elliptic genus is independent of this choice. We fix the parity in each example and retain the relative signs in ordered differences of theories.

From now on we write $c=c_L$. Let $H_0$ be a Cartan charge operator. With $z$ the corresponding chemical potential, set $y=e^{2\pi iz}$ and define
\begin{equation}\label{eq:nsrsupertrace}
\begin{aligned}
 \chi_s^\pm(\tau,z)
   &=\operatorname{Tr}_{\mathcal H_s^\pm}
       q^{L_0-c/24}y^{H_0},\\
 Z_{RR}(\tau,z)
   &=\operatorname{Tr}_{\mathcal H_{\mathrm R}}
       Pq^{L_0-c/24}y^{H_0}
     =\chi_{\mathrm R}^+(\tau,z)-\chi_{\mathrm R}^-(\tau,z).
\end{aligned}
\end{equation}
The first R in \eqref{eq:nsrsupertrace} denotes periodicity around the spatial circle, so the trace runs over $\mathcal H_{\mathrm R}$. The second R denotes periodicity around the Euclidean time circle and corresponds to inserting $P$ in the trace. By contrast, the trace without $P$ has antiperiodic temporal boundary conditions. For the chiral theory $\mathcal T$, the flavored elliptic genus is
\[
 U_{\mathcal T}(\tau,z)=\eta(\tau)^{-n}Z_{RR}(\tau,z),\qquad n=2c.
\]
At $z=0$ this reduces to the ordinary elliptic genus in~\eqref{eq:genus}.

We also label the sectors by $i=0,1,2,3$.
\[
 (\mathcal H_0,\mathcal H_1,\mathcal H_2,\mathcal H_3)
 =(\mathcal H_{\mathrm{NS}}^+,\mathcal H_{\mathrm{NS}}^-,
   \mathcal H_{\mathrm R}^-,\mathcal H_{\mathrm R}^+).
\]
Setting $z=0$ in \eqref{eq:nsrsupertrace} gives~\cite[App.~D.3]{Rayhaun:2023pgc}
\begin{equation}\label{eq:raycharacter}
 \chi_i(\tau)=\operatorname{Tr}_{\mathcal H_i}q^{L_0-c/24},
 \qquad Z_{RR}(\tau,0)=\chi_3(\tau)-\chi_2(\tau).
\end{equation}

\subsubsection{The ordinary elliptic genus}\label{sec:ramondspectrum}
If the Ramond space is parity-graded, the coefficient of $q^{h-c/24}$ in the Ramond supertrace in~\eqref{eq:nsrsupertrace}, with symmetry insertion $g$, is
\[
 \operatorname{Tr}_{\mathcal H_{\rm R}^+[h]}g-
 \operatorname{Tr}_{\mathcal H_{\rm R}^-[h]}g,
\]
where $[h]$ denotes the $L_0=h$ subspace. At a given energy, the coefficient of the supertrace at $z=0$ vanishes whenever the even and odd representations have the same dimension. If their characters differ, inserting a suitable group element still distinguishes them~\cite[\S2]{Tachikawa:2023nne}~\cite[App.~D]{Kaidi:2024cbx}.

\paragraph{The Ramond spectrum from the current algebra}
For an irreducible highest-weight module $M_\lambda$ of the current algebra $\widehat{\mathfrak g}_k$, the affine character is defined by
\[
 \widehat{\chi}_\lambda(\tau,z)
 =\operatorname{Tr}_{M_\lambda}
 q^{L_0-c/24}y^{H_0}.
\]
It counts the affine primary and all its descendants, weighted by their conformal weights and charges. For a conformal extension, the characters of the individual spin sectors in~\eqref{eq:nsrsupertrace} decompose as
\[
 \chi_s^\pm(\tau,z)
 =\sum_\lambda N_{s,\lambda}^\pm
 \widehat{\chi}_\lambda(\tau,z),
 \qquad N_{s,\lambda}^\pm\in\Z_{\geq0}.
\]
To determine the Ramond spectrum, we must therefore identify the current algebra representations that occur in each sector and their multiplicities. Equation~\eqref{eq:affineintegrability} gives the allowed highest weights. At higher levels the extension may also contain representations that are noninvertible under fusion. The modular transformations of the affine characters constrain the multiplicities when the parent theory is holomorphic. Constructing the theory itself also requires compatible operator products. Once the even subalgebra and its modules are known, \eqref{eq:monodromycriterion} identifies the Ramond sectors, and the Sugawara formula~\eqref{eq:sugawarabackground} determines the lowest conformal weight of each affine module \cite[\S\S2--4]{Schellekens:1992db} \cite[Apps.~B.4 and D.2--D.3]{Rayhaun:2023pgc}.

Schellekens' list gives the $71$ possible weight-one Lie algebras of strongly rational holomorphic bosonic VOAs at $c=24$, including the zero algebra, the $24$-dimensional abelian algebra, and $69$ semisimple types. For the semisimple types the list also specifies the affine levels. All types are realized~\cite{Schellekens:1992db}~\cite[Thm.~6.4]{vEMS2020}~\cite{MollerScheithauer2024}.

\paragraph{Classification} Reference~\cite{BoyleSmith:2023xkd} classifies self-dual chiral fermionic CFTs with $c\le16$. Under the assumption of strong regularity, Theorem~D.19 of Ref.~\cite{Rayhaun:2023pgc} gives the classification for $c<23$, and Appendix~E.1 of the same reference lists the theories after factoring out all free fermions. Reference~\cite[\S\S2.3, 3.2 and 8.5, Table~8]{Hohn:2023auw} extends the classification to $c\le24$ under the assumptions of strong rationality and positive lowest weights for all nonvacuum irreducible modules, including twisted modules. Some counts at $c=23\tfrac12$ and $24$ also depend on the conjectured uniqueness of the shorter moonshine module.

\paragraph{Momenta and oscillators} In lattice models, we can read off the parity of a Ramond state directly from its momentum. Let $L=L^*$ be a positive-definite odd unimodular lattice of rank $r$, with $L^*=\{v:(v,L)\subset\Z\}$. Its even sublattice
\[
 \Lambda_0=\{p\in L:(p,p)\in2\Z\}
\]
has index two in $L$ so that $\det\Lambda_0=4$. Choose $j\in L$ of odd norm. Then $L=\Lambda_0\sqcup(j+\Lambda_0)$, the even algebra of the VOSA is $W=V_{\Lambda_0}$, and the odd simple current is $J=V_{j+\Lambda_0}$. The four irreducible modules of the even algebra are labeled by $\Lambda_0^*/\Lambda_0$~\cite[\S2.7]{Hohn:2023auw}~\cite[\S3.2]{Kawabata:2023nlt}.

For $p\in\Lambda_0^*$, an odd lattice field acquires the phase $e^{2\pi i(p,j)}$ on circling a momentum-$p$ state. Thus \eqref{eq:monodromycriterion} selects $L$ for NS momenta and $\Lambda_0^*\setminus L$ for Ramond momenta. Fix a characteristic vector $\kappa_0\in L$, so $(\kappa_0,v)\equiv(v,v)\pmod2$ for every $v\in L$. Then $s=\kappa_0/2$ pairs integrally with $\Lambda_0$ and half-integrally with $j$. Each Ramond momentum differs from $s$ by an element of $L^*=L$, and conversely every momentum in $s+L$ satisfies these pairing conditions. The Ramond momenta thus form $s+L$. Doubling them gives precisely the characteristic vectors $\kappa\in\kappa_0+2L$.

Choosing $s+\Lambda_0$ as the Ramond-even coset gives the following momenta in the four sectors.
\[
\begin{array}{c|cccc}
 &\mathrm{NS}^+&\mathrm{NS}^-&\mathrm R^+&\mathrm R^-\\\hline
 \text{Momentum coset}&\Lambda_0&j+\Lambda_0&s+\Lambda_0&s+j+\Lambda_0
\end{array}.
\]
The character of a coset $\mathcal P$ is
\begin{equation}\label{eq:raytheta}
 \chi_{\mathcal P}(\tau,z)=\frac{1}{\eta(\tau)^r}
     \sum_{p\in\mathcal P}q^{(p,p)/2}y^{(H,p)},\qquad y=e^{2\pi i z}.
\end{equation}
Here $H$ generates the chosen Cartan circle, and $\eta^{-r}$ accounts for the oscillator excitations and the vacuum energy. Subtracting the characters of the two Ramond cosets gives the flavored supertrace~\cite[\S3.2]{Kawabata:2023nlt}. Even before enumerating the momenta, we can determine the fractional part of the conformal weight. By the van der Blij lemma~\cite{VanDerBlij}, the squared norm of every characteristic vector of an integral unimodular lattice is congruent modulo eight to the signature of the lattice (the number of positive eigenvalues minus the number of negative ones). For a Ramond momentum $p$ in a positive-definite lattice, applying the lemma to the characteristic vector $2p$ gives $p^2/2\equiv r/8\pmod 1$, and oscillators increase the weight by integers.

\paragraph{ADE lattice extensions}
The momentum formula above gives the Ramond spectrum of a given odd
unimodular lattice $L$. For a level-one ADE current algebra one can
also construct such an $L$ starting from the root lattice $L_{\mathrm{rt}}$,
since the affine vacuum module is the lattice VOA of $L_{\mathrm{rt}}$.
The irreducible modules are labeled by the discriminant group $D_{\mathrm{rt}}=L_{\mathrm{rt}}^*/L_{\mathrm{rt}}$. Fusion is coset addition, so every irreducible module is a simple current. Write $q_{\mathrm{rt}}(\gamma)=(\gamma,\gamma)/2\bmod\Z$ for the conformal weight modulo integers and $b_{\mathrm{rt}}(\gamma,\gamma')=(\gamma,\gamma')\bmod\Z$ for the discriminant pairing. An even extension corresponds to a subgroup $H\subset D_{\mathrm{rt}}$ with $q_{\mathrm{rt}}|_H=0$. Adjoining its cosets gives an even lattice $\Lambda_0$. The new discriminant group is $H^\perp/H$, with orthogonality taken with respect to $b_{\mathrm{rt}}$. A fermionic extension requires a coset $j+H$ of order two in this quotient with $q_{\mathrm{rt}}=1/2$. Equivalently, a representative must satisfy $j\in H^\perp$, $2j\in H$, and $q_{\mathrm{rt}}(j)=1/2$. Adjoining the corresponding coset to $\Lambda_0$ gives an odd integral lattice $L$~\cite{FrenkelKac1980}~\cite[\S2.7]{Hohn:2023auw}.

If $L$ is to be self-dual, we can use the determinant to narrow the search in advance. Set $N=|H|$. Applying $\det M'=\det M/[M':M]^2$ to each finite-index lattice extension $M\subset M'$ gives
\[
 \begin{array}{ccccc}
 L_{\mathrm{rt}}&\xrightarrow{\ \text{even extension, index }N\ }&
 \Lambda_0&\xrightarrow{\ \text{fermionic extension, index }2\ }&L\\[-1pt]
 \det L_{\mathrm{rt}}=(2N)^2&&\det\Lambda_0=4&&\det L=1 .
 \end{array}
\]

\subsection{Equivariant TMF}\label{sec:equivariantbackground}
Couple the theory to a flat background gauge field with trivial holonomy around the spatial circle. Varying the holonomy $g$ around the Euclidean time circle then amounts to inserting $g$ in the Ramond trace. Even when the flavored supertrace vanishes at the identity, its values at other group elements can help determine the ordinary class of the theory. To exploit this dependence on $g$, we use the relation in equivariant TMF between forgetting the symmetry and multiplication by the Euler class. We restrict attention to the simplest nonabelian symmetry, $SU(2)$.

\subsubsection{Level and anomaly}\label{sec:level}
Choose an $SU(2)$ symmetry that preserves the supercharge. Set $t^a=\sigma^a/2$ with $\sigma^a$ the Pauli matrices, so $\operatorname{tr}_{\mathbf2}(t^at^b)=\delta^{ab}/2$. The left-moving current operator product is
\begin{equation}\label{eq:levelOPE}
J_L^a(w)J_L^b(0)\sim\frac{k_L\delta^{ab}}{2w^2}
+\frac{i\epsilon^{abc}J_L^c(0)}{w}.
\end{equation}
The coefficient of the double pole fixes the left-moving level $k_L$. Restricting this term to the chosen generators gives the induced level of a subgroup. Including the right-moving level, defined analogously, gives the flavor anomaly level $k=k_L-k_R$. In a purely left-moving theory, $k_R=0$. We normalize the flavor anomaly as $-kc_2\in H^4(BSU(2);\Z)$, where $c_2$ is the second Chern class of the fundamental doublet. One left-moving complex doublet contains four real fermions and gives $(n,k)=(4,1)$.

For a $G$-space $X$, we write $\TMF_G^{n,k}(X)$ for the equivariant TMF group with gravitational degree $n$ and flavor anomaly level $k$. We omit $X$ when it is a point. We use genuine equivariant TMF, which allows degree shifts by real representations~\cite{GepnerMeier,Lin:2024qqk}. For $G=SU(2)$, let $V=\mathbb H$ be the fundamental doublet viewed as a four-dimensional real representation. In the representation grading, the pair $(n,k)$ stands for
\[
 n\mathbf1+k(V-4\mathbf1),
\]
where $\mathbf1$ is the trivial real line. Forgetting the action turns $V$ into four trivial lines, leaving only the ordinary degree $n$. Suspending by $V$ shifts the pair by $(4,1)$. We use both facts below to explain the derivation of the long exact sequence.

\subsubsection{Torus characters and Jacobi forms}\label{sec:torus}
Every element of $SU(2)$ is conjugate to an element of its maximal torus. To compute a character, it therefore suffices to restrict the action along the embedding
\begin{equation}\label{eq:cartaninclusion}
\iota:U(1)\longrightarrow SU(2),\qquad
 e^{i\theta}\longmapsto\operatorname{diag}(e^{i\theta},e^{-i\theta})
 =\exp(i\theta H),\qquad H=2t^3.
\end{equation}
The fundamental doublet has charges $+1,-1$. If $u$ is the first Chern class of the complex line bundle of charge one, then $\iota^*(-c_2)=u^2$. Thus the flavor anomaly restricts to $ku^2$ on the torus. We use the same $k$ for the second grading of $\TMF_{U(1)}^{n,k}$. The Weyl group exchanges the two charges, so characters coming from $SU(2)$ are even in $z$.

For $G=SU(2)$ we write $\Phi_G$ for the equivariant $\KO$-valued elliptic genus. We omit the subscript when the group is clear from the argument. Forgetting the action on each coefficient gives the primary invariant of the underlying class,
\[
 \Phi_G\colon\TMF_G^{n,k}\longrightarrow\KO_G^n(\mathrm{pt})((q)),
 \qquad \operatorname{res}^{G}_{1}\Phi_G(x)=\Phi(F(x)).
\]
Complexifying the coefficients and taking their characters on the maximal torus gives the $q$-expansion of the flavored elliptic genus $U_x$. For $n\equiv0\pmod4$, torus restriction followed by the multiplicative character map gives
\begin{equation}\label{eq:jacobicharacter}
 \chi_{SU(2)}:\quad \TMF_{SU(2)}^{n,k}\xrightarrow{\ \iota^*\ }
 \TMF_{U(1)}^{n,k}\xrightarrow{\ \mathrm{char}\ } J^{!}_{-n/2,k}(\Z).
\end{equation}
We write $U_x=\chi_{SU(2)}(x)$. Forgetting the symmetry gives the ordinary elliptic genus, $U_x(\tau,0)=\Phi_{\C}(F(x))(\tau)$. The target consists of weakly holomorphic Jacobi forms of weight $-n/2$ and index $k$ with integral Fourier coefficients. In the remaining degrees $U_x$ vanishes identically, although $\Phi(x)$ may still distinguish classes~\cite[Eqs.~(2.63), (2.66)--(2.67) and (B.6)--(B.7)]{Lin:2024qqk}. A Jacobi form $f$ of weight $w$ and index $m$ satisfies the following transformation laws for $\left(\begin{smallmatrix}A&B\\ C&D\end{smallmatrix}\right)\in SL_2(\Z)$ and $r,s\in\Z$.
\begin{align}\label{eq:jacobidefinition}
 f\!\left(\frac{A\tau+B}{C\tau+D},\frac{z}{C\tau+D}\right)
 &=(C\tau+D)^w e^{2\pi i m C z^2/(C\tau+D)}f(\tau,z),\nonumber\\
 f(\tau,z+r\tau+s)&=e^{-2\pi i m(r^2\tau+2rz)}f(\tau,z).
\end{align}
The first law corresponds to a change of homology basis on the torus, and the second relates different descriptions of the same flat background. In the Fourier expansion
\[
 f(\tau,z)=\sum_{\ell,j}c(\ell,j)q^\ell y^j,\qquad
 q=e^{2\pi i\tau},\quad y=e^{2\pi iz},
\]
the second transformation rule gives $c(\ell,j)=c(\ell+rj+mr^2,j+2mr)$.

The three types of Jacobi forms used here are all holomorphic for $\operatorname{Im}\tau>0$ and $z\in\C$. They differ in their behavior at the cusp $q=0$. We retain the charge variable $y$ when testing for a pole. For a weakly holomorphic form the powers of $q$ need only be bounded below. Thus there is an integer $p\ge0$ such that
\[
 f=O(q^{-p}),\qquad\text{i.e.}\quad c(\ell,j)=0\quad(\ell<-p,\ \text{all }j).
\]
The integer $p$ is an upper bound on the pole order, and the smallest such $p$ is the actual pole order. If we can take $p=0$, we call $f$ a weak Jacobi form. A holomorphic Jacobi form must also satisfy $4m\ell-j^2\ge0$ for every nonzero coefficient.

For the full modular group with trivial multiplier, the ring of weak Jacobi forms of even weight is~\cite{EZ,Gritsenko:2018cbz}
\begin{equation}\label{eq:jacobiringbackground}
 \bigoplus_{w\in2\Z,\,m\ge0}J^{\rm weak}_{w,m}
 =\C[E_4,E_6,\phi_{-2,1},\phi_{0,1}].
\end{equation}
The Eisenstein series $E_4=c_4$ and $E_6=c_6$ have index zero. The discriminant $\Delta=(E_4^3-E_6^2)/1728=\eta^{24}=q+O(q^2)$ has a simple zero at $q=0$ and no zeros in the upper half-plane. If $f=O(q^{-p})$, multiplication by $\Delta^p$ removes any pole at the cusp, so $\Delta^p f$ is a weak Jacobi form. Allowing poles of arbitrary finite order amounts to adjoining $\Delta^{-1}$ to the ring. With the theta function conventions of Appendix~\ref{app:conventions}, the two generators of index one are
\begin{align}\label{eq:jacobigenerators}
 \phi_{-2,1}(\tau,z)&=-\frac{\vartheta_1(\tau,z)^2}{\eta(\tau)^6}
 =y+y^{-1}-2+O(q),\nonumber\\
 \phi_{0,1}(\tau,z)&=4\sum_{j=2}^4
 \frac{\vartheta_j(\tau,z)^2}{\vartheta_j(\tau,0)^2}
 =y+y^{-1}+10+O(q).
\end{align}
The subscripts give the weight and index, respectively. Since $\vartheta_1$ has a simple zero at $z=0$, the first generator has a double zero there. The second takes the value $12$. Both are weak Jacobi forms, and in each the term $q^0y$ has negative discriminant.

\paragraph{Equivariant SST conjecture} Equation~\eqref{eq:jacobicharacter} starts with a topological class. To identify $U_{\mathcal T}$ with $U_x$, we need a lift $x$ of the ordinary class of the theory to the domain of this map. Following Refs.~\cite[Conjectures~1.43 and~A.8]{Tachikawa:2023lwf} and~\cite{Tachikawa:2025awi}, we formulate the physical input as follows.
\Needspace{12\baselineskip}
\begin{assumption}[Equivariant SST]\label{ass:equivlift}
\leavevmode\par\smallskip\noindent\fbox{\begin{minipage}{.95\linewidth}
For each chiral theory $\mathcal T$ and each choice of $SU(2)$ symmetry used below, we assume that there is an integral class $x\in\TMF_{SU(2)}^{n,k}$ whose image $F(x)=[\mathcal T]$ under the forgetful map is the ordinary class given by the SST correspondence. Whenever we use the flavored elliptic genus, the lift satisfies
\begin{equation}\label{eq:equivariant-lift}
 U_x(\tau,z)=U_{\mathcal T}(\tau,z)
 =\eta(\tau)^{-n}\operatorname{Tr}_{\mathcal H_{\mathrm R}}
 \!\left[(-1)^F q^{L_0-c_L/24}y^{H_0}\right].
\end{equation}
These assignments respect sums, tensor products and the realization of the Euler class by free fermions.
\end{minipage}}
\end{assumption}
Modular covariance requires $U_{\mathcal T}$ to transform as in \eqref{eq:jacobidefinition}. The lift also places it in the integral image of \eqref{eq:jacobicharacter} and specifies the ordinary class obtained by forgetting the symmetry. To retain mod-two information, we also require $\Phi(x)$ to agree with the equivariant $\KO$-valued elliptic genus computed from the Ramond spectrum and its real structure, as specified in Conjecture~\ref{ass:realindex}.

For a purely left-moving theory, \eqref{eq:equivariant-lift} relates the pole bound to the Ramond spectrum. If $U_{\mathcal T}\ne0$, let $h_{\min}$ be the lowest conformal weight at which the even and odd characters differ as functions of $y$. Since $\eta=q^{1/24}(1+O(q))$ and $n=2c_L$,
\[
 \operatorname{ord}_{q=0}U_{\mathcal T}
 =h_{\min}-\frac{c_L}{24}-\frac{n}{24}
 =h_{\min}-\frac n{16}.
\]
A lower bound on $h_{\min}$ therefore gives an upper bound $p$ on the pole order. For the flavored mod-two elliptic genus we establish a separate pole bound using the multiplicities selected by the real structure.

\subsubsection{The forgetful map and the Euler class}
Let $G=SU(2)$ act on $V=\mathbb H$ by left multiplication. Consider the closed unit disk $D(V)$ and its boundary sphere $S(V)$. The whole group fixes the center, whereas every boundary point has trivial stabilizer. This allows us to realize the forgetful map $F$ by restricting a class on the disk to its boundary and to determine the kernel of $F$ from the exact sequence of the pair~\cite{Lin:2024qqk,Tachikawa:2025awi}.

In the long exact sequence of the pair, the map immediately preceding restriction to the boundary takes a relative class and forgets its boundary trivialization.\footnote{A relative class on $(X,A)$ consists of a class on $X$ together with a trivialization on $A$, up to homotopy. For a disk and its boundary one can collapse the entire boundary to a basepoint and take reduced equivariant TMF on the quotient. Forgetting the trivialization gives an absolute equivariant class on $X$. The image of this map consists precisely of the classes that restrict to zero on $A$. Different trivializations can give different relative classes.} We explain the three vertical isomorphisms from right to left.
\begin{equation}\label{eq:les}
\boxed{\begin{tikzcd}[ampersand replacement=\&,column sep=2em,row sep=2em]
\TMF_G^{n,k}(D(V),S(V)) \arrow[r] \arrow[d,"\cong"'] \&
\TMF_G^{n,k}(D(V)) \arrow[r] \arrow[d,"\cong"'] \&
\TMF_G^{n,k}(S(V)) \arrow[d,"\cong"']\\
\TMF_G^{n-4,k-1} \arrow[r,"\psi\,\cdot"'] \&
\TMF_G^{n,k} \arrow[r,"F"'] \& \TMF^n
\end{tikzcd}}
\end{equation}

\paragraph{The boundary sphere} The unit quaternions form the group $G$ itself. On a single orbit $G/H$, equivariance determines the entire class from its restriction to the basepoint with the action of the stabilizer $H$. Here $S(V)=G/\{1\}$, so no symmetry remains. The representation $V$ contributes only its dimension, and the grading reduces to $n$. Thus $\TMF_G^{n,k}(S(V))=\TMF_G^{n,k}(G)\cong\TMF^n$.

\paragraph{The disk} The radial contraction $v\mapsto(1-t)v$, $0\le t\le1$, commutes with the group action. Evaluation at the center therefore identifies the equivariant cohomology of the disk with that of a point, retaining the full symmetry. Restriction to the boundary gives the map $F$ in the bottom row. On the flavored elliptic genus, this amounts to setting $z=0$.

\paragraph{Relative cohomology} Collapsing the entire boundary to a point gives $D(V)/S(V)=V\cup\{\infty\}=S^V$. This is a four-sphere with the specified $G$ action. Taking reduced cohomology on this representation sphere subtracts $V$ from the representation degree. Explicitly,
\[
 n\mathbf1+k(V-4\mathbf1)-V=(n-4)\mathbf1+(k-1)(V-4\mathbf1).
\]
Forgetting the boundary trivialization and evaluating at the center amounts to pulling the suspended class back along the zero section. By definition, this is multiplication by the Euler class $\psi\in\TMF_G^{4,1}$. Four real left-moving fermions realize $\psi$. We write $\Phi(\psi)$ for its equivariant $\KO$-valued elliptic genus and $\phi=U_\psi=\phi_{-2,1}$ for its flavored elliptic genus in our parity convention.

Consequently, for every integer $m$ we have
\[
 mF(x)=0\quad\Longleftrightarrow\quad mx\in\psi\,\TMF_G^{n-4,k-1}.
\]
If $F(x)$ has finite order, its order $E_0$ is the least positive $m$ for which $mx$ admits an integral preimage under multiplication by $\psi$.

\Needspace{25\baselineskip}\section{Main criteria}\label{sec:main}

\subsection{Iteratively taking preimages}\label{sec:method}

Let $n=2c_L$ for a purely left-moving chiral fermionic theory.
When its primary invariant vanishes, we would like to determine which element of $A_{-n}\subset\TMF^n$ the theory represents.
To distinguish charged states whose contributions cancel after we forget the symmetry, we retain an $SU(2)_k$ current subgroup with $k>0$.

By the equivariant SST conjecture (Conjecture~\ref{ass:equivlift}), the theory with this symmetry admits an integral lift $x\in\TMF_{SU(2)}^{n,k}$.
The ordinary class we seek is $F(x)$.
We call the bidegree $(n,k)$ at which we begin taking preimages the \textbf{starting pair}.
We also allow $x$ to be the difference of the equivariant TMF classes of two theories with the same starting pair.
In this case we require only that the two ordinary classes have the same primary invariant.

\paragraph*{Taking a single preimage}
Even when $\Phi(x)$ is nonzero, $F(x)$ may vanish.
By exactness of \eqref{eq:les}, $F(x)=0$ if and only if $x=\psi x_1$ for some integral equivariant class $x_1$. Since $\psi$ has bidegree $(4,1)$, the bidegree of $x_1$ is $(n-4,k-1)$.

First consider $k=1$.
Then $x_1$ already has level zero.
At level zero the forgetful map is an isomorphism in every degree $r$,
\begin{equation}\label{eq:levelzerocell}
 F:\TMF_{SU(2)}^{r,0}\xrightarrow{\;\simeq\;}\TMF^r=\pi_{-r}\TMF .
\end{equation}
In the cellular description of Ref.~\cite[App.~B, Prop.~B.22]{Lin:2024qqk}, level zero corresponds to the pointed space $\mathbb H\mathrm P^1\cong S^4$, and the degree shift exactly cancels the fourfold suspension.
The inverse equips an ordinary class with the trivial action.

We use this isomorphism throughout to identify classes at level zero with ordinary classes.
Write $U=U_x$ for the flavored elliptic genus of $x$ and $\phi=U_\psi=\phi_{-2,1}$.
If $F(x)=0$, then
\[
 \frac{U(\tau,z)}{\phi(\tau,z)}
 =\Phi_{\C}(x_1)(\tau)\in\Phi_{\C}(\TMF^{n-4})\qquad(k=1).
\]
We can compute the left-hand side from the charged Ramond spectrum.
Even if the quotient is independent of $z$ and has integral coefficients, it may lie outside this image.
Whenever this happens, we conclude that $F(x)\ne0$.

\paragraph*{Successive preimages and the endpoint}
For $k>1$, the first preimage still has positive level.
To apply exactness again, we write the bottom row of \eqref{eq:les} in bidegrees $(n,k)$ and $(n-4,k-1)$, with a vertical equality sign marking the group common to both rows.
\begin{equation}\label{eq:twochains}
\begin{tikzcd}[ampersand replacement=\&,column sep=2.7em,row sep=1.6em]
 \& \TMF_{SU(2)}^{n-4,k-1}\arrow[r,"\psi\,\cdot"]\arrow[d,equal]
 \& \TMF_{SU(2)}^{n,k}\arrow[r,"F"] \& \TMF^n \\
 \TMF_{SU(2)}^{n-8,k-2}\arrow[r,"\psi\,\cdot"]
 \& \TMF_{SU(2)}^{n-4,k-1}\arrow[r,"F"] \& \TMF^{n-4} \&
\end{tikzcd}
\end{equation}
Starting with $x$ in the top row, we take a preimage $x_1$ to its left and regard $x_1$ as an element of the middle group in the bottom row.
We can take a further preimage $x_2$ if and only if $F(x_1)=0$.
Taking each preimage lowers the level by one.
Our aim is to reach level zero and use the constraints on the primary invariant of an ordinary class to test the charged spectrum at the starting point.
We therefore call the target bidegree $(r,0)$ at level zero the \textbf{endpoint}, or simply the endpoint $r$.
\[
 \underbrace{(n,k)}_{\text{starting pair}}
 \longrightarrow(n-4,k-1)\longrightarrow\cdots\longrightarrow
 \underbrace{(n-4k,0)}_{\text{endpoint}},\qquad r=n-4k .
\]
These arrows indicate the direction in which we take preimages, following a zigzag path from right to left in \eqref{eq:twochains}.

\subsubsection{Intermediate multipliers}\label{sec:iteratedcriterion}

Even if $F(x_1)$ in the bottom row is nonzero, as long as it has finite order we can choose a positive integer $e_1$ that kills it and hence write $e_1x_1=\psi x_2$. \footnote{To justify our notation, we capitalize $E_0$ since it is the quantity that we are after, while the lower case $e_i$'s should be viewed as input instead.}

The same idea applies at the starting point.
Let $E_0$ denote the order of $F(x)$.
Since $F(x)\in A_{-n}$, its order is finite, and $E_0=1$ precisely when $F(x)=0$.
We can therefore take a preimage of $E_0x$ in the first step.
We can then continue as long as some positive integer $e_i$ kills the ordinary image $F(x_i)$ at each step.
Suppose we can do this at every step, so that $E_0x=\psi x_1$ and $e_i x_i=\psi x_{i+1}$ for $1\le i<k$.
Set $M=E_0e_1\cdots e_{k-1}$ and $r=n-4k$.
We combine these relations, apply the equivariant $\KO$-valued elliptic genus, and then complexify to obtain
\begin{equation}\label{eq:steps}
\boxed{\begin{aligned}
 Mx&=\psi^k x_k,\\
 M\Phi(x)&=\Phi(\psi)^k\Phi(x_k),\\
 MU_x&=\phi^k\Phi_{\C}(x_k).
\end{aligned}}
\end{equation}
Here $x_k\in\TMF^r$ by \eqref{eq:levelzerocell}. Both $\Phi(x_k)$ and its complexification enter the products as scalar series with trivial $SU(2)$ action.
If the primary invariant $\Phi(F(x_i))$ vanishes, then $F(x_i)\in A_{-(n-4i)}$.
We may take $e_i$ to be the exponent of this group, the least positive integer that kills every element.
If we already know that $F(x_i)=0$, we may take $e_i=1$.
At the endpoint we do not need to take any further preimage, so $x_k$ may have a nonzero free part.

\paragraph*{Existence of successive preimages}
Suppose $U$ vanishes to order at least $2k$ at $z=0$, including the case
$U=0$. We construct the preimages one at a time. Since $E_0F(x)=0$,
exactness gives $x_1$ with $\psi x_1=E_0x$. Now suppose we have reached
$x_i$, where $1\le i<k$. The steps already taken give
$\psi^i x_i=E_0e_1\cdots e_{i-1}x$. Taking the flavored elliptic genus gives
$\phi^i U_{x_i}=E_0e_1\cdots e_{i-1}U_x$.
Dividing by $\phi^i$ recovers $U_{x_i}$. Setting $z=0$ then
forgets the group action, so
\begin{equation}\label{eq:intermediate}
 \Phi_{\C}(F(x_i))=E_0e_1\cdots e_{i-1}
 \left.\frac{U(\tau,z)}{\phi(\tau,z)^i}\right|_{z=0}.
\end{equation}
Since $\phi$ has a double zero at $z=0$, the quotient vanishes there
to order at least $2(k-i)>0$. Thus $F(x_i)$ has vanishing ordinary elliptic
genus and hence finite order \cite[App.~C]{Tachikawa:2023lwf}.
Choose a positive integer $e_i$ that kills $F(x_i)$. Exactness now
gives $x_{i+1}$ with $\psi x_{i+1}=e_i x_i$, completing the induction.
Conversely, once we reach the endpoint, the last line of \eqref{eq:steps} shows that a positive integer multiple of $U_x$ is divisible by $\phi^k$. Thus $U_x$ vanishes to order at least $2k$ at $z=0$.

To choose $e_i$ using the exponent of $A_{-(n-4i)}$, we check that
$F(x_i)$ belongs to this kernel. In intermediate degrees
$n-4i\equiv0,4\pmod8$, complexification is injective, so the vanishing
just proved suffices. In degrees $n-4i\equiv6,7\pmod8$, membership
requires every coefficient of the ordinary mod-two elliptic genus
of $F(x_i)$ to vanish. In the remaining degrees the ordinary
$\KO$ coefficient group is zero, so $F(x_i)$ automatically belongs to $A_{-(n-4i)}$.

\paragraph*{Bounds on the order}
The last two lines of \eqref{eq:steps} give two tests for the order $E_0$.
For the equivariant $\KO$-valued elliptic genus, let $d$ be the least positive integer such that
\[
 d\Phi(x)\in\Phi(\psi)^k\Phi(\TMF^r).
\]
For the flavored elliptic genus, use the least positive integer $d$ such that
\[
 dU_x\in\phi^k\Phi_{\C}(\TMF^r).
\]
These two values of $d$ can differ. In each test the right-hand side is an additive subgroup, so every admissible multiplier is a multiple of the corresponding $d$.
In particular, $d$ divides $M$, giving
\begin{equation}\label{eq:commonorder}
 d\mid E_0e_1\cdots e_{k-1},\qquad
 \boxed{\frac{d}{\gcd(d,e_1\cdots e_{k-1})}\mid E_0}.
\end{equation}

After cancelling the factors already present in the intermediate multipliers, a divisor greater than one proves that $F(x)\ne0$. If the divisor is one, the divisibility condition alone does not imply that $F(x)=0$. In certain degrees, comparison with a suitable reference class can then prove vanishing, as explained in Sections~\ref{sec:complexmethod} and~\ref{sec:realKOmethod} and illustrated in Section~\ref{sec:modelD}. In other degrees, even the full equivariant $\KO$-valued elliptic genus may fail to distinguish the zero class from a nonzero torsion class, as shown in Sections~\ref{sec:liftcases} and~\ref{sec:eight}.

\subsubsection{Choice of flavor anomaly}\label{sec:currentchoice}\label{sec:endpoints}

The theory fixes the gravitational anomaly $n$.
By choosing the current subgroup we can vary the flavor anomaly $k$, the level of the $SU(2)$ action.
If we choose embeddings of Dynkin index $I_i$ in simple factors of levels $m_i$, the diagonal action has level $\sum_i m_iI_i$.
A long-root embedding, for example, has index one.

The endpoint of the successive preimages always has level zero, but its degree $r=n-4k$ varies with $k$.
This suggests how to choose the flavor anomaly.
We first select a degree $r$ in which the primary invariant is strongly constrained, then look for an $SU(2)_k$ subgroup of the current algebra with
\[
 \boxed{k=\frac{n-r}{4}\in\Z_{>0}.}
\]
When comparing the available levels, we must also account for the effect of the intermediate multipliers on these constraints, as in \eqref{eq:commonorder}.

\paragraph*{Integrality at the endpoint}
At the endpoint, we need to know which series can occur as the primary invariant of an ordinary TMF class and which can occur as its elliptic genus.

By~\cite[Prop.~4.6]{Hopkins}
and~\cite[Fact~C.3]{Tachikawa:2023lwf},
the image of
\[
 \Phi_{\C}:\pi_{4\bullet}\TMF\longrightarrow\MF_{2\bullet}
\]
has a $\Z$-basis consisting of the monomials
\[
 a_{u,v,\delta}\,E_4^u E_6^v\Delta^\delta,
 \qquad
 u\in\Z_{\geq0},\quad v\in\{0,1\},\quad\delta\in\Z,
\]
where
\begin{equation}\label{eq:monomialdivisibility}
 \boxed{
 a_{u,v,\delta}=
 \begin{cases}
 \displaystyle\frac{24}{\gcd(24,\delta)}
     & u=v=0,\\[6pt]
 2   & v=1,\\
 1   & \text{otherwise}.
 \end{cases}}
\end{equation}
The restriction $v\leq1$ follows from the identity
$E_6^2=E_4^3-1728\Delta$.
The factor of two for $v=1$ arises from complexification
in real $K$-theory~\cite[Remark~C.6]{Tachikawa:2023lwf}.
Thus the additional divisibility condition specific to TMF
occurs only for pure powers of $\Delta$.

For the mod-two elliptic genus, the analogous restrictions
also occur only for pure powers of $\Delta$, with the
allowed exponents depending on the degree modulo eight
\cite[\S4.1]{Tachikawa:2023nne}
\cite[Fact~C.7 and Remark~C.8]{Tachikawa:2023lwf}.

Write $j=E_4^3/\Delta=q^{-1}+744+\cdots$.
When $\KO^r(\mathrm{pt})$ is nonzero, we choose a generator $\epsilon_r$ and write $\Phi(x_k)$ as $\epsilon_r$ times a scalar series.
The following table gives the form of this series.
The polynomial $P$ has coefficients in the group in the second column, and in the two mod-two rows we also reduce the modular forms modulo two.
Using $E_4^3=j\Delta$, we can absorb every third power of $E_4$ into a polynomial in $j$.
With $u$ now restricted to $\{0,1,2\}$, the weight condition in the last column uniquely determines $u$ and the integer $\delta$.
\[
\begin{array}{c|c|c|c}
 r\bmod8 & \KO^r(\mathrm{pt}) & \text{Scalar series} &\text{Weight condition}\\ \hline
 0 &\Z & E_4^u\Delta^\delta P(j)&4u+12\delta=-r/2\\
 7 &\mathbb F_2 & E_4^u\Delta^\delta P(j)&4u+12\delta=-(r+1)/2\\
 6 &\mathbb F_2 & E_4^u\Delta^\delta P(j)&4u+12\delta=-(r+2)/2\\
 4 &\Z & E_6 E_4^u\Delta^\delta P(j)&6+4u+12\delta=-r/2\\
 1,2,3,5 &0&0&\text{--}
\end{array}
\]
To translate the above restrictions into conditions
on the polynomial $P(j)$, note that
\[
 E_4^u E_6^v\Delta^\delta j^m
 =E_4^{u+3m}E_6^v\Delta^{\delta-m}.
\]
For every $m>0$, the monomial on the right contains
a positive power of $E_4$.
Hence, apart from the factor of two associated with
complexification, the coefficients of all positive
powers of $j$ are unrestricted.
A pure power of $\Delta$ occurs only when
\[
 \boxed{u=v=m=0.}
\]
Consequently, the only coefficient of $P(j)$ that can
be subject to an additional constraint is its constant
term $P(0)$.
This should be distinguished from the constant term
of the $q$-expansion.
For example, $P(j)=j$ gives $P(0)=0$, whereas
$P(j(\tau))|_{q^0}=744$.

Combining~\eqref{eq:monomialdivisibility} with the
corresponding result for the mod-two elliptic genus,
we obtain the following restrictions on the $\KO$-valued elliptic genus of an ordinary class.
\begin{equation}\label{eq:endpointall}
\boxed{\begin{aligned}
 &u=0,\quad r\equiv0\pmod8
 &&\Longrightarrow\quad \frac{24}{\gcd(24,\delta)}\mid P(0),\\
 &u=0,\quad r\equiv7\pmod8,\quad\delta\bmod8\in\{2,3,5,6,7\}
 &&\Longrightarrow\quad P(0)=0,\\
 &u=0,\quad r\equiv6\pmod8,\quad\delta\bmod8\in\{3,6,7\}
 &&\Longrightarrow\quad P(0)=0.
\end{aligned}}
\end{equation}
To apply these restrictions to $MU/\phi^k$, we must account for complexification.
In the two degrees modulo eight with coefficient group $\Z$, complexification acts coefficientwise by
\begin{equation}\label{eq:complexificationcriterion}
 c_r:\KO^r(\mathrm{pt})\longrightarrow\mathrm{KU}^r(\mathrm{pt}),\qquad
 m\longmapsto\begin{cases}m&r\equiv0\pmod8,\\2m&r\equiv4\pmod8.\end{cases}
\end{equation}
For $r\equiv6,7\pmod8$, complexification sends every coefficient to zero,
so we use the ordinary mod-two elliptic genus in these degrees.

\paragraph*{\boldmath$r\equiv 4\pmod8$}
Here the scalar series contains a factor of $E_6$, and all coefficients of $P$ are arbitrary.
By \eqref{eq:complexificationcriterion}, the only integrality condition on the elliptic genus in this degree is that every coefficient be even.
The series to be tested after taking successive preimages is $MU/\phi^k$.
In fact, if $U/\phi^k$ is a weakly holomorphic modular form independent of the charge variable, its Fourier coefficients are even before multiplication by $M$.

To see this, consider the charge-$k$ part of $U$, namely the coefficient $[y^k]U$ of $y^k$.
In $\Phi(x)$, odd-dimensional irreducible $SU(2)$ representations are of real type and have multiplicities in $\KO^n$.
Even-dimensional irreducible representations are of quaternionic type and have multiplicities in $\KO^{n-4}$~\cite[\S4.3.2]{Tachikawa:2025awi}.
For even $k$, only odd-dimensional representations can contribute to charge $k$, and $n=r+4k\equiv4\pmod8$.
For odd $k$, only even-dimensional representations can contribute, and $n-4\equiv4\pmod8$.
In both cases complexification doubles the multiplicities, so every coefficient of $[y^k]U$ is even.
Since $U/\phi^k$ is independent of $y$, we can recover the quotient by extracting the charge-$k$ coefficients.
By \eqref{eq:jacobigenerators}, the denominator $[y^k]\phi^k$ has an inverse with integral coefficients, so
\[
 [y^k]\phi^k=1+O(q),\qquad
 \frac{U}{2\phi^k}=\frac{[y^k]U}{2\,[y^k]\phi^k}\in\Z((q)).
\]
Thus $U/(2\phi^k)$ is a weakly holomorphic modular form of weight $-r/2$ with integral coefficients.
By the table above and \eqref{eq:complexificationcriterion}, $U/\phi^k$ already lies in $\Phi_{\C}(\TMF^r)$~\cite[App.~C, Remark~C.6]{Tachikawa:2023lwf}.

Hence for $r\equiv4\pmod8$ the integrality condition at the endpoint imposes no further restriction on the order of $F(x)$.

\paragraph*{\boldmath$r\equiv 1,2,3,5\pmod8$}
Here $\KO^r=0$, so $\Phi$ vanishes on $\TMF^r$, giving $A_{-r}=\TMF^r$.
This group may still be nonzero.
If the successive preimages reach such an endpoint, \eqref{eq:steps} gives
\[
 M\Phi(x)=\Phi(\psi)^k\Phi(x_k)=0 .
\]
The multiplicity groups for the two types of representations at the starting degree $n=r+4k$ lead to two cases.
\begin{itemize}
\item $r\equiv1,5\pmod8$.
Since $n=r+4k$, the two degrees $n$ and $n-4$ at the starting point are congruent to $1$ and $5$ modulo eight, in an order that depends on $r$ and $k$.
Since $\KO^1(\mathrm{pt})=\KO^5(\mathrm{pt})=0$, the coefficients of both odd- and even-dimensional $SU(2)$ representations vanish term by term in $\Phi(x)$.
The equality above therefore gives no further constraint on $E_0$.
\item $r\equiv2,3\pmod8$.
For even $k$, the starting degree satisfies $n=r+4k\equiv r\pmod8$, so $\KO^n(\mathrm{pt})=0$ and $\KO^{n-4}(\mathrm{pt})\cong\Z/2$.
At each Ramond energy level, the flavored mod-two elliptic genus $\Phi(x)$ thus retains the multiplicity modulo two of each even-dimensional (quaternionic) irreducible $SU(2)$ representation.
For odd $k$, we have $n-4\equiv r\pmod8$, so $\KO^{n-4}(\mathrm{pt})=0$ and $\KO^n(\mathrm{pt})\cong\Z/2$.
We must therefore examine the multiplicity modulo two of each odd-dimensional (real) irreducible representation.
If any irreducible representation of the relevant type occurs with odd multiplicity at some Ramond energy level, then $\Phi(x)\ne0$.
Since $M\Phi(x)=0$, if all $e_i$ are odd, the order $E_0$ of $F(x)$ must be even, proving $F(x)\ne0$.
\end{itemize}

\paragraph*{Bound on \boldmath$\deg P$}
We return to endpoints where $\Phi(x_k)$ can be nonzero. The spectrum at the starting point gives a bound on the pole order as in Section~\ref{sec:torus}. By \eqref{eq:steps}, the two versions of the bound propagate as follows.
\[
\begin{aligned}
 U_x=O(q^{-p})&\quad\Longrightarrow\quad
 \phi^k\Phi_{\C}(x_k)=O(q^{-p}),\\
 \Phi(x)=O(q^{-p})&\quad\Longrightarrow\quad
 \Phi(\psi)^k\Phi(x_k)=O(q^{-p}).
\end{aligned}
\]
In the first line, the leading coefficient $(y+y^{-1}-2)^k$ of $\phi^k$ has nonzero product with every nonzero Laurent polynomial, so $\Phi_{\C}(x_k)$ satisfies the same bound.
When $r\equiv0,4\pmod8$, complexification is injective and the bound also holds for $\Phi(x_k)$.
In the second line, the bound passes to $\Phi(x_k)$ if its leading coefficient survives multiplication by $\Phi(\psi)^k|_{q^0}$.
For mod-two coefficients we check this explicitly in Section~\ref{sec:realKOmethod}.

The CFT spectrum determines an upper bound $p$ on the pole order, while the weight condition in the table independently determines the exponent $\delta$.
When $\delta<0$, the number $-\delta$ is the pole order of the factor $\Delta^\delta$ alone.
Since $E_4$ and $E_6$ both start with one and $j$ has a simple pole, a nonzero primary invariant at the endpoint satisfies
\[
 \operatorname{ord}_{q=0}\Phi(x_k)=\delta-\deg P .
\]
If the pole bound $p$ at the starting point also holds at the endpoint, the expansion of $\Phi(x_k)$ contains only powers of $q$ with exponent at least $-p$.
Its lowest exponent therefore satisfies $\delta-\deg P\ge -p$, or equivalently
\begin{equation}\label{eq:cut}
 \deg P\le p+\delta .
\end{equation}
If the right-hand side is negative, $\Phi(x_k)$ must vanish.
If it is positive, we can extract $P(0)$ by successively subtracting the allowed positive powers of $j$, starting with the highest.

\paragraph*{Choosing the endpoint}
To exclude all positive powers of $j$ while retaining
the constant term, we choose $\delta=-p$ in~\eqref{eq:cut}.
For the first three rows of the table, write
$r\equiv-s\pmod8$ with $s=0,1,2$, respectively.
The weight condition becomes
\[
 4u-12p=-\frac{r+s}{2},
 \qquad\text{or equivalently}\qquad
 r=24p-8u-s,
 \qquad u=0,1,2.
\]
The corresponding modular forms are
\[
 \frac{1}{\Delta^p},\qquad
 \frac{E_4}{\Delta^p},\qquad
 \frac{E_4^2}{\Delta^p}.
\]
As we have seen in~\eqref{eq:endpointall}, only the
first can be subject to an additional integrality
constraint.
We therefore set $u=0$ and obtain the three endpoints
\[
 \boxed{r=24p,\qquad r=24p-1,\qquad r=24p-2.}
\]
We will take $p=1$ in our applications, but for now we keep $p$ general.

\Needspace{9\baselineskip}
\subsubsection{Objective}\label{sec:survey}

The argument so far requires no upper bound on the central charge.
We now restrict to $0\le c_L\le24$ and examine the scope of the criteria degree by degree, using the classification described in Section~\ref{sec:ramondspectrum}.
Of the forty-nine degrees $n=2c_L$ in this range, only twelve have a nonzero kernel $A_{-n}$ of the primary invariant~\cite[App.~C, Tables 3 and 4]{Tachikawa:2023lwf}~\cite[Tables 8.1 and 8.2]{BGR}.

A single left-moving free real fermion defines a class in $\TMF^1=A_{-1}=0$.
If tensor products correspond to multiplication in ordinary TMF, any theory with an independent free fermion factor represents zero.
Thus in searching for nonzero classes we need only consider theories without free fermions.
At the twelve central charges above, the classification in Ref.~\cite[Apps.~D.3 and E.1]{Rayhaun:2023pgc} contains $130$ such candidate theories.
Each row of Table~\ref{tab:survey} gives one example of a current algebra.
For a given theory we first check whether its primary invariant vanishes.
If it does, we can use the criteria above to study the order of the class in $A_{-n}$.
We can also apply the same tests to the difference of two theories with the same primary invariant.

\begin{table}[!htbp]\centering\small\renewcommand{\arraystretch}{1.13}
\caption{Degrees with nonzero kernel $A_{-n}$ of the primary invariant for $0\le c_L\le24$, with an example of a current algebra in each degree. We have yet to determine whether the corresponding classes lie in $A_{-n}$ and whether they vanish.}
\label{tab:survey}
\begin{tabular*}{.72\linewidth}{@{\extracolsep{\fill}}cccc@{}}
\toprule
$n$ & $c_L$ & $A_{-n}\subseteq\TMF^n$ & Example of a current algebra\\
\midrule
28&14&$\Z/2$&$(E_{7,1})^2$\\
30&15&$\Z/2$&$A_{15,1}$\\
31&$31/2$&$\Z/2$&$E_{8,2}$\\
32&16&$\Z/3$&$(D_{8,1})^2$\\
35&$35/2$&$\Z/3$&$C_{10,1}$\\
36&18&$\Z/2$&$(A_{9,1})^2$\\
37&$37/2$&$\Z/2$&$E_{7,2}\oplus F_{4,1}$\\
39&$39/2$&$\Z/2$&$B_{4,1}\oplus D_{8,2}$\\
42&21&$\Z/24$&$C_{7,2}$\\
43&$43/2$&$\Z/2$&$A_{2,1}\oplus E_{6,4}$\\
44&22&$\Z/2$&$(A_{1,1})^{22}$\\
45&$45/2$&$\Z/24$&$A_{5,6}\oplus B_{2,3}$\\
\bottomrule
\end{tabular*}
\end{table}\FloatBarrier
\paragraph*{Root counts and the ordinary elliptic genus}
For lattice theories, counting roots alone can sometimes decide whether the ordinary elliptic genus $U_{\mathcal T}(\tau,0)$ vanishes.
Let $L$ be a positive definite odd unimodular lattice of rank $\ell$ with no vectors of norm one.
Let $N$ be the number of vectors of norm two, counting positive and negative roots separately.
The weight-one current algebra has dimension $\ell+N$.
Write $\mu$ for the smallest odd norm in $L$, so $\mu\ge3$.
If $\ell$ is even and $12<\ell<16+2\mu$, then
\begin{equation}\label{eq:rootfilter}
 \boxed{\quad U_{\mathcal T}(\tau,0)=0
 \quad\Longleftrightarrow\quad N=2\ell(23-\ell).\quad}
\end{equation}

By the root bound in Ref.~\cite[Thm.~1]{ElkiesLong}, $N\ge2\ell(23-\ell)$.
If the inequality is strict, there is a characteristic vector of norm less than $\ell-8$.
The norm of every characteristic vector is congruent to $\ell$ modulo eight, so the minimum characteristic norm $m$ satisfies $m\le\ell-16<2\mu$.
The corresponding Ramond momenta are half the shortest characteristic vectors.
If two such momenta $p,p'$ had opposite parities, both $p-p'$ and $p+p'$ would be lattice vectors of odd norm, since $p'$ and $-p'$ have the same parity in even rank.
This would imply
\[
 m=|p-p'|^2+|p+p'|^2\ge2\mu .
\]
Thus all states at the lowest level have the same parity and cannot cancel in the Ramond supertrace at $z=0$.

If the root count attains the lower bound, the same theorem gives a lower bound of $\ell-8$ on the norm of every characteristic vector.
By \eqref{eq:raytheta}, a characteristic vector of norm $m$ contributes to the ordinary elliptic genus starting at $q^{(m-\ell)/8}$, so $U_{\mathcal T}(\tau,0)$ has at most a simple pole.
Then $\Delta U_{\mathcal T}(\tau,0)$ is a holomorphic modular form of weight $12-\ell<0$ and must vanish.

For example, when $\ell=18$, \eqref{eq:rootfilter} gives $U_{\mathcal T}(\tau,0)=0$ if and only if $N=2\cdot18(23-18)=180$.

\subsection{The ordinary elliptic genus}\label{sec:complexmethod}

For $n\equiv0,4\pmod8$, complexification is injective on every $SU(2)$ multiplicity group. It doubles some multiplicities and leaves the others unchanged, depending on the degree and the representation type (Section~\ref{sec:realKOmethod}). Thus the flavored elliptic genus $U=U_x$ determines $\Phi(x)$. At each step we multiply $U$ by the required integer and divide by one factor $\phi=\phi_{-2,1}$ corresponding the Euler class.

\subsubsection{Divisibility criterion}

Take the endpoint $r=24p$ for a positive integer $p$, so that $n=24p+4k$ at the starting point.
Since $r\equiv0\pmod8$, complexification at the endpoint acts as the identity in the standard generators. We can therefore test whether $MU/\phi^k$ lies in $\Phi(\TMF^r)$.
For now we allow the pole order of $U$ to exceed $p$.
We assume only that $U$ vanishes to order at least $2k$ at $z=0$, including the case $U=0$.
By Eq.~\eqref{eq:intermediate}, the ordinary elliptic genus of each intermediate class $F(x_i)$ then vanishes. Since each degree $n-4i$ is a multiple of four, complexification is injective by Eq.~\eqref{eq:complexificationcriterion}, so $\Phi(F(x_i))=0$ as well.
Thus in each intermediate degree we can take the exponent of $A_{-(n-4i)}$ as the multiplier.

The elliptic transformation law ensures that all other zeros of $\phi^k$ also cancel in the quotient.
Thus $U/\phi^k$ is holomorphic in $z$, constant on each elliptic curve, and modular of weight $-12p$.
Its $q$-expansion has integral coefficients because the coefficient of $y^k$ in the leading term of $\phi^k$ is one by \eqref{eq:jacobigenerators}, so we can compare the coefficients of this charge in $U$ order by order.
Multiplying by $\Delta^p$ gives a modular function with poles allowed only at the cusp, which we can write as an integral polynomial in $j$ by successively subtracting integral multiples of the appropriate powers of $j$.
Hence
\begin{equation}\label{eq:polynomial}
 U=\frac{\phi^k}{\Delta^p}P_x(j),\qquad
 \Phi(x_k)=\frac{M}{\Delta^p}P_x(j),\qquad P_x\in\Z[j].
\end{equation}
By \eqref{eq:endpointall}, we need only test whether $24/\gcd(24,p)$ divides $MP_x(0)$.
Equivalently,
\[
 24\mid p\,e_1\cdots e_{k-1}\,E_0 P_x(0).
\]
Cancel the known factors and denote the remaining modulus by $D$.
Then $P_x(0)$ constrains the order $E_0$ of the ordinary class $F(x)$ as follows.
\begin{equation}\label{eq:terminaldivisibility}
 \boxed{D=\frac{24}{\gcd(24,p\,e_1\cdots e_{k-1})},\qquad D\mid E_0P_x(0).}
\end{equation}
Thus $E_0$ is a multiple of $D/\gcd(D,P_x(0))$ and divides the exponent of $A_{-n}$.
In particular, $P_x(0)\not\equiv0\pmod D$ implies $F(x)\ne0$.

Fix the starting pair $(n,k)$ and use the same intermediate multipliers for all lifts satisfying the vanishing condition above.
If $F(x)=F(x')$, the ordinary image of $x-x'$ vanishes.
Applying \eqref{eq:terminaldivisibility} to this difference with $E_0=1$ gives $P_x(0)\equiv P_{x'}(0)\pmod D$.
Thus the residue depends only on the ordinary class and is additive in that class.
For any reference lift $x_*$ we have
\begin{equation}\label{eq:referencecongruence}
 F(x)=mF(x_*)\quad\Longrightarrow\quad P_x(0)\equiv mP_{x_*}(0)\pmod D .
\end{equation}
If $A_{-n}$ is cyclic and the additive order of the reference residue in $\Z/D$ equals the order of the group, then $F(x_*)$ generates $A_{-n}$ and the congruence uniquely determines $m$ modulo the group order.

If the charged spectrum at the starting point already gives $U=O(q^{-p})$, then $\Delta^pU$ is a weak Jacobi form of weight $-2k$ and index $k$.
By \eqref{eq:jacobiringbackground}, the only monomial of the required weight and index is $\phi^k$, so $\Delta^pU$ is a constant multiple of $\phi^k$.
With $y=e^{2\pi iz}$ we have $\phi=T+O(q)$, where $T=y+y^{-1}-2$.
Since the coefficient of $y^k$ in $T^k$ is one, comparing the coefficients of $q^{-p}y^k$ gives
\begin{equation}\label{eq:geomcoeff}
 \boxed{\operatorname{ord}_q U\ge-p\quad\Longrightarrow\quad U=a\,\frac{\phi^k}{\Delta^p},\qquad a=P_x(0)=U|_{q^{-p}y^k}.}
\end{equation}

\subsubsection{Simplification via pole order}\label{sec:ramondmethod}\label{sec:coefficientmethod}

Take the endpoint $r=24$, so that $n=24+4k$ at the starting point.
By \eqref{eq:geomcoeff}, if the flavored elliptic genus $U$ has at most a simple pole at $q=0$, a single integer in the $q^{-1}$ term determines the entire genus.
We first explain when we can rule out the terms $q^{-2},q^{-3},\ldots$ and then read off this integer from the spectrum in subsequent sections.

\paragraph*{Excluding higher-order poles}
By Section~\ref{sec:torus}, a Ramond state of conformal weight $h$ contributes to the flavored elliptic genus starting at $q^{h-n/16}$.
Thus a state that contributes to $q^{-2}$ or a lower power must satisfy $h\le n/16-2$.
On the other hand, if we normalize the Cartan charges of the $SU(2)$ doublet to $\pm1$, a state of charge $Q$ satisfies $h\ge Q^2/(4k)$.\footnote{Among the Ramond states of charge $Q$, choose a normalized state $v$ of lowest conformal weight $h_Q$.
Let $J_m$ denote the modes of the Cartan current.
Since $L_1$ and $J_1$ preserve charge and lower the conformal weight by one, they both annihilate $v$.
The commutators $[L_1,L_{-1}]=2L_0$, $[J_1,J_{-1}]=2k$, and $[L_1,J_{-1}]=J_0$ imply that $L_{-1}v$ and $J_{-1}v$ have squared norms $2h_Q$ and $2k$, respectively, and inner product $Q$.
The Cauchy--Schwarz inequality gives $Q^2\le4kh_Q\le4kh$.}
Combining the two bounds restricts the charges that can occur in higher-order polar terms.
\begin{equation}\label{eq:chargepole}
 Q^2\le4kh\le4k\left(\frac n{16}-2\right)=k(k-2)=(k-1)^2-1.
\end{equation}
For $k=1$ the right-hand side is negative, so all higher-order polar terms vanish automatically.
Suppose henceforth that $k\ge2$.
Since $Q$ is an integer, each higher-order polar coefficient contains only powers from $y^{-(k-2)}$ to $y^{k-2}$.

Now suppose $U$ vanishes to order at least $2(k-1)$ at $z=0$.
Comparing powers of $q$ shows that each coefficient must satisfy the same vanishing condition.
Multiplying any higher-order polar coefficient by $y^{k-2}$ gives an ordinary polynomial of degree at most $2(k-2)$.
Since $y=e^{2\pi iz}$, the function $y-1$ has a simple zero at $z=0$, where the factor $y^{k-2}$ equals one.
Thus the polynomial must have a zero of multiplicity at least $2(k-1)$ at $y=1$.
Its degree is too low for this unless it vanishes identically.
This rules out $q^{-2}$ and all lower powers.

Conversely, once we verify from the spectrum that these terms cancel charge by charge, \eqref{eq:geomcoeff} gives $U=a\phi^k/\Delta$.
Since $\phi$ has a double zero at $z=0$, $U$ automatically satisfies the order-$2k$ vanishing condition required for taking successive preimages.
Thus for the unitary chiral theories considered here, we can either check directly that the higher-order polar terms vanish or first show that $U$ vanishes to order at least $2(k-1)$ at $z=0$.
For a difference of two theories with the same starting pair, we test the difference of their flavored elliptic genera.

\paragraph*{Reading the divisibility condition from the Ramond spectrum}
Once the higher-order polar terms vanish, \eqref{eq:geomcoeff} gives $U|_{q^{-1}}=aT^k$.
The coefficient of $y^k$ in $T^k$ is one. We therefore select the Cartan charge $Q_*=k$, the highest charge in $T^k$.
By \eqref{eq:chargepole}, no state of this charge can contribute at a lower power of $q$.
Solving $h-n/16=-1$ gives the weight to examine,
\begin{equation}\label{eq:minimalcoefficient}
 \boxed{h_*=\frac n{16}-1,\qquad Q_*=k,\qquad a=U|_{q^{-1}y^{Q_*}.}} 
\end{equation}
Thus $a$ is the number of even Ramond states minus the number of odd Ramond states at $(h_*,Q_*)$, including descendants of states at lower energy levels.
If $a\ne0$, then $U$ has a simple pole, whereas if $a=0$, then $U=0$.

Finally, substitute this value of $a$ into \eqref{eq:terminaldivisibility}.
Writing $E_0$ for the order of the ordinary class $F(x)$ and taking the intermediate multipliers $e_i$ to be the exponents of the corresponding groups $A_{-(n-4i)}$, we obtain
\[
 D=\frac{24}{\gcd(24,e_1\cdots e_{k-1})},\qquad D\mid E_0a.
\]
For each starting pair the following table lists the weight and charge to examine, the resulting modulus $D$, and the nonzero residues allowed by this divisibility condition~\cite{BR}~\cite[App.~C, Tables 3 and 4]{Tachikawa:2023lwf}.

\[
\begingroup\renewcommand{\arraystretch}{1.13}
\begin{array}{cccccc}\toprule
(n,k)& A_{-n}&(h_*,Q_*)&e_1\cdots e_{k-1}&D&\text{Nonzero residues }a\bmod D\\ \midrule
(28,1)&\Z/2&(3/4,1)&1&24&12\\
(32,2)&\Z/3&(1,2)&2&12&4,8\\
(36,3)&\Z/2&(5/4,3)&6&4&2\\
(40,4)&0&(3/2,4)&12&2&\varnothing\\
(44,5)&\Z/2&(7/4,5)&12&2&1\\
(48,6)&0&(2,6)&24&1&\varnothing\\ \bottomrule
\end{array}\endgroup
\]
For $n=40,48$ we have $A_{-n}=0$, so $E_0=1$.
The divisibility condition then constrains only the spectrum.
For $n=40$ it requires $a$ to be even.
For $n=48$ it holds automatically.
In every other row $A_{-n}$ has prime order, so any nonzero residue in the table identifies $F(x)$ as a generator.
Once we have such a reference class, \eqref{eq:referencecongruence} distinguishes all ordinary classes in that row.

For $n=44$ the condition $2\mid E_0a$ gives $E_0=2$ when $a$ is odd.
When $a$ is even, divisibility alone still allows $E_0=1,2$.
If a reference lift with odd $a$ satisfies the same hypotheses, \eqref{eq:referencecongruence} implies $F(x)=0$ in the even case.

\subsection{The mod-two elliptic genus}\label{sec:realKOmethod}

For $n\equiv2,3,6,7\pmod8$, every nonzero $SU(2)$ multiplicity group is $\Z/2$. Complexification sends these coefficients to zero, so the flavored elliptic genus $U_x$ vanishes identically. The flavored mod-two elliptic genus $\Phi(x)$ can still detect odd multiplicities.
To retain these multiplicities throughout the process of taking successive preimages, we must ensure that all intermediate multipliers are odd.

\begin{assumption}[Compatibility with the real structure]\label{ass:realindex}
For the lift $x$ in Conjecture~\ref{ass:equivlift}, we further require that $\Phi(x)\in\KO_{SU(2)}^n(\mathrm{pt})((q))$ agree with the equivariant $\KO$-valued elliptic genus computed from the Ramond spectrum using the real Clifford module structure of the state space.
The correspondence respects multiplication and commutes with forgetting the group action.
\end{assumption}
\paragraph*{Representation types and multiplicities}
As before, let $V_d$ denote the $d$-dimensional complex irreducible representation of $SU(2)$.
The antilinear structure commuting with the group action squares to $+1$ in odd dimension and to $-1$ in even dimension.
Accordingly, in an equivariant real Clifford module the multiplicity spaces for odd- and even-dimensional irreducible representations carry real and quaternionic structures, respectively.
Quaternionic coefficients shift the degree by four, giving~\cite{Tachikawa:2023nne}~\cite[\S4.3.2]{Tachikawa:2025awi}
\begin{equation}\label{eq:korepresentationdecomposition}
 \KO^n_{SU(2)}(\mathrm{pt})\cong
 \bigoplus_{d\ \mathrm{odd}}\KO^n(\mathrm{pt})[V_d]
 \ \oplus\!\bigoplus_{d\ \mathrm{even}}\KO^{n-4}(\mathrm{pt})[V_d]_{\mathbb H}.
\end{equation}
The table below lists the multiplicity groups for both types of representations together with the ordinary complexification map $c_n$.
For the second summand of \eqref{eq:korepresentationdecomposition} we must use $c_{n-4}$, identifying the degrees after complexification by Bott periodicity.
\begin{equation}\label{eq:kocoefficienttable}
\begin{array}{c|cccccccc}
 n\bmod8&0&1&2&3&4&5&6&7\\\hline
 \KO^n&\Z&0&0&0&\Z&0&\Z/2&\Z/2\\
 \KO^{n-4}&\Z&0&\Z/2&\Z/2&\Z&0&0&0\\
 c_n&\times1&0&0&0&\times2&0&0&0
\end{array}
\end{equation}
Thus we examine the parity of the multiplicities of real representations for $n\equiv6,7\pmod8$ and of quaternionic representations for $n\equiv2,3\pmod8$.
Taking each preimage interchanges the two types.
In particular, quaternionic multiplicities can matter at the next step even when forgetting the action sends them to the zero group.

\paragraph*{Limitations for $k=1$}
Suppose the starting degree satisfies $n\equiv6,7\pmod8$.
The flavored mod-two elliptic genus then retains only the multiplicities modulo two of odd-dimensional $SU(2)$ representations.
For $k=1$ the endpoint is $r=n-4\equiv2,3\pmod8$.
By \eqref{eq:affineintegrability}, $SU(2)_1$ has just two integrable modules, of spins $0$ and $1/2$.
Since the currents themselves have spin one under $SU(2)$, only the vacuum module contains odd-dimensional representations.
Thus $\Phi(x)$ is the affine vacuum character times a mod-two multiplicity series.
After forgetting the $SU(2)$ action, the vacuum character has leading coefficient one.
If $F(x)\in A_{-n}$, then $\Phi(F(x))=0$, so the multiplicity series and hence $\Phi(x)$ vanish.
To distinguish classes in the kernel using the mod-two elliptic genus in these degrees, we must therefore consider higher levels.

\paragraph*{Preimages for $k\ge2$}
Let $E_0$ be the order of $F(x)$.
After $k$ successive preimages, \eqref{eq:steps} gives
\[
 E_0e_1\cdots e_{k-1}\Phi(x)=\Phi(\psi)^k\Phi(x_k),\qquad r=n-4k.
\]
We want to use the pole bound on $\Phi(x)$ to constrain $\Phi(x_k)$ at the endpoint.
Since the coefficient ring of real $K$-theory has zero divisors, we must first check that the leading nonzero term of $\Phi(x_k)$ survives multiplication by $\Phi(\psi)^k$.

Suppose $r\equiv6,7\pmod8$.
If $\Phi(x_k)$ is nonzero, its leading coefficient is the generator $\epsilon_r$ of $\KO^r(\mathrm{pt})\cong\Z/2$.
The series $\Phi(\psi)$ starts at $q^0$, so only the constant term of $\Phi(\psi)^k$ contributes to the lowest power of $q$ in the product.
After complexification, the constant term of $\Phi(\psi)$ is the virtual representation $V_2-2V_1$.
In its $k$th power the representation $V_{k+1}$ of highest weight $k$ occurs exactly once.
By \eqref{eq:korepresentationdecomposition}, the multiplicity of this representation in $(\Phi(\psi)^k)|_{q^0}\epsilon_r$ lies in $\KO^{r+4k}$ for even $k$ and in $\KO^{r+4k-4}$ for odd $k$.
Bott periodicity identifies both groups with $\KO^r$ and the multiplicity with $\epsilon_r$.
Thus multiplication by $\Phi(\psi)^k$ preserves the pole order of every nonzero $\Phi(x_k)$.

This is particularly transparent for $k=2$.
Here $n=r+8$, and $V_2\otimes V_2=V_3+V_1$ gives~\cite[Eqs.~(4.18)--(4.19)]{Tachikawa:2025awi}
\begin{equation}\label{eq:su3koproduct}
\phi^2_{q^0}=V_3-4V_2+5V_1,\qquad
\bigl(\Phi(\psi)^2\bigr)|_{q^0}\epsilon_r=\epsilon_n(V_3+V_1)\ne0 .
\end{equation}
A nonzero mod-two leading coefficient at the endpoint gives an odd number of singlets and an odd number of triplets at the starting point.
The two representations count separately, so the triplets alone detect this leading term.

\paragraph*{A criterion for nonzero torsion classes}
If every nonzero $\Phi(x_k)$ has pole order exceeding the bound at the starting point, the survival of the leading term forces $\Phi(x_k)=0$.
If all intermediate multipliers are odd, they act as the identity on mod-two coefficients, so the preimage formula gives
\begin{equation}\label{eq:e8koobstruction}
E_0\Phi(x)=0,\qquad \Phi(x)\ne0\ \Longrightarrow\ 2\mid E_0 .
\end{equation}
To prove that $F(x)$ is a nonzero torsion class, it therefore suffices to find a single odd multiplicity retained by $\Phi(x)$ in the initial Ramond spectrum.

Fix the starting pair $(n,k)$ and consider lifts satisfying the criterion above with a common pole bound.
Whenever we compare two lifts $x,x'$ with $F(x)=F(x')$, we also require that their difference admit the preimages in \eqref{eq:steps} with $E_0=1$ and all intermediate multipliers odd.
Indeed, $F(x-x')=0$ in this case, so applying \eqref{eq:e8koobstruction} to the difference gives
\begin{equation}\label{eq:realindexsameclass}
F(x)=F(x')\quad\Longrightarrow\quad \Phi(x-x')=0\quad\Longrightarrow\quad \Phi(x)=\Phi(x') .
\end{equation}

Now suppose $F(x)\in A_{-n}\cong\Z/2$.
Write $\Phi(x)|_{q^{-1}V_3}\in\mathbb F_2$ for the triplet multiplicity modulo two in the $q^{-1}$ term.
If a reference lift $x_*$ with the same $(n,k)$ and pole bound satisfies $F(x_*)\in A_{-n}$ and $\Phi(x_*)|_{q^{-1}V_3}=1$, then $F(x_*)$ is a generator.
Comparing $x$ with the zero lift and with $x_*$ in turn, we obtain from \eqref{eq:realindexsameclass}
\[
\boxed{F(x)=\bigl(\Phi(x)|_{q^{-1}V_3}\bigr)\,F(x_*).}
\]

\paragraph*{Applicable degrees}
For the two mod-two endpoints $r=22,23$ in Section~\ref{sec:endpoints}, taking $k=2$ gives the two starting pairs below.
The $q^{-1}$ term of $\Phi(x)$ comes from states of weight $h_*=n/16-1$.
The table specifies the Ramond state space used to compute multiplicities at this weight~\cite{Tachikawa:2023nne}~\cite[\S4.3.2]{Tachikawa:2025awi}.
\begin{center}
\begin{tabular}{@{}cccl@{}}
\toprule
$(n,k)$ & Endpoint $r$ & $h_*$ & Ramond state space \\
\midrule
$(30,2)$ & $22$ & $7/8$   & One parity sector \\
$(31,2)$ & $23$ & $15/16$ & Complexification of a single real Ramond module \\
\bottomrule
\end{tabular}
\end{center}

We can check both rows at once.
First, unitarity gives $h-n/16>-2$, so $\Phi(x)$ has at most a simple pole.
The primary invariant $\Phi(F(x))$ satisfies the same bound and lies in $\epsilon_n E_4^2\Delta^{-2}\mathbb F_2[j]$, where every nonzero series has at least a double pole.
Thus $\Phi(F(x))=0$ and $F(x)\in A_{-n}$.
Second, the intermediate groups $\TMF^{26}$ and $\TMF^{27}$ both vanish, so we can take $e_1=1$ even for differences of lifts.
Finally, at $r=22,23$ we have $u=0$ and $\delta=-1$. Equation~\eqref{eq:endpointall} forces $P(0)=0$, so a nonzero $P$ would have degree at least one. This contradicts $\deg P\le p+\delta=1-1=0$ from \eqref{eq:cut}. Hence $\Phi(x_2)=0$ in both cases.
Both rows therefore satisfy the criterion above.
Since $A_{-30}$ and $A_{-31}$ both have order two, to identify a generator of each group in Section~\ref{sec:realexamples} we need only verify that each of the two state spaces in the table contains an odd number of triplets at the indicated weight.

\subsection{Scope}\label{sec:scope}

Once we find a reference lift that distinguishes the ordinary classes at a given starting pair, we can determine the class and its order for any theory or difference in that bidegree satisfying the same hypotheses.
With at most a simple pole, the elliptic genus criterion of Section~\ref{sec:ramondmethod} and the mod-two elliptic genus criterion for $k=2$ of Section~\ref{sec:realKOmethod} both require only the representations at weight $h_*=n/16-1$.
If $h_*$ is the ground-state weight, it suffices to decompose the ground states.
If the contributions of lower levels cancel, we must still include their descendants at $h_*$.

\begin{table}[!htbp]\centering\small
\caption{Criteria for the twelve degrees and the sections where they are applied.}\label{tab:tests}
\renewcommand{\arraystretch}{1.12}
\begin{tabular}{@{}lll@{}}
\toprule
$n=2c_L$ & Criterion & Sections \\
\midrule
$28$ & Elliptic genus & \ref{sec:e7pairing} \\
$30$ & Mod-two elliptic genus & \ref{sec:su3new}, \ref{sec:hopfreal} \\
$31$ & Mod-two elliptic genus & \ref{sec:e8pairing}, \ref{sec:hopfreal} \\
$32$ & Elliptic genus & \ref{sec:tzrevisit} \\
$36$ & Elliptic genus & \ref{sec:fresh} \\
$44$ & Elliptic genus (partial results) & \ref{sec:ramondmethod}, \ref{sec:liftcases} \\
\midrule
$35,39,43$ & Lift with $k=1$ & \ref{sec:liftcases} \\
$42$ & Lift with $k=2$ & \ref{sec:eight} \\
$37$ & Multiplication by the Hopf element & \ref{sec:eta37} \\
$45$ & Secondary invariant & \ref{sec:secondary} \\
\bottomrule
\end{tabular}
\end{table}\FloatBarrier

\section{Recovering known results}\label{sec:old}

\subsection{The ordinary elliptic genus}\label{sec:knowncases}
We first test the method on two known classes for which the final preimage lies in degree $24$.

\subsubsection{\texorpdfstring{$(D_{8,1})^2$}{(D8,1) squared}}\label{sec:tzrevisit}

\paragraph{Ramond representations}
Take the ordered difference of the two even lattice theories of central charge sixteen,
\[
X=[V_{D_{16}^{+}}]-[V_{E_8\oplus E_8}],\qquad c_L=16,
\]
following the sign convention of Ref.~\cite[Eq.~(5.7)]{Tachikawa:2024ucm}. The topological phase computed there for the nonsupersymmetric $SO(16)^2$ heterotic string shows that the pairing of this difference class with the group manifold $Sp(2)$ has order three. Both even unimodular lattices have theta series $E_4^2$. Since $32\equiv0\pmod8$, their ordinary elliptic genera give $\Phi(X)=0$, so $X\in A_{-32}\cong\Z/3$. We recover this class from the lattice states and the long exact sequence, and compare it with the $D_8^2$ spin theory for a particular choice of Ramond parity.

For the $SU(2)_2$ action specified below, let $x_0=\widehat X$ be the difference of the two equivariant classes, so $F(x_0)=X$. Only the vacuum of each theory can contribute to the $q^{-2}$ term of its flavored elliptic genus. Both vacua are neutral, so their contributions cancel even at nonzero $z$. Thus $U_{x_0}$ has at most a simple pole, and Eq.~\eqref{eq:geomcoeff} gives $U_{x_0}=a\phi_{-2,1}^2/\Delta$. It suffices to compute the signed multiplicity at $(h_*,Q_*)=(1,2)$.

To obtain the virtual representation $\mathcal B_1$ at weight one, we first group the states of the two lattice theories under their common current algebra $(D_{8,1})^2$. Write $O,V,S,C$ for the four integrable modules of a single $D_{8,1}$. Their ground states are the vacuum $\mathbf1$, the vector $\mathbf{16}$ and the two half-spin representations $\mathbf{128}_S,\mathbf{128}_C$, with lowest conformal weights $0,1/2,1,1$, respectively. Write $ab$ for the tensor product of module $a$ in the first factor with module $b$ in the second, so the conformal weights add. The two lattice theories decompose as
\[
 D_{16}^{+}:\quad OO,VV,SS,CC,\qquad
 E_8\oplus E_8:\quad OO,SO,OS,SS .
\]
In the ordered difference, the $OO$ and $SS$ branches cancel at every energy level. Write $\chi_\alpha^{(i)}$ for the affine character of module $\alpha$ in factor $i$. Let $Z_X$ be the difference of the two traces, so that $U_{x_0}=\eta^{-32}Z_X$ by the equivariant SST conjecture. The four remaining branches give
\begin{equation}\label{eq:tzcharacters}
Z_X=\chi_V^{(1)}\chi_V^{(2)}+\chi_C^{(1)}\chi_C^{(2)}
-\chi_O^{(1)}\chi_S^{(2)}-\chi_S^{(1)}\chi_O^{(2)}.
\end{equation}

This also gives the Ramond supertrace of a $D_8^2$ spin theory. Let $Q=D_8\oplus D_8$, and use $O,V,S,C$ for the root-lattice cosets in each factor. Take $\Lambda_0=Q+\langle SS\rangle$ and $L=\Lambda_0\cup(VC+\Lambda_0)$, with addition denoting translation by a coset. The coset $SS$ has even norm, $VC$ has odd norm, and they pair integrally. Since $[L:Q]=4$ and $\det Q=16$, $L$ is odd unimodular. Fusion with the odd simple current translates each coset by $VC$. Since $VV\in\Lambda_0^*\setminus L$, translating the two NS cosets by $VV$ gives the two Ramond cosets, as in Section~\ref{sec:ramondspectrum}. The four cosets of $\Lambda_0$ in $\Lambda_0^*$ give the NS sectors $OO\oplus SS$ and $VC\oplus CV$, and the Ramond sectors $VV\oplus CC$ and $OS\oplus SO$. Translation by $VC$ exchanges the last two sectors. Taking $VV\oplus CC$ to be Ramond-even and $OS\oplus SO$ to be Ramond-odd gives precisely the supertrace in Eq.~\eqref{eq:tzcharacters}.\footnote{The Ramond supertrace in Ref.~\cite[Eqs.~(5.9)--(5.10) and the discussion that follows]{BoyleSmith:2023xkd} has the opposite overall sign. We tensor the spin theory of that reference with the Arf theory, which exchanges the two Ramond parities.}

\paragraph{Current algebra embedding}
In each $D_8$ factor choose the $SU(2)_1$ associated with the root $r=e_1-e_2$, and take the diagonal $SU(2)$. The root subgroups preserve the individual lattice modules, so this action extends to both full lattice theories and to the spin theory above. The levels add to $k=2$, and the Cartan charge in each factor is $(p,r)=p_1-p_2$.

\paragraph{The coefficient \texorpdfstring{$a$}{a}}
The $CC$ branch in Eq.~\eqref{eq:tzcharacters} starts at weight two, so the other three branches give the virtual representation at $h=1=h_*$,
\[
\mathcal B_1=(\mathbf{16},\mathbf{16})-(\mathbf1,\mathbf{128}_S)-(\mathbf{128}_S,\mathbf1).
\]
A vector weight $p=\pm e_i$ has charge $p_1-p_2$, while a half-spin weight has charge $(\epsilon_1-\epsilon_2)/2$, with the chirality of the eight signs fixed. The multiplicities at charges $(-1,0,1)$ are $(2,12,2)$ and $(32,64,32)$, respectively. Writing $V_d$ for the $d$-dimensional irreducible representation of $SU(2)$, we obtain
\[
\mathbf{16}\big|_{SU(2)}=2V_2+12V_1,\qquad
\mathbf{128}_{S,C}\big|_{SU(2)}=32V_2+64V_1 .
\]
On the diagonal subgroup this gives
\begin{equation}\label{eq:d8groundrestriction}
\begin{aligned}
\mathcal B_1\big|_{SU(2)}
&=(2V_2+12V_1)^{\otimes2}-2(32V_2+64V_1)\\
&=4V_2^{\otimes2}-16V_2+16V_1
=4(V_2-2V_1)^{\otimes2}.
\end{aligned}
\end{equation}
The square denotes a tensor square, so the Cartan character is $4(y+y^{-1}-2)^2$. The virtual dimension vanishes, but the signed multiplicity at $Q_*=2$ is four. Equations~\eqref{eq:minimalcoefficient} and~\eqref{eq:geomcoeff} with $p=1$ give
\begin{equation}\label{eq:tzflavoured}
 U_{x_0}=\frac{4\phi_{-2,1}^2}{\Delta},\qquad a=4.
\end{equation}
\paragraph{Order of the class}
Set $E_0=\operatorname{ord}(X)$. Since $E_0F(x_0)=0$, exactness gives a first preimage satisfying
\[
 E_0x_0=\psi x_1,\qquad x_1\in\TMF_{SU(2)}^{28,1},\qquad
 U_{x_1}=E_0a\,\phi_{-2,1}/\Delta .
\]
The remaining factor $\phi_{-2,1}$ vanishes at $z=0$, and complexification is injective in degree $28$. Thus the ordinary image $F(x_1)$ lies in $A_{-28}\cong\Z/2$~\cite[App.~C]{Tachikawa:2023lwf}. The equivariant class $x_1$ itself has infinite order because $U_{x_1}\ne0$. For any choice of $x_1$ we can take $e_1=2$ and obtain a second preimage satisfying
\[
 2x_1=\psi x_2,\qquad x_2\in\TMF^{24},\qquad
 \Phi(x_2)=2E_0a/\Delta .
\]
Equation~\eqref{eq:terminaldivisibility} requires $24\mid 2E_0a=8E_0$, or equivalently $3\mid E_0$. On the other hand, $A_{-32}\cong\Z/3$ gives $E_0\mid 3$, so $E_0=3$. The coefficient homomorphism in Eq.~\eqref{eq:referencecongruence} embeds this group in $\Z/12$ with image generated by $4\bmod12$. With the Ramond parity chosen above, the spin theory also has coefficient four, so it represents precisely $X$.

\subsubsection{\texorpdfstring{$(E_{7,1})^2$}{(E7,1) squared}}\label{sec:e7pairing}

\paragraph{Ramond representations}
In this subsection, let $Y=((E_7\times E_7)/\Z_2)_1$, a spin theory with $c_L=14$ and $n=28$. The two $(E_7)_1$ modules $O,P$ satisfy $P\boxtimes P=O$, with lowest weights and ground-state representations $(0,\mathbf1)$ and $(3/4,\mathbf{56})$, respectively~\cite[Chap.~12]{Kac:1990gs}~\cite[Table~1]{BoyleSmith:2023xkd}. Use $AB$ for the tensor product of modules in the two factors. The odd simple current $J=PP$ interchanges $OO$ with $PP$ and $PO$ with $OP$. The corresponding monodromy charges are
\[
 Q_J(OO)=Q_J(PP)\equiv0\pmod1,\qquad
 Q_J(PO)=Q_J(OP)\equiv\tfrac32+\tfrac34-\tfrac34\equiv\tfrac12\pmod1 .
\]
We take $(\mathrm{NS}^+,\mathrm{NS}^-,\mathrm R^+,\mathrm R^-)=(OO,PP,PO,OP)$.

Let $\chi_A^{(i)}$ be the full character of module $A$ in the $i$th $E_{7,1}$ factor, including $q^{L_0-7/24}$. The parity decomposition gives
\begin{equation}\label{eq:e7rrcharacter}
Z_{RR}=\chi_P^{(1)}\chi_O^{(2)}-\chi_O^{(1)}\chi_P^{(2)}.
\end{equation}
At the identity, the characters of the two factors agree, so the difference vanishes at every energy level. By Eq.~\eqref{eq:complexificationcriterion}, $[Y]\in A_{-28}$.

\paragraph{Current algebra embedding}
Take a long-root $SU(2)$ subgroup of the first $E_7$, acting trivially on the second factor, so $k=1$. Both Ramond branches have lowest weight $3/4=h_*$.

\paragraph{The coefficient \texorpdfstring{$a$}{a}}
The virtual ground-state representation is $(\mathbf{56},\mathbf1)-(\mathbf1,\mathbf{56})$. The centralizer of the long-root subgroup has Lie algebra $\mathfrak{so}(12)$, and the standard branching rule is $\mathbf{56}=(\mathbf2,\mathbf{12})\oplus(\mathbf1,\mathbf{32})$~\cite[Table~52]{Slansky:1981yr}. Thus
\begin{equation}\label{eq:e7groundrestriction}
 (12V_2+32V_1)-56V_1=12(V_2-2V_1).
\end{equation}
The signed multiplicity at $(h_*,Q_*)=(3/4,1)$ is therefore twelve. Equations~\eqref{eq:minimalcoefficient} and~\eqref{eq:geomcoeff} give
\begin{equation}\label{eq:e7fullcharacter}
 U_Y=12\frac{\phi_{-2,1}}{\Delta},\qquad a=12.
\end{equation}

\paragraph{TMF class}
By the $(28,1)$ row in Section~\ref{sec:ramondmethod}, the coefficient $a=12$ requires $2\mid E_0$. Since $A_{-28}\cong\Z/2$, we have $E_0=2$, and $[Y]$ generates this group.

The product of two copies of $S^3$ carrying $N_1$ and $N_2$ units of flux, respectively, represents $N_1N_2\nu^2$, where $\nu$ is the class of $S^3$ with unit flux. The classes $\nu^2$ and $[Y]$ generate the groups $A_6$ and $A_{-28}$ of order two on opposite sides of a perfect pairing, so they pair to $1/2$. Bilinearity then gives $N_1N_2/2\bmod\Z$, in agreement with the known phase $(-1)^{N_1N_2}$~\cite{Gaiotto:2018ypj,Tachikawa:2023lwf}~\cite[Eq.~(7.43)]{Kaidi:2024cbx}.

\subsection{The mod-two elliptic genus}\label{sec:realexamples}

By the pole bound in Section~\ref{sec:realKOmethod}, the primary invariant vanishes for $n=30,31$. The ordinary classes of the next two theories therefore lie in the groups $A_{-30}$ and $A_{-31}$, respectively, both of order two. To determine whether they generate their respective groups, we choose an $SU(2)_2$ action in each theory. An odd number of triplets among the Ramond ground states suffices to show that the corresponding ordinary class is nonzero.

\subsubsection{\texorpdfstring{$(SU(16)/\Z_4)_1$}{(SU(16)/Z4)1}}\label{sec:su3new}
Throughout Section~\ref{sec:realexamples}, $Y$ denotes the spin theory $(SU(16)/\Z_4)_1$ with $c_L=15$ and $n=30$. We let $SU(2)$ act in the same way on a pair of two-dimensional blocks of the fundamental representation and trivially on the remaining twelve dimensions,
\[
 \iota(g)=\operatorname{diag}(g,g,I_{12})\in SU(16),\qquad
 \mathbf{16}|_{SU(2)}=2V_2+12V_1.
\]
The two root subgroups commute, and adding their $SU(2)_1$ currents gives $SU(2)_2$. Denote the resulting equivariant lift by $x_Y$. Equivalently, $\operatorname{tr}_{\mathbf{16}}(\iota_*t^a\,\iota_*t^b)=2\operatorname{tr}_{V_2}(t^at^b)$. The kernel of the action of the center of $SU(16)$ on local NS operators is $\Z_4$, and the common central kernel of both sectors is $\Z_2$ once we include the Ramond states. The last twelve diagonal entries of $\iota(g)$ are always one, so the chosen subgroup intersects the center trivially and its action is well defined in both sectors.

\paragraph{Ramond parity}
Write $\Lambda_b=A_{15}+\omega_b$ for the root-lattice cosets, with $b\in\Z/16$. Since $\det A_{15}=16$ and $\omega_4$ has squared length three and order four modulo the root lattice, the NS lattice $A_{15}+\Z\omega_4$ is odd unimodular. Its even sublattice is $\Lambda_0\cup\Lambda_8$, whose dual consists of the cosets with even labels. Removing the four NS labels leaves $2,6,10,14$. More explicitly, let $M_b=V_{\Lambda_b}\oplus V_{\Lambda_{b+8}}$. Fusion with the odd simple current $J=M_4$ takes $b$ to $b+4\bmod8$, so~\cite[App.~E.1]{Rayhaun:2023pgc}~\cite[Eq.~(5.36)]{BoyleSmith:2023xkd}
\[
 Q_J(M_b)\equiv-(\omega_4,\omega_b)\equiv b/4\pmod1,\qquad
 (\mathrm{NS}^+,\mathrm{NS}^-,\mathrm R^+,\mathrm R^-)=(M_0,M_4,M_2,M_6).
\]
The two Ramond parity sectors are conjugate to each other. On restriction to $SU(2)$, the Ramond supertrace vanishes at each energy level because $g$ and $g^{-1}$ are conjugate in $SU(2)$ and the coset characters satisfy
\[
 Z_{RR}(\tau,g)=\chi_2+\chi_{10}-\chi_6-\chi_{14},\qquad
 \chi_{16-b}(\tau,g)=\chi_b(\tau,g^{-1}).
\]
At $n=30$ the antilinear structure exchanges the two Ramond parities. To compute the flavored mod-two elliptic genus, we therefore count states of one parity before taking the quotient below. We use the even states $R_{+,h}$ at each weight and apply the projection~\cite{Tachikawa:2023nne}~\cite[\S4.3.2]{Tachikawa:2025awi}
\[
 \kappa_{30}:R_{\C}(SU(2))\longrightarrow
 \KO_{SU(2)}^{30}\cong R_{\C}(SU(2))/\operatorname{im} R_{\mathbb H}(SU(2)).
\]
In this quotient we set to zero the classes of complex representations that admit a quaternionic structure. An irreducible representation of real type must occur in pairs to admit a quaternionic structure, so only its multiplicity modulo two matters.

\paragraph{Triplet multiplicity}
The lowest weight of $\Lambda_b$ is $h_b=b(16-b)/32$, with representation $\Lambda^b\mathbf{16}$. At $h=30/16-1=7/8$, the even and odd states come from $b=2,14$, respectively. Taking the exterior square corresponding to $b=2$ gives
\[
 \begin{aligned}
 \Lambda^2(V_2\oplus V_2)&=V_1\oplus(V_3\oplus V_1)\oplus V_1,\\
 R_{+,7/8}|_{SU(2)}&=\Lambda^2(2V_2+12V_1)\\
 &= (V_3+3V_1)+24V_2+66V_1=V_3+24V_2+69V_1 .
 \end{aligned}
\]
The dimensions add up to $120=\binom{16}{2}$. The cross term between the two doublets gives exactly one triplet. The singlet also has odd multiplicity, and the doublet $V_2$ itself admits a quaternionic structure and vanishes in the quotient. Since $7/8-15/24-30/24=-1$, the flavored mod-two elliptic genus begins with
\begin{equation}\label{eq:su3koinput}
 \Phi(x_Y)=\eta^{-30}\sum_h q^{h-15/24}\kappa_{30}(R_{+,h}|_{SU(2)})
 =q^{-1}\epsilon_{30}(V_3+V_1)+O(1).
\end{equation}
The mod-two multiplicities of the singlet and the triplet are both one, so $\Phi(x_Y)\ne0$. Equation~\eqref{eq:e8koobstruction} gives
\begin{equation}\label{eq:su3pairresult}
 E_0=2,\qquad [Y]\text{ generates }A_{-30}\cong\Z/2.
\end{equation}
This agrees with the known identification of the class and with the independent calculation of the pairing $1/2\bmod\Z$ on $SU(3)$ with unit flux~\cite[Eq.~(7.63) and App.~D]{Kaidi:2024cbx}~\cite[Eq.~(8.15)]{Wada:2026dge}. In the latter calculation the same two doublets both couple to the complex two-plane $\mathcal S_x=x^{\perp_{\C}}$ at $x\in S^5\subset\C^3$. The exterior square of $2\mathcal S\oplus\underline{\C}^{12}$ is $\operatorname{Sym}^2\mathcal S\oplus24\mathcal S\oplus\underline{\C}^{69}$, where the first summand corresponds precisely to the triplet.

\subsubsection{The spin extension of \texorpdfstring{$(E_8)_2$}{(E8)2}}\label{sec:e8pairing}
Write $E$ for this spin theory, with $c_L=31/2$ and $n=31$. Labeling the three integrable $E_{8,2}$ modules by their ground-state representations, we have the lowest weights
\[
 (h_{\mathbf1},h_{\mathbf{3875}},h_{\mathbf{248}})=(0,3/2,15/16).
\]
The odd simple current $J=M_{\mathbf{3875}}$ of order two gives the spin extension $E=M_{\mathbf1}\oplus J$. Fusion with $J$ fixes $M_{\mathbf{248}}$, so $Q_J(M_{\mathbf{248}})\equiv h_J\equiv1/2\pmod1$. This identifies the Ramond module, whose ground states form the adjoint representation at precisely $31/16-1=15/16$~\cite[Eqs.~(5.21)--(5.23)]{BoyleSmith:2023xkd}.

Since the anomaly degree is odd, the parity-graded induced module contains two copies of the fixed module with opposite parities. Their contributions to the Ramond supertrace cancel. Periodic spatial boundary conditions select the Ramond sector, while antiperiodic temporal boundary conditions give the trace without $(-1)^F$. The resulting torus partition function is $\sqrt2\,\chi_{\mathbf{248}}$, where $\sqrt2$ is the normalization for this spin structure. For the mod-two elliptic genus we count a single real Ramond module, whose complexification has character~\cite[App.~E.3.10]{Rayhaun:2023pgc}~\cite[App.~D.1]{Kaidi:2024cbx}
\[
 \chi_{\mathbf{248}}(\tau)=q^{7/24}(248+34504q+O(q^2)).
\]

Choose a long-root $SU(2)$ subgroup of $E_8$. Its embedding index is one, so $E_{8,2}$ induces the $SU(2)_2$ current algebra on this subgroup. Write $x_E$ for the resulting equivariant lift. The Ramond ground-state representation $\mathbf{248}$ restricts to this $SU(2)$ as~\cite[Table~53]{Slansky:1981yr}
\[
\left.\mathbf{248}\right|_{SU(2)}=V_3\oplus 56V_2\oplus 133V_1 .
\]

\paragraph{Reduction of real multiplicities}
The adjoint representation is real, and $56V_2$ is the complexification of $28$ copies of the underlying real four-dimensional representation $V_{2,\R}$. Let $R_h$ be the real Ramond state space of conformal weight $h$. At the lowest weight, with $V_1$ and $V_3$ now denoting their real forms, we find
\[
 R_{15/16}|_{SU(2)}=V_3\oplus133V_1\oplus28V_{2,\R}.
\]
In this degree we take the quotient of the real representation group by the image of realification~\cite{Tachikawa:2023nne},
\[
 \kappa_{31}:R_{\R}(SU(2))\longrightarrow
 \KO_{SU(2)}^{31}\cong R_{\R}(SU(2))/\operatorname{Re} R_{\C}(SU(2)).
\]
Passing to the underlying real representation doubles the singlet and the triplet and takes the doublet to $V_{2,\R}$. Thus the odd multiplicities of the singlet and the triplet survive in the quotient. Using $15/16-31/48-31/24=-1$, we obtain
\begin{equation}\label{eq:e8koinput}
 \Phi(x_E)=\eta^{-31}\sum_h q^{h-31/48}\kappa_{31}(R_h|_{SU(2)})
 =q^{-1}\epsilon_{31}(V_3+V_1)+O(1).
\end{equation}
Here $r=23$. Equation~\eqref{eq:e8koobstruction} gives
\begin{equation}\label{eq:e8balancedpair}
 E_0=2,\qquad [E]\text{ generates }A_{-31}\cong\Z/2.
\end{equation}
The pairing of this theory with $\nu^3$ is also known to be $1/2\bmod\Z$, where $\nu^3$ is represented by the product of three copies of $S^3$, each carrying one unit of flux~\cite[Eq.~(7.62)]{Kaidi:2024cbx}.

\subsubsection{Ramond multiplicities in the two theories}\label{sec:hopfreal}

We retain the $SU(2)_2$ actions on $E$ and $Y$ chosen above. In each theory the Ramond ground states contain exactly one triplet. We use this fact to compare the representation multiplicities at higher energy levels.

The degrees of the two lifts differ by one. To put them in the same degree, take the Hopf element $\eta_{\rm top}\in\pi_1\TMF$ represented by the nonbounding spin circle and give it the trivial $SU(2)$ action. Multiplication by $\eta_{\rm top}$ takes $x_E$ from $(31,2)$ to $(30,2)$, the starting point of $x_Y$. Write $e=\Phi(\eta_{\rm top})$. Since both the forgetful map and the $\KO$-valued elliptic genus respect multiplication,
\[
F(\eta_{\rm top}x_E)=\eta_{\rm top}[E],\qquad
\Phi(\eta_{\rm top}x_E)=e\,\Phi(x_E).
\]
Here $e$ generates $\KO^{-1}(\mathrm{pt})$ and $e^2$ generates $\KO^{-2}(\mathrm{pt})$. By Bott periodicity, $e\,\epsilon_{31}=\epsilon_{30}$, so multiplication by $e$ preserves the mod-two multiplicity of each odd-dimensional representation. Applying this to Eq.~\eqref{eq:e8koinput} and comparing with Eq.~\eqref{eq:su3koinput}, we find
\[
\Phi(\eta_{\rm top}x_E)|_{q^{-1}}=\Phi(x_Y)|_{q^{-1}}
=\epsilon_{30}(V_3+V_1).
\]
The ordinary images of both lifts lie in $A_{-30}\cong\Z/2$. Since the triplet has odd multiplicity in both cases, the criterion of Section~\ref{sec:realKOmethod} shows that both images generate this group. Thus
\begin{equation}\label{eq:hopfordinary}
\eta_{\rm top}[E]=[Y]\ne0 .
\end{equation}
Multiplication by $\eta_{\rm top}$ therefore gives an isomorphism $A_{-31}\simeq A_{-30}$. Reference~\cite[Eq.~(7.44) and Sec.~7.6.1]{Kaidi:2024cbx} derived the same relation between the ordinary classes from T-duality.

Now take the difference of the two lifts. By Eq.~\eqref{eq:hopfordinary}, $F(\eta_{\rm top}x_E-x_Y)=0$. Both flavored mod-two elliptic genera have at most a simple pole, so their difference satisfies the same bound. We can therefore apply Eq.~\eqref{eq:e8koobstruction} to the difference class with $E_0=1$, obtaining $\Phi(\eta_{\rm top}x_E-x_Y)=0$. The two genera thus agree coefficient by coefficient,
\begin{equation}\label{eq:hopfindices}
\boxed{e\,\Phi(x_E)=\Phi(x_Y).}
\end{equation}

To express this identity in terms of Ramond multiplicities, we must account for the different powers of $\eta$. Fix an odd integer $d\ge1$. Write $m^E_{d,j}$ for the multiplicity of $V_d$ at weight $15/16+j$ in the complexification of a single real Ramond module of $E$, and $m^Y_{d,j}$ for its multiplicity at weight $7/8+j$ in the even Ramond sector of $Y$, with $j=0$ denoting the ground states. Set $P(q)=\prod_{\ell\ge1}(1-q^\ell)$, so that $\eta=q^{1/24}P(q)$. For each theory, multiplying the vacuum factor $q^{-c_L/24}$ by $\eta^{-n}$ shifts the exponent of a state of weight $h$ from $h-c_L/24$ to $h-n/16$. In both theories the ground states therefore contribute at $q^{-1}$. After removing this common power and the coefficient generator $\epsilon_{30}$, the $V_d$ terms in Eq.~\eqref{eq:hopfindices} give
\[
 P(q)^{-31}\sum_{j\ge0}m^E_{d,j}q^j
 \equiv P(q)^{-30}\sum_{j\ge0}m^Y_{d,j}q^j\pmod2 .
\]
Multiplication by $P(q)^{31}$ leaves one factor of $P(q)$ on the right, so
\begin{equation}\label{eq:excitedparity}
\boxed{\sum_{j\ge0}m^E_{d,j}q^j
\equiv P(q)\sum_{j\ge0}m^Y_{d,j}q^j\pmod2.}
\end{equation}

For example, $P(q)=1-q+O(q^2)$, so the coefficient of $q$ gives
\[
m^E_{d,1}-m^Y_{d,1}\equiv m^Y_{d,0}\pmod2.
\]
The ground states of $Y$ contain $69$ singlets and one triplet, with no other odd-dimensional representations. Thus Eq.~\eqref{eq:excitedparity} predicts opposite parities for the singlet and triplet multiplicities in the two theories at the first excited level.

We can check this prediction directly. For $E$, removing the null representation $\mathbf{27000}$ from the first affine descendants $\mathbf{248}\otimes\mathbf{248}$ leaves $\Lambda^2\mathbf{248}\oplus\mathbf{1}\oplus\mathbf{3875}$, which we restrict to the long-root $SU(2)$~\cite[Table~53]{Slansky:1981yr}. For $Y$, we count the $15$ oscillator excitations of each ground state in $\Lambda_2$, the next momentum shell in $\Lambda_2$, and the lowest shell in $\Lambda_{10}$. The resulting multiplicities give
\[
\begin{aligned}
 m^E_{1,1}-m^Y_{1,1}&=11915-5894=6021\equiv 69=m^Y_{1,0}\pmod 2,\\
 m^E_{3,1}-m^Y_{3,1}&=1807-910=897\equiv1=m^Y_{3,0}\pmod 2.
\end{aligned}
\]
Neither theory contains any higher odd-dimensional representation at this level.

\section{New examples at \texorpdfstring{$n=36$}{n = 36}}\label{sec:fresh}

We use the flavored elliptic genus to distinguish lattice theories with the same ordinary elliptic genus.

At $n=36$, a nontrivial charged multiplet can contribute to the $q^{-2}$ term. For the lattice theories below, the root system alone tells us whether such a multiplet occurs, so we can choose which theories to subtract and which $SU(2)_3$ subgroup to use before decomposing the Ramond representations.

\subsection{Root counts and candidate selection}\label{sec:c18candidates}

The classification in Ref.~\cite[Table~8]{Hohn:2023auw} gives $15$ self-dual chiral fermionic theories at $c_L=18$, four of which have no free fermion fields of weight $1/2$. All four are constructed from odd unimodular lattices~\cite[Apps.~E.1 and E.4.2]{Rayhaun:2023pgc}.

In rank eighteen, every characteristic vector satisfies $\kappa^2\equiv 2\pmod8$ and hence $\kappa^2\ge2$. Let $N$ be the number of roots and $C_2$ the number of characteristic vectors of norm two. Setting $\ell=18$ in the counting formula of Ref.~\cite[Eq.~(10) in the proof of Theorem~1]{ElkiesLong} gives
\[
 C_2=2^{18-24}\bigl[N-2\cdot18(23-18)\bigr]=\frac{N-180}{64}.
\]
These vectors correspond to the Ramond states of weight $1/4$ and determine the coefficient of $q^{-2}$ in $U(\tau,0)$. By the argument in Section~\ref{sec:survey}, these states, when present, all have the same parity, which we take to be even. Thus $\Delta^2 U(\tau,0)$ is a holomorphic modular form of weight six with constant term $C_2$. Since $E_6$ spans the space of such forms, we obtain
\[
 U(\tau,0)=\frac{C_2 E_6}{\Delta^2},\qquad
 Z_{RR}(\tau,0)=\eta^{36}U(\tau,0)=\frac{C_2 E_6}{\eta^{12}} .
\]

The factor $\eta^{36}$ converts the ordinary elliptic genus back to the Ramond supertrace. A separate factor of two comes from complexification. Since $36\equiv4\pmod8$, we have $U(\tau,0)=2\Phi([\mathcal T])(\tau)$ in the standard generators.

The first two theories in Table~\ref{tab:ray18} have $N=180$ and no states of weight $1/4$. The last two both have $N=308$, so $C_2=2$ and their ordinary elliptic genera agree. The two characteristic vectors of norm two form a pair of roots $\pm\kappa$. For any root $\alpha$, the inner product $(\kappa,\alpha)$ is even, so all roots other than $\pm\kappa$ are orthogonal to $\kappa$. The pair $\pm\kappa$ forms an isolated $A_1$ factor, and the states of momenta $\pm\kappa/2$ form its defining doublet.

\begin{table}[htbp]
\centering\small
\caption{The four $c_L=18$ theories without free fermions. The last column gives the Ramond supertrace at $z=0$. For each Ramond parity, $(h_\pm,d_\pm)$ gives the lowest weight and its multiplicity. The weight-$1/4$ doublet, when present, is even.}\label{tab:ray18}
\begin{tabular}{@{}cccccc@{}}
\toprule
Root system & $N$ & $\dim\mathfrak g$ & $(h_+,d_+)$ & $(h_-,d_-)$ & $Z_{RR}(\tau,0)$\\
\midrule
 $D_6^3$ & $180$ & $198$ & $(5/4,1152)$ & $(5/4,1152)$ & $0$\\
 $A_9^2$ & $180$ & $198$ & $(5/4,1152)$ & $(5/4,1152)$ & $0$\\
 $D_{10}E_7 A_1$ & $308$ & $326$ & $(1/4,2)$ & $(5/4,1632)$ & $2E_6/\eta^{12}$\\
 $A_{17}A_1$ & $308$ & $326$ & $(1/4,2)$ & $(5/4,1632)$ & $2E_6/\eta^{12}$\\
\bottomrule
\end{tabular}
\end{table}

Write $V_D=V_{D_6^3}$ and $V_A=V_{A_9^2}$ for the first two theories, and abbreviate their flavored elliptic genera as $U_D$ and $U_A$. At $z=0$ both vanish, as does the difference of the ordinary elliptic genera of the last two theories\footnote{We thank Brandon Rayhaun for explaining the details in his work \cite{Rayhaun:2023pgc}}. By Eq.~\eqref{eq:complexificationcriterion}, complexification is injective at $n=36$, so all three classes lie in $A_{-36}$. Neither $U_D$ nor $U_A$ has a double pole. For the last two theories we choose $SU(2)_3$ to act trivially on the isolated $A_1$ factor on each side, so the two doublets cancel charge by charge in the difference. In all three cases, Eq.~\eqref{eq:geomcoeff} thus lets us distinguish the two elements of $A_{-36}$ using the states at $(h_*,Q_*)=(5/4,3)$.

\subsection{\texorpdfstring{$A_9^2$}{A9 squared}}\label{sec:modelA}\label{sec:twoCandidates}\label{sec:proof}

\paragraph{Ramond representations}
Take the root lattice $Q=A_9\oplus A_9$. Label the weight cosets in each factor by $a\in\Z/10$, represented by the fundamental weights $\omega_a$, with $\omega_0=0$. The target odd unimodular lattice is $L=Q+\langle(1,7)\rangle$, where the pair denotes the coset of $(\omega_1,\omega_7)$. We may reverse the signs of all coordinates in the second factor. The generator has squared norm $3$, its coset has order ten, and $\det Q=100$. The extension is therefore integral and unimodular. We can take the even sublattice and odd coset to be
\begin{equation}\label{eq:Agluegenerators}
 \Lambda_{\rm ev}=Q+\Z(\omega_2,\omega_4),\qquad
 L=\Lambda_{\rm ev}\sqcup(j+\Lambda_{\rm ev}),\quad
 j=(\omega_5,\omega_5).
\end{equation}
Here $j$ represents the odd coset obtained by taking five times $(1,7)$. Let $p_s=(\omega_5,0)$ and $p_c=(0,\omega_5)$. Both pair integrally with $\Lambda_{\rm ev}$, and $(j,p_s)=(j,p_c)=5/2$. Moreover, $p_c\equiv p_s+j\pmod{\Lambda_{\rm ev}}$. Since $\det\Lambda_{\rm ev}=4$, these two cosets exhaust the Ramond sector. Take $M_s=V_{p_s+\Lambda_{\rm ev}}$ to be Ramond-even and $M_c=V_{p_c+\Lambda_{\rm ev}}$ to be Ramond-odd. The odd simple current $J_A=V_{j+\Lambda_{\rm ev}}$ exchanges them, with $Q_{J_A}(M_s)=Q_{J_A}(M_c)=1/2$. The full lists of root-lattice cosets in the two Ramond branches are therefore
\begin{equation}\label{eq:Aramondcosets}
 s:\ (5+2t,4t),\qquad c:\ (2t,5+4t),\qquad t=0,\ldots,4 .
\end{equation}
For each coordinate we take the smallest nonnegative representative modulo $10$. Here $t$ runs over the five root-lattice cosets of the even sublattice. The lowest conformal weight in each root-lattice coset is
\[
 h(b_1,b_2)=\frac{b_1(10-b_1)+b_2(10-b_2)}{20}.
\]
Both rows have minimum weight $5/4$, attained at $t=0,2,3$ and at $t=0,1,4$, respectively~\cite[Apps.~E.1 and E.4.2]{Rayhaun:2023pgc}.

Write $\chi_b^{(i)}$ for the flavored character of the module labeled by $b$ in the $i$th $A_{9,1}$ factor. The full Ramond supertrace is
\begin{equation}\label{eq:Afull}
Z_{RR}=\sum_{t=0}^4
\left(\chi_{5+2t}^{(1)}\chi_{4t}^{(2)}
-\chi_{2t}^{(1)}\chi_{5+4t}^{(2)}\right).
\end{equation}
Let $F_1,F_2$ be the ten-dimensional defining representations of the two $SU(10)$ factors. The ground states in the two sums give
\begin{align}
R_s&=\Lambda^5F_1+F_1^*\otimes\Lambda^8F_2+F_1\otimes\Lambda^2F_2,\\
R_c&=\Lambda^5F_2+\Lambda^2F_1\otimes F_2^*+\Lambda^8F_1\otimes F_2.
\end{align}
There are $1152$ ground states of each parity.

\paragraph{Current algebra embedding}
In the first $SU(10)$, take the diagonal subgroup of the three $SU(2)$ subgroups associated with the mutually orthogonal roots $e_1-e_2,e_3-e_4,e_5-e_6$, and let it act trivially on the second factor. To reach the endpoint $r=24$ after taking preimages three times, we use the embedding
\[
\iota(g)=\bigl(\operatorname{diag}(g,g,g,1,1,1,1),\mathbf1_{10}\bigr),\qquad k=1+1+1=3.
\]
The root currents act on all lattice modules, and their zero modes integrate to the indicated group action.

\paragraph{The coefficient \texorpdfstring{$a$}{a}}
Under this embedding, $F_1|_{SU(2)}=3V_2+4V_1$ and $F_2|_{SU(2)}=10V_1$. Both Ramond branches start at $h_*=5/4$. The maximum charge in $R_c$ is two, and the two summands of $R_s$ other than $\Lambda^5 F_1$ have maximum charge one. The charge $Q_*=3$ thus comes only from $\Lambda^5 F_1$. We take all three charge-one directions and choose two of the four neutral directions. Equations~\eqref{eq:minimalcoefficient} and \eqref{eq:geomcoeff} give
\begin{equation}\label{eq:UA}
 a=\binom42=6,\qquad U_A=6\phi_{-2,1}^{\,3}/\Delta.
\end{equation}

\paragraph{TMF class}
Using the $(36,3)$ row in Section~\ref{sec:ramondmethod}, we obtain $4\mid E_0a$ from Eq.~\eqref{eq:terminaldivisibility}. For $V_A$, the value $a=6$ forces $2\mid E_0$. Since $A_{-36}\cong\Z/2$, we have $E_0=2$. Write $x_{-36}=[V_A]$ for the generator. By Eq.~\eqref{eq:referencecongruence}, the coefficient homomorphism modulo four sends this generator to $6\equiv2\pmod4$, so its image consists of $0$ and $2$. Thus every integral lift $x$ in bidegree $(36,3)$ with $U_x$ of the form in Eq.~\eqref{eq:geomcoeff} has even coefficient $a$, and
\begin{equation}\label{eq:c18classfromcoefficient}
 F(x)=\left(\frac a2\bmod2\right)x_{-36}.
\end{equation}

\subsection{\texorpdfstring{$D_6^3$}{D6 cubed}}\label{sec:modelD}

\paragraph{Ramond representations}
Take the root lattice $Q=D_6^3$. In each $D_6$ factor label the four weight cosets $O,V,S,C$, with representatives $0,e_1,\frac12\sum_{i=1}^{6}e_i,\frac12\sum_{i=1}^{6}e_i-e_1$, so that $S+C=V$. Adjoining the cosets $SVC,VCS$ to $Q$ gives the even sublattice, and adjoining $VVV$ gives its odd extension, so
\[
 \Lambda_0=Q+\langle SVC,VCS\rangle,\qquad
 L=\Lambda_0\sqcup(VVV+\Lambda_0).
\]
The cosets $SVC,VCS,CSV$ have lowest weight $2$ and pair integrally with one another. The coset $VVV$ has lowest weight $3/2$ and pairs integrally with $\Lambda_0$. Since $\det Q=4^3=64$ and $[L:Q]=8$, $L$ is odd unimodular and $\Lambda_0$ is its even sublattice. Choose $SSS$ as the shift from the NS momenta to the Ramond sector. It pairs integrally with the even sublattice, while its pairing with $VVV$ is $3/2$ modulo integers. The other branch is obtained from $SSS+VVV=CCC$. This gives the following cosets of the root lattice in the four sectors of the rank-eighteen theory.
\[
\begin{array}{c|c|c}
 \text{Sector}&\text{Translation}&\text{Root-lattice cosets}\\\hline
 \mathrm{NS}^+&0&OOO,\ SVC,\ VCS,\ CSV\\
 \mathrm{NS}^-&VVV&VVV,\ OSC,\ SCO,\ COS\\
 \mathrm R^+&SSS&SSS,\ OCV,\ VOC,\ CVO\\
 \mathrm R^-&CCC&CCC,\ OVS,\ SOV,\ VSO
\end{array}
\]
The lowest weights of $O,V,S,C$ are $0,1/2,3/4,3/4$, respectively, so the mixed Ramond cosets have lowest weight $5/4$, while $SSS,CCC$ start at $9/4$. The ground states of each parity come from three cyclic permutations of the factors $\mathbf1,\mathbf{32}_{S,C},\mathbf{12}$ in a tensor product, giving $1152$ states of each parity~\cite[Apps.~E.1 and E.4.2]{Rayhaun:2023pgc}.

\paragraph{Current algebra embedding}
In each $D_6$ factor choose the $SU(2)_1$ associated with the root $e_1-e_2$, and take their diagonal $SU(2)$, so $k=3$. All three factors use the same Cartan charge $p_1-p_2$.

\paragraph{The coefficient \texorpdfstring{$a$}{a}}
Reflecting the unused coordinate, $e_6\mapsto-e_6$, preserves the $D_6$ root lattice, the norm and the Cartan charge, and exchanges the two half-spin cosets. This pairs momentum states of the two cosets and their oscillator excitations at equal weight and charge, so the full affine characters satisfy $\chi_S(\tau,z)=\chi_C(\tau,z)$. Write $o=\chi_O$, $v=\chi_V$ and $s=\chi_S=\chi_C$ for the characters common to the three factors. The coset table then gives the Ramond sector characters
\[
 \chi_{\mathrm R}^{+}=\chi_{\mathrm R}^{-}=s^3+3osv.
\]
This holds at every energy level, including the $SSS,CCC$ branches that start at weight $9/4$. Hence
\begin{equation}\label{eq:UD}
 U_D=\eta^{-36}(\chi_{\mathrm R}^{+}-\chi_{\mathrm R}^{-})=0,\qquad a_D=0.
\end{equation}
In particular, $U_D|_{q^{-1}y^3}=0$. Substitution into Eq.~\eqref{eq:c18classfromcoefficient} gives $[V_D]=0$ and hence $E_0=1$. This step uses the injectivity of the coefficient homomorphism established with $V_A$ as a reference.

\subsection{The difference of two lattice theories}\label{sec:relative}
Write $B=V_{A_{17}A_1}$ and $C=V_{D_{10}E_7A_1}$. Table~\ref{tab:ray18} gives $U_B(\tau,0)=U_C(\tau,0)$. To determine the ordered difference $[B]-[C]$, we compare the first two terms of their flavored Ramond supertraces. At weight $5/4$, we must include the descendants of the ground states of weight $1/4$.

\paragraph{Ramond representations}

For $B$, the odd lattice extension of $A_{17}\oplus A_1$ is generated by $(3,\omega)$, where $b\in\Z/18$ labels the fundamental weights of $A_{17}$ and $\omega$ is the fundamental weight of $A_1$. The generator has squared norm $3$, its coset has order six, and the root lattice has determinant $36$. The extension is therefore integral and unimodular. The even sublattice is generated over the root lattice by $(6,0)$. The vector $(0,\omega)$ pairs integrally with it and has inner product $1/2$ with the odd generator, so translating the even and odd parts by $(0,\omega)$ gives the two Ramond cosets. Using $h(b,\epsilon\omega)=b(18-b)/36+\epsilon/4$ with $0\le b<18$ and $\epsilon=0,1$ gives
\[
\begin{array}{c|c|c}
\text{Sector}&A_{17}\times A_1\text{ coset labels}&\text{Lowest weights by coset}\\\hline
\mathrm{NS}^{+}&(0,0),(6,0),(12,0)&0,2,2\\
\mathrm{NS}^{-}&(3,\omega),(9,\omega),(15,\omega)&3/2,5/2,3/2\\
\mathrm R^{+}&(0,\omega),(6,\omega),(12,\omega)&1/4,9/4,9/4\\
\mathrm R^{-}&(3,0),(9,0),(15,0)&5/4,9/4,5/4
\end{array}
\]
In particular, the odd part at weight $5/4$ contains just the branches with $b=3,15$. Since $\Lambda^{15}\mathbf{18}\cong\Lambda^3\mathbf{18}^{*}$,
\begin{equation}\label{eq:relativeoddA}
\mathcal H^-_B[5/4]=\Lambda^3\mathbf{18}\oplus\Lambda^3\mathbf{18}^{*}.
\end{equation}

For $C$, use $v,s,c$ for the vector and half-spin cosets of $D_{10}$, and $\lambda$ for the $\mathbf{56}$ coset of $E_7$. The even sublattice is obtained by adjoining $(s,\lambda,0)$, and the odd lattice by further adjoining $(c,0,\omega)$. These generators have squared norms $4,3$, respectively, and pair integrally. The extension has index four and the root lattice has determinant $4\cdot2\cdot2=16$, giving an odd unimodular lattice. Fusion with the odd simple current $J_C$ acts by translation by $(c,0,\omega)$. The vector $(0,0,\omega)$ pairs integrally with the even sublattice and has inner product $1/2$ modulo integers with the odd coset, so it gives the Ramond shift. The weights $h(v)=1/2$, $h(s)=h(c)=5/4$ and $h(\lambda)=3/4$ give
\[
\begin{array}{c|c|c}
\text{Sector}&D_{10}\times E_7\times A_1\text{ coset labels}&\text{Lowest weights by coset}\\\hline
\mathrm{NS}^{+}&(0,0,0),(s,\lambda,0)&0,2\\
\mathrm{NS}^{-}&(c,0,\omega),(v,\lambda,\omega)&3/2,3/2\\
\mathrm R^{+}&(0,0,\omega),(s,\lambda,\omega)&1/4,9/4\\
\mathrm R^{-}&(c,0,0),(v,\lambda,0)&5/4,5/4
\end{array}
\]
Thus the Ramond-odd part of weight $5/4$ is
\begin{equation}\label{eq:relativeoddD}
\mathcal H^-_C[5/4]=\mathbf{512}_c\oplus(\mathbf{20}\otimes\mathbf{56}).
\end{equation}
Both odd ground-state spaces have dimension $1632$.

\paragraph{Current algebra embedding}
In each of $A_{17}$ and $D_{10}$, take the diagonal $SU(2)$ of the root subgroups for $e_1-e_2,e_3-e_4,e_5-e_6$, acting trivially on the remaining factors, so $k=3$ on both sides. The Ramond-even states of weight $1/4$ on each side form a doublet of the final $A_1$ factor, so each doublet restricts to $2V_1$. Their contributions to $(U_B-U_C)|_{q^{-2}}$ cancel. Thus $U_B-U_C$ has at most a simple pole, and Eq.~\eqref{eq:minimalcoefficient} requires only the signed multiplicity at $(h_*,Q_*)=(5/4,3)$.

\paragraph{The coefficient \texorpdfstring{$a$}{a}}
In both even Ramond branches, the other cosets start at weight $9/4$, so all even states at weight $5/4$ are first descendants of the weight-$1/4$ doublets, arising from excitations of the final $A_1$ factor or from the action of the weight-one currents of the other factors. Under $SU(2)$ these currents have charge at most two, since $\operatorname{ad}\mathfrak{su}(18)=\mathbf{18}\otimes\mathbf{18}^{*}-\mathbf1$ and $\operatorname{ad}\mathfrak{so}(20)=\Lambda^2\mathbf{20}$, so neither even branch contains states of charge three.

In the odd part of $B$, $\mathbf{18}|_{SU(2)}=3V_2+12V_1$, so the two exterior cubes in Eq.~\eqref{eq:relativeoddA} each contribute one charge-three state. For $C$, $\mathbf{20}|_{SU(2)}=6V_2+8V_1$, and the summand $\mathbf{20}\otimes\mathbf{56}$ in Eq.~\eqref{eq:relativeoddD} cannot reach charge three. The charges of the half-spin representation $\mathbf{512}_c$ are $\sum_{j=1}^3(\varepsilon_{2j-1}-\varepsilon_{2j})/2$, with $\varepsilon_i=\pm1$ and fixed total chirality. Charge three requires the first three pairs to be $(+,-)$, leaving $2^3=8$ assignments of the four remaining signs subject to the chirality constraint. The signed multiplicity at $Q_*=3$ in the ordered difference is therefore
\begin{equation}\label{eq:relativegrounddifference}
 a=(0-2)-(0-8)=6.
\end{equation}
Equation~\eqref{eq:geomcoeff} gives
\begin{equation}\label{eq:relativefull}
 U_B-U_C=6\,\phi_{-2,1}^{\,3}/\Delta.
\end{equation}
The coefficients for $V_A$ and $B-C$ agree modulo four, so Eq.~\eqref{eq:c18classfromcoefficient} shows that they represent the same ordinary class. In summary,
\begin{equation}\label{eq:mainresult}
 [B]-[C]=[V_A]=x_{-36},\qquad [V_D]=0.
\end{equation}

\Needspace{11\baselineskip}
\section{Additional criteria}\label{sec:remaining}

Successive preimages sometimes fail to distinguish the candidate classes. For example, if all the equivariant $\KO$-valued elliptic genera vanish, the spectrum gives no further constraint through this method. The existence of a flavor symmetry at a specified level can still restrict the ordinary class.

\subsection{Obstructions to equivariant lifts}\label{sec:lim}

In Section~\ref{sec:method} we started with an equivariant class $x$ and took a preimage under multiplication by $\psi$ when $F(x)$ vanished. Now fix $k$ and start with an ordinary class $t\in\TMF^n$. A lift of $t$ at level $k$ is a class $x\in\TMF_{SU(2)}^{n,k}$ with $F(x)=t$. The embedding of $SU(2)$ in the current algebra determines $k$. For a theory with $SU(2)_k$ symmetry, the equivariant SST conjecture (Conjecture~\ref{ass:equivlift}) requires the ordinary class to admit such a lift. We test this requirement using the next map in the long exact sequence.

\subsubsection{The connecting map}\label{sec:connecting}

Extending the bottom row of \eqref{eq:les} one step to the right gives
\[
 \TMF_{SU(2)}^{n-4,k-1}\xrightarrow{\psi\,\cdot}\TMF_{SU(2)}^{n,k}
 \xrightarrow{F}\TMF^n\xrightarrow{\delta_k}\TMF_{SU(2)}^{n-3,k-1}.
\]
The connecting map immediately after $F$ gives the obstruction $\delta_k(t)$. By exactness, it vanishes precisely when a lift exists. The degree shift has two contributions. For $V=\mathbb H$, the connecting map of the pair $(D(V),S(V))$ first sends a boundary class to the relative group one degree higher. The suspension isomorphism for the four-dimensional representation then lowers the degree by four, giving
\[
 \TMF_{SU(2)}^{n+1,k}(D(V),S(V))
 \cong\TMF_{SU(2)}^{(n+1)-4,k-1}=\TMF_{SU(2)}^{n-3,k-1}.
\]
Thus taking a preimage under multiplication by $\psi$ lowers the degree by four, while forming the obstruction to lifting lowers it by three.

Since the connecting map respects multiplication by ordinary TMF classes, it suffices to evaluate it on the unit. Set $n=0$, fix the overall sign, and write $s_k=\delta_k(1)\in\TMF_{SU(2)}^{-3,k-1}$. Then $\delta_k(t)=s_k t$ in every degree.

In the field-theoretic interpretation of Ref.~\cite{Tachikawa:2025awi}, a sigma model on the three-sphere represents $s_k$. The $(0,1)$ model with target $S^3=SU(2)$ has three right-moving real fermions. The bosonic contributions cancel in the difference of central charges, giving $2(c_L-c_R)=-3$. With left movers counted positively, $k$ units of flux contribute $k$ to the flavor anomaly of the left action and the fermions contribute $-1$, giving level $k-1$. Let $\nu\in\pi_3\TMF$ be the ordinary class of the sphere with one unit of flux. After forgetting the action, the class is proportional to the flux~\cite[Prop.~B.40, Eq.~(B.41)]{Lin:2024qqk}. Thus
\[
 F(s_k)=k\nu,\qquad F\bigl(\delta_k(t)\bigr)=k\nu t .
\]
This gives a necessary condition for lifting that we can test in ordinary TMF.
\begin{equation}\label{eq:levelnu}
 t\text{ lifts at level }k
 \quad\Longleftrightarrow\quad s_k t=0
 \quad\Longrightarrow\quad k\nu t=0 .
\end{equation}
For $k=1$ the connecting map lands in a group at level zero, where the forgetful map is an isomorphism by \eqref{eq:levelzerocell}. The last implication is then reversible.

Consider an ordinary class $t\in A_{-n}$, so $\Phi(t)=0$. If multiplication by $\nu$ is injective on $A_{-n}$, any such class admitting a lift at level $k$ satisfies $kt=0$, so its order divides $k$. For several actions on the same theory, the order divides the greatest common divisor of their levels.

\paragraph*{Level restrictions}
In ordinary TMF, multiplication by $\nu$ raises the homotopy degree from $-n$ to $-n+3$. Each arrow below denotes this product.\footnote{We use the notation of Ref.~\cite[Tables 8.1 and 8.2]{BGR}, with $\beta$ and $\kappa$ generating $A_{10}$ and $A_{14}$. By compatibility of the Anderson pairing with multiplication, the two arrows ending in $A_{-32}$ and $A_{-36}$ are dual to $\beta\mapsto\nu\beta$ and $\kappa\mapsto\nu\kappa$, which take generators to generators. For the other two arrows, consider the subgroups of orders eight and three in $A_{-45}$ separately. Their generators map as $\nu_6\mapsto\nu\nu_6\mapsto\nu^2\nu_6$ and $\nu_1\mapsto\nu\nu_1\mapsto0$, respectively, with $\nu\nu_1=\pm\beta^3$. We omit periodicity factors. See \cite[Sec.~3.2 and Eq.~(C.25)]{Tachikawa:2023lwf} and \cite[Tables 8.1, 8.2 and proof of Theorem 8.18]{BGR}.}
\[
 A_{-35}\cong\Z/3\xrightarrow{\;\sim\;} A_{-32}\cong\Z/3,
 \qquad
 A_{-45}\xrightarrow{\;\sim\;} A_{-42}\cong\Z/24
 \xrightarrow{\bmod\,2} A_{-39}\cong\Z/2\xrightarrow{\;\sim\;} A_{-36}.
\]

Suppose $t\in A_{-n}$ admits a lift at level $k$. The necessary condition $k\nu t=0$ gives the following restrictions. For $n=35$ and $3\nmid k$, we must have $t=0$. For $n=39$ and odd $k$, we must also have $t=0$. For $n=42$ and odd $k$, we need $t\equiv0\pmod2$. For $n=45$, we need $kt=0$.

\subsubsection{Lifts at \texorpdfstring{$k=1$}{k = 1}}\label{sec:liftcases}

For $n=35,39$, Eq.~\eqref{eq:levelnu} shows that only zero in $A_{-n}$ lifts at $k=1$. The primary invariant is therefore injective on the subgroup of ordinary classes admitting such lifts. Indeed, if two such classes have the same primary invariant, their difference lies in $A_{-n}$. The difference of their lifts gives a lift of this difference at $k=1$, so the difference vanishes.

Every candidate in these two degrees has a current algebra factor at level one. A long root in that factor defines a subgroup of embedding index one and hence an $SU(2)_1$ symmetry. Conjecture~\ref{ass:equivlift} gives the required lift, so it suffices to compute the primary invariant.

\paragraph*{\boldmath$n=35$}
The only candidate has current algebra $C_{10,1}$~\cite[App.~E.1]{Rayhaun:2023pgc}. Since $\KO^{35}=0$, the primary invariant vanishes and the theory represents zero.

\paragraph*{\boldmath$n=39$}
For each of the four candidates we list the relevant current algebra factors below and choose a long root in the first factor listed. Since $\KO^{39}=\Z/2$, we also need to evaluate the ordinary mod-two elliptic genus. Under Conjecture~\ref{ass:realindex}, we take the dimension of each weight space in a single Ramond module modulo two~\cite[Eq.~(1.9)]{Tachikawa:2023nne}. If the lowest weight is $h$, the first possible nonzero term of the mod-two elliptic genus is $q^{h-39/16}$. The scalar modular form has weight $-20$, so Section~\ref{sec:currentchoice} gives
\[
 \Phi(\TMF^{39})=\epsilon_{39} E_4\Delta^{-2}\mathbb F_2[j].
\]
If the mod-two elliptic genus is nonzero, write it as $\epsilon_{39}E_4\Delta^{-2}P(j)$. Since $E_4$ has constant term one and $j$ has a simple pole, its pole order is $2+\deg P$.

According to the lowest-weight data in Ref.~\cite[Apps.~E.1 and E.3.6]{Rayhaun:2023pgc}, the two theories whose current algebras contain $B_{4,1}\oplus D_{8,2}$ and $(C_{6,1})^2$, respectively, both have $h=23/16$ with multiplicity $4992$. We can thus bound the pole order by
\[
 p=\frac{n}{16}-h
 =\frac{39}{16}-\frac{23}{16}=1.
\]
On the other hand, the weight of the scalar modular form fixes $\delta=-2$. A nonzero mod-two elliptic genus would then imply, by Eq.~\eqref{eq:cut},
\[
 0\le\deg P\le p+\delta
 =\frac{39}{16}-\frac{23}{16}-2=-1,
\]
contradicting the nonnegativity of the degree of a nonzero polynomial. Both primary invariants therefore vanish, and injectivity shows that both theories represent zero.

The current algebras of the other two theories contain $C_{8,1}\oplus F_{4,1}$ and $B_{5,1}\oplus E_{7,2}$, respectively. Both have $h=7/16$ with multiplicity one. Now
\[
 \deg P\le p+\delta
 =\frac{39}{16}-\frac{7}{16}-2=0.
\]
The odd multiplicity makes the $q^{-2}$ term nonzero, so $P(j)=1$. Both primary invariants equal $\epsilon_{39}E_4\Delta^{-2}$ and have additive order two. By injectivity, the two theories represent the same element of order two outside $A_{-39}$.

\paragraph*{Formal differences of two theories}
For two theories $V,V'$ in the same degree, $[V]-[V']$ lies in $A_{-n}$ precisely when $\Phi([V])=\Phi([V'])$. At $n=35$ the list in Ref.~\cite[App.~E.1]{Rayhaun:2023pgc} contains only one candidate. At $n=39$ injectivity shows that differences within either pair vanish, while every difference across the two pairs gives the same element of order two outside the kernel.

\paragraph*{\boldmath$n=43,44$}
In these two degrees even the full equivariant $\KO$-valued elliptic genus at $k=1$ cannot distinguish the two elements of the kernel.
Start with the generator of $A_{-44}$. Since $A_{-41}=0$, Eq.~\eqref{eq:levelnu} gives a lift $x$ at $k=1$. Its flavored elliptic genus $U_x$ vanishes at $z=0$ and, by Weyl symmetry, does so to order at least two. Hence $U_x/\phi$ is an integral weakly holomorphic modular form of weight $-20$ and belongs to $E_4\Delta^{-2}\Z[j]$. Since $40\equiv0\pmod8$, Section~\ref{sec:currentchoice} gives a class $b\in\TMF^{40}$ with $\Phi(b)=U_x/\phi$. Thus $x-\psi b$ has the same ordinary image as $x$ and $U_{x-\psi b}=0$. By Eq.~\eqref{eq:kocoefficienttable}, complexification is injective on the multiplicity groups for both types of representations in this degree, so $\Phi(x-\psi b)=0$ as well.

Multiplying $x-\psi b$ by the Hopf element $\eta_{\rm top}$ gives a lift at $k=1$ with vanishing flavored mod-two elliptic genus whose ordinary image generates $A_{-43}$. Indeed, this multiplication takes the generator $\eta_{\rm top}\nu_6$ of $A_{-44}$ to the generator $\eta_{\rm top}^2\nu_6$ of $A_{-43}$, up to periodicity factors~\cite[Table~8.1]{BGR}.

\Needspace{9\baselineskip}
\subsubsection{Eight indistinguishable classes at \texorpdfstring{$k=2$}{k = 2}}\label{sec:eight}

Fix $n=42$ and let $x\in\TMF_{SU(2)}^{42,k}$. How much can the ordinary class $F(x)$ vary if we fix the entire flavored mod-two elliptic genus $\Phi(x)$? Consider the connecting map of Section~\ref{sec:connecting} with target in bidegree $(42,k)$,
\[
  \delta_{k+1}\colon \TMF^{45}\longrightarrow\TMF_{SU(2)}^{42,k}.
\]
For any $w\in A_{-45}$, the identities $\Phi(w)=0$ and $\delta_{k+1}(w)=s_{k+1}w$ give $\Phi(\delta_{k+1}(w))=\Phi(s_{k+1})\Phi(w)=0$. Forgetting the group action gives $F(\delta_{k+1}(w))=(k+1)\nu w$. Hence
\begin{equation}\label{eq:shift}
  \Phi\bigl(x+\delta_{k+1}(w)\bigr)=\Phi(x),\qquad
  F\bigl(x+\delta_{k+1}(w)\bigr)=F(x)+(k+1)\nu w .
\end{equation}
Now take $k=2$. By Section~\ref{sec:connecting}, multiplication by $\nu$ gives an isomorphism $A_{-45}\simeq A_{-42}\cong\Z/24$. As $w$ runs through $A_{-45}$, $3\nu w$ runs through all multiples of three in $A_{-42}$. Thus varying the lift at $k=2$ as in Eq.~\eqref{eq:shift} adds any of $0,3,6,\ldots,21$ to the ordinary class while keeping $\Phi(x)$ fixed.

Conversely, the structure of equivariant TMF restricts the possible ordinary classes. More generally, for $k\equiv2\pmod3$,
\[
   t\in A_{-42}\text{ admits a lift at level }k
   \quad\Longrightarrow\quad t\equiv0\pmod3 .
\]
To see this, invert all integers prime to three. For $\Z/24$ this retains only the residue modulo three. With these coefficients and $k\equiv2\pmod3$, the equivariant spectrum splits into copies of $\TMF_1(2)$ suspended by multiples of four~\cite[Eqs.~(B.53) and (B.59)]{Lin:2024qqk}. Here $\TMF_1(2)$ denotes topological modular forms with $\Gamma_1(2)$ level structure, whose homotopy groups at this prime can be nonzero only in degrees divisible by four. The homotopy degree $4k-42$ corresponding to $(42,k)$ is not divisible by four, so both the lift and its ordinary image vanish after localization.

The two bounds agree at $k=2$. Restricting both $F$ and $\Phi_{SU(2)}$ to $\TMF_{SU(2)}^{42,2}$, we obtain
\[
 \boxed{F(\ker\Phi_{SU(2)})=\operatorname{im}F\cap A_{-42}
       =\{0,3,6,9,12,15,18,21\}.}
\]
For any lift $x$ at $k=2$ with $\Phi(F(x))=0$, exactly these eight ordinary classes are compatible with $\Phi(x)$. This statement concerns integral topological lifts. We do not require every lift to have a chiral field theory representative.

\subsection{Using the ring structure}\label{sec:otherdegrees}

At $n=37$ we need to distinguish the two elements of $A_{-37}\cong\Z/2$. Since $\KO_{SU(2)}^{37}=0$, the equivariant $\KO$-valued elliptic genus vanishes at every level. Moreover, $A_{-34}=0$, so both elements satisfy the necessary condition $k\nu t=0$ of the preceding subsection. In the adjacent degree $n=36$, we can apply the criterion of Section~\ref{sec:modelA} to the flavored elliptic genus. This suggests lowering the degree by one while keeping $k=3$ fixed.

\subsubsection{Multiplication by an ordinary class}

Give $u\in\pi_j\TMF$ the trivial $SU(2)$ action. For a lift $x$ with starting pair $(n,k)$, we have
\begin{equation}\label{eq:changeDegree}
 ux\in\TMF_{SU(2)}^{n-j,k},\qquad
 F(ux)=uF(x),\qquad \Phi(ux)=\Phi(u)\Phi(x) .
\end{equation}
Thus $\Phi(x)$ determines $\Phi(ux)$. If $\Phi(ux)$ in turn determines $F(ux)$, the possible values of $F(x)$ can differ only by a class annihilated by $u$. In particular, if $F(x)\in A_{-n}$ and multiplication by $u$ is injective on this group, we recover $F(x)$ uniquely.

In Section~\ref{sec:hopfreal} we used the nonzero mod-two elliptic genus $\Phi(\eta_{\rm top})$ of the Hopf element to compare multiplicities in two theories. Here we use the fact that this class vanishes upon complexification.

\Needspace{12\baselineskip}
\subsubsection{The diagonal \texorpdfstring{$SU(2)_3$}{SU(2) at k = 3}}\label{sec:eta37}

Multiplication by $\eta_{\rm top}$ gives an isomorphism between the two groups of interest,
\[
 A_{-37}\xrightarrow[\simeq]{\,\eta_{\rm top}\,}A_{-36}.
\]
Indeed, both groups have order two. By compatibility of the Anderson pairing with multiplication, this map is dual to multiplication by $\eta_{\rm top}$ from $A_{14}$ to $A_{15}$, which sends the generator $\kappa$ to the generator $\eta_{\rm top}\kappa$~\cite[\S3.2 and App.~C]{Tachikawa:2023lwf}~\cite[Table~8.1]{BGR}.

Take any $x\in\TMF_{SU(2)}^{37,3}$. The product $\eta_{\rm top}x$ lies in bidegree $(36,3)$. In real $K$-theory the Hopf element $\eta_{\rm top}$ maps to the generator of $\pi_1\KO\cong\Z/2$. Complexification sends this generator to zero since $\pi_1\mathrm{KU}=0$ by Bott periodicity. As $SU(2)$ acts trivially on $\eta_{\rm top}$, multiplicativity gives
\[
 U_{\eta_{\rm top}x}=\Phi_{\C}(\eta_{\rm top})\,U_x=0.
\] In particular, the coefficient of $q^{-1}y^3$ is $a=0$. In this bidegree, Section~\ref{sec:modelA} used the value $a=6$ of the $A_9^2$ lattice theory to relate the coefficient to the ordinary class. Substituting $a=0$ into Eq.~\eqref{eq:c18classfromcoefficient} and using the isomorphism above gives
\begin{equation}\label{eq:eta37zero}
 \eta_{\rm top}F(x)=F(\eta_{\rm top}x)=0,
 \qquad F(x)=0 .
\end{equation}
Thus the nonzero element of $A_{-37}$ has no lift at $k=3$. At $k=1$, both elements lift by $A_{-34}=0$ and Eq.~\eqref{eq:levelnu}. The choice of level can therefore matter even when $\Phi(x)$ vanishes at every level.

For example, consider the self-dual chiral fermionic theory $V$ with current algebra $E_{7,2}\oplus F_{4,1}$~\cite[App.~E.1, entry~12, and App.~E.3.5, entry~217]{Rayhaun:2023pgc}. To obtain $V$, take the commutant of $B_{5,1}$ in the holomorphic parent theory with current algebra $B_{5,1}\oplus E_{7,2}\oplus F_{4,1}$ and then form the fermionic extension. Its central charge is $24-11/2=37/2$. Choosing a long root in each of the two remaining factors gives a diagonal $SU(2)$ with $k=2+1=3$. Conjecture~\ref{ass:equivlift} and Eq.~\eqref{eq:eta37zero} imply $[V]=0$. No decomposition of the Ramond spectrum is needed.

\subsection{The secondary invariant at \texorpdfstring{$n=45$}{n = 45}}\label{sec:secondary}

Now take $n=45$, or $c_L=45/2$. Since $45\equiv5\pmod8$, the primary invariant vanishes, as does the $SU(2)$-equivariant $\KO$-valued elliptic genus at every level. The ordinary class $t$ of each theory therefore lies in $A_{-45}\cong\Z/24$. By Section~\ref{sec:connecting}, a lift of $t$ at level $k$ requires $kt=0$. This bounds the order of $t$ but can leave several possibilities. To distinguish them we use the secondary invariant of Ref.~\cite{BN}. It can be computed directly from the chiral spectrum without choosing a flavor subgroup.

\subsubsection{The secondary invariant and the chiral spectrum}\label{sec:secondarymethod}

\paragraph*{Choosing the class to pair with}
When taking successive preimages, we express the coefficients of $\Phi$ in units of the standard $\KO$ generator and test whether a given modular form lies in the image of $\Phi$. Here we also use the cokernel of this map. If a modular form lies outside the image but some nonzero integer multiple lies in it, the form defines a nonzero torsion class in the cokernel. In suitable degrees, pairing such a class with an element of $A_{-n}$ evaluates the secondary invariant.

For $-n\equiv-1\pmod4$, the class to pair with has homotopy degree $n-21$. The relevant cokernel is the group of integral weakly holomorphic modular forms of weight $(n-21)/2$ modulo the image of $\Phi$ in this degree, expressed in units of the standard $\KO$ generator. Only pure powers of $\Delta$ can give nonzero pairings~\cite[Cor.~3.39]{Tachikawa:2023lwf}, so we need $n-21=24m$. In this case $[\Delta^m]$ generates the torsion subgroup of the cokernel and has order $24/\gcd(24,m)$. Pairing with this generator identifies $A_{-n}$ with the subgroup of $\Q/\Z$ of the same order~\cite[Eqs.~(3.30), (3.43), (C.5) and (C.24)]{Tachikawa:2023lwf}.

\Needspace{9\baselineskip}
In the range $0\le n\le48$, we therefore need only consider $n=21,45$. At $n=21$ the unit already belongs to the image of $\Phi$, so $A_{-21}=0$. Only $n=45$ gives a nontrivial test. Let us recall the definition of the secondary invariant in this degree. Take $t\in A_{-45}$. Since the primary invariant $\Phi(t)$ vanishes, the cofiber sequence of $\Phi$ allows us to lift $t$ to $\pi_{-44}(\KO((q))/\TMF)$. A Laurent series $g_t(q)$ represents the rationalization of this lift. Changing the lift can add an integral series, and changing the rational representative can add a rational weakly holomorphic modular form of weight $-22$. The secondary invariant is the resulting equivalence class~\cite[\S4.3]{BN}~\cite[Def.~3.24]{Tachikawa:2023lwf}
\[
b(t)=[g_t(q)]\in\frac{\Q((q))}{\Z((q))+\MF_{-22}\otimes\Q}.
\]

To extract a number from $b(t)$, pair it with an integral modular form $f$ of weight twelve by taking the constant term of $\Delta f g_t$ modulo $\Z$. In this degree the choice $f=\Delta$ determines $b(t)$ uniquely~\cite[Eq.~(3.30), Def.~3.37 and Cor.~3.39]{Tachikawa:2023lwf}. Explicitly,
\[
B(t):=\pair{\Delta}{b(t)}=\bigl(\Delta^2g_t\bigr)|_{q^0}\pmod{\Z}.
\]
This number is independent of the representative. Adding an integral series to $g_t$ changes the constant term by an integer. Adding a modular form of weight $-22$ gives, after multiplication by $\Delta^2$, a weakly holomorphic modular form of weight two, whose constant term vanishes. In the cokernel notation above, the same number is $\pair{t}{[\Delta]}$. Since $[\Delta]$ generates the torsion subgroup of order $24$ in the cokernel and the pairing is perfect, $B$ identifies $A_{-45}$ with $(\tfrac1{24}\Z)/\Z$~\cite[Eqs.~(C.5) and (C.24)]{Tachikawa:2023lwf}.

\paragraph*{The chiral spectrum and the value of the pairing}
There is a corresponding field-theoretic definition. Let $V$ represent $t$ and choose a filling theory $L$ with boundary $N$ copies of $V$. Dividing the Atiyah--Patodi--Singer index series of $L$ by $N$ gives an equivalence class denoted by $I^{\mathrm{2nd}}_V$~\cite[\S3.3.2]{Tachikawa:2025flw}. For the secondary invariant we assume the identification $b(t)=[\eta^{-44}I^{\mathrm{2nd}}_V]$. Since $\Delta=\eta^{24}$, we obtain
\[
B(t)=\bigl(\Delta^2\eta^{-44}I^{\mathrm{2nd}}_V\bigr)|_{q^0}
     =\bigl(\eta^4 I^{\mathrm{2nd}}_V\bigr)|_{q^0} \pmod{\Z}.
\]
In the spectral formula of Ref.~\cite[Eqs.~(5.34)--(5.35)]{Tachikawa:2025flw}, the test function $f_{\rm sp}$ multiplies $\eta^4 I^{\mathrm{2nd}}_V$. Choosing $g_t=\eta^{-44}I^{\mathrm{2nd}}_V$ and comparing this product with $\Delta f g_t$ in the topological pairing gives
\[
 f_{\rm sp}=\eta^{-48}\Delta f,\qquad \left.f_{\rm sp}\right|_{f=\Delta}=\eta^{-48}\Delta^2=1.
\]
Thus $f=\Delta$ in the topological pairing corresponds to $f_{\rm sp}=1$ in the spectral formula~\cite[Eqs.~(5.25) and (5.34)]{Tachikawa:2025flw}. Let $\sigma$ be a single Ramond module with character $\chi_\sigma=\sum_h D_hq^{h-c_L/24}$, where $D_h=\dim_{\C}\sigma[h]$. In a purely left-moving theory, the right-moving supercharge $Q$ vanishes. The trace with a $Q$ insertion therefore vanishes, and the trace of $q^{L_0-c_L/24}$ on $\ker Q$ is $\chi_\sigma$. Only the APS zero-mode correction survives,
\[
 B(t)=\frac{\kappa}{2}\bigl(\eta^3\chi_\sigma\bigr)|_{q^0}\pmod{\Z}.
\]
The explicit $1/2$ is the weight of the kernel in the reduced $\eta$-invariant. In degree $-45\equiv3\pmod8$, the antiunitary symmetry commutes with $Q$ and squares to $-1$ on each weight space. The resulting quaternionic structure makes every $D_h$ even and gives the normalization factor $\kappa=1/2$ for complex dimensions~\cite[Eqs.~(5.10)--(5.12) and (5.25)]{Tachikawa:2025flw}. Since $\eta^3q^{-c_L/24}=q^{-13/16}(1+O(q))$ and $h\ge0$, only states of weight $13/16$ contribute to the constant term. Thus
\begin{equation}\label{eq:secondary45dimension}
\boxed{B(t)=\tfrac14(\eta^3\chi_\sigma)|_{q^0}=\tfrac14 D_{13/16}\pmod{\Z}.}
\end{equation}
Although $B$ distinguishes all $24$ elements, a chiral spectrum of this type can realize only two of them. Identifying $t$ with $24B(t)\in\Z/24$, we find $t=0$ for $D_{13/16}/2$ even and $t=12$ for $D_{13/16}/2$ odd.

\Needspace{16\baselineskip}
\subsubsection{Determining the secondary invariant from the dimension of the current algebra}
\label{sec:secondarydetection}

Equation~\eqref{eq:secondary45dimension} depends only on the Ramond multiplicity $D_{13/16}$. We can extract it from the NS spectrum without decomposing the Ramond modules of all thirty theories. Write $W$ and $J$ for the even and odd NS sectors, respectively. Then $d_1=\dim W[1]$ counts the currents and $f_{1/2}=\dim J[1/2]$ counts the free fermions.

The three characters form a vector-valued modular function. In particular, the modular transformation $S$ mixes the sectors~\cite[App.~E.3.9]{Rayhaun:2023pgc},
\[
 \begin{pmatrix}\chi_W\\ \chi_\sigma\\ \chi_J\end{pmatrix}\!(-1/\tau)
 =\frac12
 \begin{pmatrix}1&\sqrt2&1\\ \sqrt2&0&-\sqrt2\\ 1&-\sqrt2&1\end{pmatrix}
 \begin{pmatrix}\chi_W\\ \chi_\sigma\\ \chi_J\end{pmatrix}\!(\tau).
\]
At $c_L=45/2$, the $T$ phases and the bound $h\ge0$ allow at most one polar term per character, with exponents $-15/16$, $-1/8$, and $-7/16$, respectively. These polar coefficients determine all three characters. Indeed, the difference of two solutions with the same polar part is a bounded modular vector of weight zero for a unitary representation, hence constant. No nonzero constant vector is fixed by $T$. The vacuum fixes the first coefficient to one, leaving two parameters. The general expansion begins as follows~\cite[App.~C.1, Eq.~(160), and App.~E.3.9]{Rayhaun:2023pgc}.
\[
\begin{aligned}
 q^{15/16}\chi_W
 &=1+(45+4\alpha_{1,0}+21\alpha_{2,0})q+O(q^2),\\
 q^{15/16}\chi_\sigma
 &=q^{13/16}\bigl(\alpha_{1,0}+O(q)\bigr),\\
 q^{15/16}\chi_J
 &=q^{1/2}\bigl(\alpha_{2,0}+O(q)\bigr).
\end{aligned}
\]
The last two lines identify $\alpha_{1,0}=D_{13/16}$ and $\alpha_{2,0}=f_{1/2}$. Modular covariance relates the NS and Ramond multiplicities without requiring them to agree. Reading off $d_1=\,(q^{15/16}\chi_W)|_{q^0}$ in the first line and using Eq.~\eqref{eq:secondary45dimension} gives
\begin{equation}\label{eq:secondary45currents}
 d_1=45+4D_{13/16}+21f_{1/2},\qquad
 B(t)=\frac{d_1-45-21f_{1/2}}{16}\pmod{\Z}.
\end{equation}

All thirty theories at $c_L=45/2$ considered here have $f_{1/2}=0$~\cite[App.~E.1]{Rayhaun:2023pgc}. By Eq.~\eqref{eq:secondary45currents} and the evenness of $D_{13/16}$, the only possible residues of $d_1$ modulo $16$ are $5$ and $13$, corresponding to $B(t)=1/2$ and $0$, respectively. For example, $F_{4,6}U_{1,12}$ has $d_1=52+1=53$, so $D_{13/16}=2$ and $B(t)=1/2$. Table~\ref{tab:secondary45list} groups the theories by $d_1$, and Table~\ref{tab:outcomes} lists the current algebras.

\begin{table}[H]
\centering\small
\caption{The secondary invariant at $n=45$. Each abelian current contributes one to $d_1$.}\label{tab:secondary45list}
\renewcommand{\arraystretch}{1.15}
\begin{tabular}{@{}lcccc@{}}
\toprule
$d_1$ & $d_1\bmod16$ & $B(t)$ & $t\in\Z/24$ & Count\\
\midrule
$53,69,85,101,117,213$ & $5$ & $1/2$ & $12$ & $11$\\
$45,61,77,93,109,125,141,157,173,269$ & $13$ & $0$ & $0$ & $19$\\
\bottomrule
\end{tabular}
\end{table}

Nineteen theories represent zero and eleven represent the element $12\in A_{-45}$ of order two.
\FloatBarrier

\clearpage
\section{Conclusions and discussion}\label{sec:discussion}

Under the equivariant SST conjecture, the flavored Ramond spectrum of a chiral fermionic CFT can distinguish TMF torsion classes even when the primary invariant vanishes. For example, $V_{A_9^2}$ and $V_{D_6^3}$ both have vanishing primary invariant. Their flavored elliptic genera show that they represent the generator of $A_{-36}$ and zero, respectively. When the equivariant $\KO$-valued elliptic genus leaves the ordinary class undetermined, the existence of a lift, multiplication in TMF, and the secondary invariant can further restrict the possibilities.

\paragraph*{Results by degree}
In the range $0\le n=2c_L\le48$, the kernel $A_{-n}$ of the primary invariant is nonzero in twelve degrees. The classification in Ref.~\cite[App.~E.1]{Rayhaun:2023pgc} lists $130$ theories without free fermions in these degrees. \textbf{In nine degrees we determine the ordinary TMF class of every such theory.} Table~\ref{tab:outcomes} gives the orders of the classes in $A_{-n}$ represented by these theories and their differences. We use the Ramond parity conventions of Sections~\ref{sec:old} and~\ref{sec:fresh} and, where applicable, the real structure in Conjecture~\ref{ass:realindex} and the identification of secondary invariants in Section~\ref{sec:secondarymethod}.

\begin{table}[!p]
\centering
\caption{Orders in $A_{-n}$ for the nine fully determined degrees.
We write $[G]$ for the class of the theory with current algebra $G$.
Juxtaposition denotes a direct sum.
For each pair with the same nonzero primary invariant,
we give the order of the difference.
Order $1$ denotes the zero class.}
\label{tab:outcomes}
\renewcommand{\arraystretch}{1.34}
\setlength{\tabcolsep}{5pt}
\begin{tabular*}{\linewidth}{@{\extracolsep{\fill}}cccl@{}}
\toprule
$n$ & $A_{-n}$ & Order & TMF classes\\
\midrule
$28$ & $\Z/2$ & $2$ & $[E_{7,1}^{2}]$\\
$30$ & $\Z/2$ & $2$ & $[A_{15,1}]$\\
$31$ & $\Z/2$ & $2$ & $[E_{8,2}]$\\
$32$ & $\Z/3$ & $3$ & $[D_{8,1}^{2}]$\\
$35$ & $\Z/3$ & $1$ & $[C_{10,1}]$\\
\midrule
$36$ & $\Z/2$ & $1$ & $[D_{6,1}^{3}]$\\
 & & $2$ & $[A_{9,1}^{2}]$\\
 & & $2$ & $[A_{17,1}A_{1,1}]-[D_{10,1}E_{7,1}A_{1,1}]$\\
\midrule
$37$ & $\Z/2$ & $1$ & $[E_{7,2}F_{4,1}]$\\
$39$ & $\Z/2$ & $1$ & $[B_{4,1}D_{8,2}],\quad [C_{6,1}^{2}]$\\
 & & $1$ & $[C_{8,1}F_{4,1}]-[B_{5,1}E_{7,2}]$\\
\midrule
$45$ & $\Z/24$ & $1$ & $[A_{1,2}^{15}],\quad [A_{3,4}^{3}],[A_{5,6}B_{2,3}],\quad [D_{5,8}]$\\
 & & & $[A_{1,1}^{4}A_{1,2}A_{3,2}^{3}U_{1,8}],\quad [A_{1,1}^{2}B_{2,2}D_{5,4}]$\\
 & & & $[A_{1,1}A_{1,6}C_{5,3}],\quad [A_{1,2}^{3}B_{2,1}^{4}D_{4,2}]$\\
 & & & $[A_{2,1}^{2}A_{3,2}A_{5,2}B_{2,1}U_{1,24}],\quad [A_{1,2}A_{3,1}^{2}A_{3,2}D_{5,2}]$\\
 & & & $[A_{3,1}A_{5,2}C_{3,1}^{2}U_{1,48}],\quad [A_{3,1}C_{6,2}],\quad [B_{8,1}E_{7,2}]$\\
 & & & $[A_{1,2}B_{3,1}^{2}C_{4,1}D_{4,2}],\quad [A_{4,1}A_{7,2}B_{3,1}U_{1,80}]$\\
 & & & $[A_{5,1}A_{5,2}C_{5,1}],\quad [A_{1,2}B_{4,1}^{2}D_{6,2}]$\\
 & & & $[A_{1,2}A_{7,1}D_{7,2}],\quad [B_{5,1}D_{6,2}F_{4,1}]$\\
\cmidrule(l){3-4}
 & & $2$ & $[A_{1,2}B_{2,2}^{5}],\quad [A_{2,2}^{3}D_{4,4}U_{1,12}],\quad [A_{6,2}F_{4,2}U_{1,252}]$\\
 & & & $[F_{4,6}U_{1,12}],\quad [A_{2,2}A_{4,2}C_{4,2}U_{1,60}]$\\
 & & & $[A_{4,2}^{2}C_{3,2}],\quad [A_{1,2}A_{1,4}B_{3,2}^{3}],\quad [A_{1,2}B_{4,2}B_{6,2}]$\\
 & & & $[A_{1,2}B_{2,2}B_{4,2}^{2}],\quad [A_{8,2}C_{3,2}], \quad [A_{1,2}B_{10,2}]$\\
\bottomrule
\end{tabular*}
\end{table}

\Needspace{4\baselineskip}
Of the $44$ theories, $24$ represent zero, $17$ represent classes of order two, one represents a class of order three, and two represent classes of infinite order. The two infinite-order classes at $n=36$ have the same primary invariant and their difference has order two. At $n=39$ the two theories with nonzero primary invariant represent the same class of order two outside $A_{-39}$. In any degree with $A_{-n}=0$, vanishing of the primary invariant already implies vanishing of the ordinary class.

\paragraph*{Scope of the criteria}
The criteria based on taking successive preimages apply to any lift satisfying the respective conditions of Sections~\ref{sec:complexmethod} and~\ref{sec:realKOmethod}. For $n=28,32,36$, the three reference lifts have flavored coefficients $12,4,6$, respectively. By Eq.~\eqref{eq:referencecongruence}, the corresponding coordinates of the ordinary class are $a/12\bmod2$, $a/4\bmod3$, and $a/2\bmod2$. For $n=30,31$, the representation of highest weight at $q^{-1}$ in each reference theory is a triplet of odd multiplicity. The parity of this multiplicity therefore determines the ordinary class. In all five cases, one energy level of the flavored Ramond spectrum determines the class and its order. For $n=30,31$, Eq.~\eqref{eq:excitedparity} also relates the Ramond multiplicities of the two reference theories at every energy level.

The remaining three degrees contain $86$ theories. At $n=42$ ($20$ theories), the full flavored mod-two elliptic genus at $k=2$ leaves eight possible classes when the primary invariant vanishes (Section~\ref{sec:eight}). At $n=43$ ($10$ theories) and $n=44$ ($56$ theories), both elements of the respective kernels admit lifts at $k=1$ with vanishing equivariant $\KO$-valued elliptic genus (Section~\ref{sec:liftcases}). At $n=44$, an odd coefficient in the $k=5$ criterion of Section~\ref{sec:ramondmethod} detects the generator. For even coefficients the criterion remains inconclusive without a suitable reference lift.

Including the element $2$ obtained by reversing the difference at $n=32$, we identify seven distinct nonzero elements in the groups $A_{-n}$. At $n=45$, Eq.~\eqref{eq:secondary45dimension} also rules out purely left-moving realizations of all classes other than $0$ and $12$.

\section*{Acknowledgements}
\vspace{\baselineskip}
We thank Jin Chen, Justin Kaidi, Saghar S. Hosseini, Brandon Rayhaun, Yuji Tachikawa, Chuying Wang, and Fengjun Xu for discussions, and Yuji Tachikawa for comments on the manuscript. We thank Simons Foundation and Xiamen University for hospitality during completion of the project. The author acknowledges support from a start-up grant at BIMSA.

\section*{Declaration of AI Usage}
The author used large language models (LLMs) to explore possible approaches, perform calculations, and draft the manuscript. The author takes full responsibility for all statements and results presented in this work.

\appendix
\section{Conventions for the \texorpdfstring{$\eta$}{eta} and \texorpdfstring{$\theta$}{theta} functions}\label{app:conventions}

Equation \eqref{eq:jacobigenerators} expresses the two basic weak Jacobi forms in terms of theta functions. To check their leading terms at the cusp, take $\operatorname{Im}\tau>0$ and $z\in\C$, and use $q=e^{2\pi i\tau}$ for the energy level and $y=e^{2\pi i z}$ for the charge throughout. For fractional powers we use the conventions $q^a=e^{2\pi i a\tau}$ and $y^a=e^{2\pi i az}$. The four theta functions are defined by
\begin{equation}\label{eq:appFourTheta}
\begin{aligned}
\vartheta_1(\tau,z)&=-i\sum_{n\in\Z}(-1)^n q^{(n+1/2)^2/2}y^{n+1/2},&
\vartheta_2(\tau,z)&=\sum_{n\in\Z}q^{(n+1/2)^2/2}y^{n+1/2},\\
\vartheta_3(\tau,z)&=\sum_{n\in\Z}q^{n^2/2}y^n,&
\vartheta_4(\tau,z)&=\sum_{n\in\Z}(-1)^nq^{n^2/2}y^n.
\end{aligned}
\end{equation}
The first two functions sum over half-integer charges, while the last two sum over integer charges. Reversing the charges shows that $\vartheta_1$ is odd in $z$ and the other three are even. In particular, $\vartheta_1(\tau,0)=0$, while the values $\vartheta_j(\tau,0)$ for $j=2,3,4$ appearing in \eqref{eq:jacobigenerators} are called theta constants. The NIST Digital Library of Mathematical Functions~\cite[\S20.2(i)]{NIST:DLMF} uses the variable $\pi z$ and the expansion parameter $e^{\pi i\tau}=q^{1/2}$.

The Dedekind function $\eta$ depends only on $\tau$. Its product definition gives the cusp form $\Delta$ as
\begin{equation}\label{eq:appEtaDelta}
\eta(\tau)=q^{1/24}\prod_{n=1}^{\infty}(1-q^n),\qquad
\Delta(\tau)=\eta(\tau)^{24}=q\prod_{n=1}^{\infty}(1-q^n)^{24}=q+O(q^2).
\end{equation}
We reserve $\eta$ for the Dedekind function and write $\eta_{\rm top}$ for the Hopf element. For the product definition, see~\cite[Eq.~(23.17.8)]{NIST:DLMF}.

We can now check the signs in the main text directly. The terms $n=0,-1$ in \eqref{eq:appFourTheta} give the leading term $-i q^{1/8}(y^{1/2}-y^{-1/2})$ of $\vartheta_1$, while $\eta^6=q^{1/4}(1+O(q))$. Hence
\[
\phi_{-2,1}(\tau,z)=-\frac{\vartheta_1(\tau,z)^2}{\eta(\tau)^6}
=(y^{1/2}-y^{-1/2})^2+O(q)
=y+y^{-1}-2+O(q).
\]
The leading term is the character of the $SU(2)$ fundamental doublet minus the characters of two trivial representations. Thus the coefficient of $q^{-1}$ in $\phi_{-2,1}^3/\Delta$ is $(y+y^{-1}-2)^3$, which can be compared directly with the Ramond ground-state calculation in \eqref{eq:UA}.

\Needspace{12\baselineskip}
\section{Known SQFT representatives}\label{app:representatives}

Table~2 of Ref.~\cite{Gukov:2018iiq} is organized by homotopy degree $-24\le d\le24$. The first entries give representatives of $1$ and $x$ in $\pi_0\TMF=\Z[x]$, where $\Phi(x)=j=c_4^3/\Delta$. Below we also write $j$ for this degree-zero class. The remaining rows give generators of $\pi_d\TMF$ as a $\Z[j]$-module. Tensor products implement multiplication. For example, repeated multiplication by $j$ takes $c_4$ to $j^m c_4$ in the same degree eight, whereas the torsion class $\nu$ in degree three satisfies $j\nu=0$. Reference~\cite[\S3.1.5]{Gukov:2018iiq} discusses these products. Using the same grading conventions, we list known representatives below and explain which classes can be determined by the primary invariant and by the pairing~\cite[\S3.1, Table 2]{Gukov:2018iiq}.

\Needspace{8\baselineskip}
\subsection*{The primary invariant and homotopy degree}
When $4\mid d$, the elliptic genus defined in Eq.~\eqref{eq:genus} is a weakly holomorphic modular form of weight $d/2$. In a purely left-moving spin CFT, the right-moving momentum is $P_R=0$, so the choice $Q_R=0$ still satisfies the $(0,1)$ supersymmetry algebra. To decide whether vanishing of the elliptic genus implies that the class lies in $A_d$, we must also check the coefficient group of $\Phi$. For instance, when $d=-36\equiv4\pmod8$, complexification from $\pi_d\KO\cong\Z$ to $\pi_d\mathrm{KU}\cong\Z$ is multiplication by two and is therefore injective. In this degree, vanishing of the elliptic genus suffices to show that the primary invariant vanishes. Classes in $A_{-36}$ can then be detected by the Anderson pairing with $A_{14}$~\cite{Tachikawa:2023lwf}.

\subsection*{Tensor products of free classes}
Write $\Sigma(M)$ for the $(0,1)$ nonlinear sigma model whose target $M$ has a specified string structure. Its degree is $\dim M$, and its topological class is given by the string orientation. Product targets satisfy $[\Sigma(M\times N)]=[\Sigma(M)]\,[\Sigma(N)]$. The three basic examples in Ref.~\cite{Gukov:2018iiq} are
\[
 \mathcal A=\Sigma(Y_8),\qquad \mathcal B=\Sigma(Y_{12}),\qquad
 \mathcal V_{8}=(E_8)_1.
\]
The complex Witten genera of the first two targets are $c_4=E_4$ and $2c_6=2E_6$, respectively. The chiral current algebra $\mathcal V_8$ has $c_L=8,c_R=0$ and vacuum character $E_4/\eta^8$. Multiplication by $\eta^{-16}$ gives $c_4/\Delta$, where $\Delta=\eta^{24}$. Products of these examples give the elliptic genera in the following table~\cite{Gukov:2018iiq}.
\begin{center}\small
\begin{tabularx}{\linewidth}{@{}rlY@{}}
\toprule $d$ & Theory & Elliptic genus $\Phi_{\C}$\\\midrule
$0$ & $1,\ \mathcal V_{8}\mathcal A^2$ & $1,\ j=c_4^3/\Delta$\\
$4$ & $\mathcal V_{8}\mathcal A\mathcal B$ & $2c_4^2c_6/\Delta$\\
$8,12$ & $\mathcal A,\ \mathcal B$ & $c_4,\ 2c_6$\\
$24$ & $\mathcal A^3,\ \Sigma(Y_{24})$ & $c_4^3,\ 24\Delta$\\
$-4,-8$ & $\mathcal V_{8}\mathcal B,\ \mathcal V_{8}\mathcal A$ & $2c_4c_6/\Delta,\ c_4^2/\Delta$\\
$-16,-20$ & $\mathcal V_{8},\ \mathcal V_{8}^2\mathcal B$ & $c_4/\Delta,\ 2c_4^2c_6/\Delta^2$\\
$-24$ & $\mathcal V_{8}^2\mathcal A,\ (\mathrm{Spin}(24)/\Z_2)_1$ & $c_4^3/\Delta^2,\ 24/\Delta$\\
\bottomrule
\end{tabularx}
\end{center}
For the last row, we choose the spin extension and parity convention with supertrace $+24$~\cite[Appendix D.4]{Kaidi:2024cbx}. In degree $d=-12$, the product in Ref.~\cite[Table~2]{Gukov:2018iiq} $\mathcal V_{8}^2\mathcal A\mathcal B$ gives $j(2c_6/\Delta)$. Since $j$ is not invertible in $\Z[j]$, this product alone does not generate the full image. An additional candidate comes from the standard embedding of the heterotic string on K3. After separating the free $T^2$ factor and the spectator $(E_8)_1$ factor according to $(c_L,c_R)$, the remaining compact theory has central charges $(12,6)$. Extracting this factor from the heterotic index with a charge insertion and fixing the Ramond parity gives the supertrace $-2E_6/\eta^{12}$ and hence $\Phi_{\C}=-2c_6/\Delta$. The TMF identification here concerns the image modulo torsion, inferred from the elliptic genus of this compact theory~\cite{Harvey:1995fq,Cheng:2013kpa,Banlaki:2018pcc}.

\subsection*{Torsion classes}
The elliptic genus vanishes on every torsion class. In degrees $d\equiv1,2\pmod8$, the mod-two elliptic genus can still be nonzero. In positive degrees, representatives can still be identified using the stable homotopy classes of framed manifolds and their images in TMF. In the following table, each Lie group carries its left-invariant framing and the circle has the periodic (nonbounding) spin structure. We choose $\nu$ compatibly with the specified framing of $S^3$~\cite{Gukov:2018iiq,Douglas:2011ik,BGR}.
\begin{center}\small
\begin{tabularx}{\linewidth}{@{}rlrY@{}}
\toprule $d$ & Class & Order & Sigma-model target\\\midrule
$1,2$ & $\eta_{\rm top},\eta_{\rm top}^2$ & $2$ & $S^1$, $T^2$ with odd spin structure\\
$3,6$ & $\nu,\nu^2$ & $24,2$ & $S^3,\ S^3\times S^3$\\
$8,9$ & $\epsilon,\eta_{\rm top}\epsilon$ & $2$ & $SU(3),\ U(3)$\\
$10,13$ & $\beta,\nu\beta$ & $3$ & $Sp(2),\ S^3\times Sp(2)$\\
$14,15$ & $\kappa,\eta_{\rm top}\kappa$ & $2$ & $G_2,\ S^1\times G_2$\\
$17$ & $\nu\kappa$ & $2$ & $S^3\times G_2$\\
\bottomrule
\end{tabularx}
\end{center}
The torsion classes in the table can also be multiplied by nontorsion classes of negative degree. For example, in Table~2 of Ref.~\cite{Gukov:2018iiq}, $\eta_{\rm top}\mathcal V_{8}$ and $\eta_{\rm top}^2\mathcal V_{8}$ give module generators in degrees $-15$ and $-14$, and multiplying by $\mathcal A$ gives representatives in degrees $-7$ and $-6$. In positive degree, $[\Sigma(G_2)]=\kappa$ generates $A_{14}\cong\Z/2$. Taking products of $G_2$ with $S^1$ or $S^3$ gives the classes in degrees $15$ and $17$ in the last two rows.

In negative degrees, purely left-moving theories can be constructed from the internal worldsheet degrees of freedom of the heterotic string. Reference~\cite{Kaidi:2024cbx} computes the discrete Green--Schwarz couplings of three internal theories and derives their product relations directly. Reference~\cite{Tachikawa:2024ucm} finds a primitive cube root of unity as the phase on $Sp(2)$. The table lists the nonzero kernel classes determined by these physical calculations under the SST correspondence.
\begin{center}\small
\begin{tabularx}{\linewidth}{@{}rlY@{}}
\toprule $d$ & Spin CFT & Kernel of the primary invariant\\\midrule
$-28$ & $H_4=((E_7\times E_7)/\Z_2)_1$ & $A_{-28}\cong\Z/2$ \cite{Tachikawa:2023lwf,Kaidi:2024cbx}\\
$-30$ & $H_2=(SU(16)/\Z_4)_1$ & $A_{-30}\cong\Z/2$ \cite{Kaidi:2024cbx}\\
$-31$ & $H_1=$ spin extension of $(E_8)_2$ & $A_{-31}\cong\Z/2$ \cite{Saxena:2024eil,Kaidi:2024cbx}\\
$-32$ & Self-dual spin extension of $D_8\times D_8$ & $A_{-32}\cong\Z/3$ \cite{Tachikawa:2024ucm}\\
\bottomrule
\end{tabularx}
\end{center}
With the global groups, spin extensions and parity conventions of Ref.~\cite[Eqs.~(7.44) and (7.45)]{Kaidi:2024cbx}, one has $[H_2]=\eta_{\rm top}[H_1]$ and $[H_4]=\nu[H_1]$, respectively. Thus multiplication of $[H_1]$ by the two Hopf elements gives the other two generators of order two in the table.
\FloatBarrier

\Needspace{12\baselineskip}
\phantomsection
\addcontentsline{toc}{section}{\refname}
\begingroup
\small
\linespread{1}\selectfont
\AddToHookNext{env/thebibliography/begin}{\setlength{\itemsep}{.25em}}
\newcommand{\etalchar}[1]{$^{#1}$}

\endgroup
\end{document}